\documentclass[aps,prd,amsfonts,amssymb, amsmath, showpacs, showkeys, a4paper, nofootinbib, superscriptaddress, 11pt, raggedbottom]{revtex4-1}

\usepackage{braket}
\usepackage{bm}
\usepackage{bbm}
\usepackage{dsfont}
\usepackage{graphicx}
\usepackage{slashed}
\usepackage{subfig}
\usepackage{mathrsfs}
\usepackage{xcolor}
\usepackage{mathtools}
\usepackage[normalem]{ulem}
\usepackage{textcmds}
\usepackage{hyperref}
\usepackage{accents}
\usepackage[compat=1.1.0]{tikz-feynman}
\usepackage{subcaption}

\tikzfeynmanset{
  graviton/.style={
    draw,
    double,
    decorate,
    decoration={coil, aspect=0, segment length=2mm, amplitude=0.8mm},
  },
}

\begin{document}

\title{\Large Effective Field Theory for Gravitational Theories with Curvature and/or Torsion}

\author{Philipp Neckam}
\email{philipp.neckam@tuwien.ac.at}
\affiliation{Atominstitut, Technische Universit\"at Wien,  Stadionallee 2, A-1020 Vienna, Austria}
\author{Mario Pitschmann}
\email{mario.pitschmann@tuwien.ac.at}
\affiliation{Atominstitut, Technische Universit\"at Wien,  Stadionallee 2, A-1020 Vienna, Austria}

\date{\today}

\begin{abstract}
\vspace{12pt}

We review the effective field theory treatment of gravity and extend it from pure curvature theories to theories with non-vanishing torsion. We start by discussing the gauge structure of General Relativity, Teleparallel Gravity and Poincare Gravity and analyze several concrete models. Next we construct the gauge-fixing actions, as well as the Faddeev-Popov ghost sectors for all theories under investigation and obtain the cubic and quartic ghost vertices. By making use of the spin projector formalism we compute the propagators and extract the physical degrees of freedom encoded in each model. We then obtain the cubic and quartic gravitational vertices for all theories. As a consistency check we compute the four-graviton scattering amplitudes at tree-level and compare them to the result in GR. Finally, we also consider the coupling of matter to the theory and give the cubic and quartic matter-gravity vertices. The propagators and interaction vertices given in this work are all that is needed to calculate one-loop amplitudes for $2\to2$ scattering with at most one external graviton. All computations are automated in the supplementary Mathematica notebooks and can easily be applied to any other gravitational theory formulated in terms of curvature and/or torsion.
\end{abstract}


\maketitle

\tableofcontents


\section{Introduction} \label{Introduction}

Over the last few decades evidence has accumulated that the classical description of gravity provided by Einstein's theory of General Relativity (GR) is insufficient to explain all gravitational phenomena observed in nature. The singularity theorems by Penrose~\cite{Penrose:1964wq} and Hawking~\cite{Hawking:1970zqf} have made it clear that any matter distribution satisfying some reasonable criteria evolving under the effect of gravity as described by GR inevitably contains a singularity in either its causal past or its causal future. Examples of such singularities are those found at the centers of black holes or cosmological singularities like the big bang~\cite{Stoica:2012cf}. At these points in spacetime, the theory becomes ill-defined and our description of the universe breaks down. However, it is expected that quantum gravitational effects prevent the formation of actual singularities~\cite{Konkowski:2004pma}. 
 
The resolution of gravitational singularities is not the only feat that we expect from a quantum theory of gravity. Such a description is indispensable whenever there is an interplay between strong gravitational forces and quantum effects. For example, phenomena like black hole entropy~\cite{Hawking:1971vc,Bekenstein:1994bc} and black hole evaporation~\cite{Traschen:1999zr} can only properly be understood at the quantum level. Another phenomenon we expect quantum gravity to shed light on is dark energy, which is conjectured to drive the accelerated expansion of the universe~\cite{vonMarttens:2025zep}. While this effect can in principle be explained by a non-vanishing cosmological constant, such an interpretation leads to severe fine-tuning issues~\cite{Weinberg:1988cp,Padmanabhan:2002ji}. More importantly, a recent analysis of the data collected by DESI seems to suggest that dark energy actually evolves with time~\cite{DESI:2025zgx}, thus making an interpretation purely in terms of a cosmological constant impossible. 
 
Finally, apart from practical reasons why one might want a quantum gravity theory, one can also argue that all other forces of nature are fundamentally quantum, s.t. a quantum description is therefore necessary to treat gravity on the same footing as the other interactions and to arrive at a unified description of the universe as a whole. For the above reasons, over the last one hundred years various approaches to quantum gravity have been proposed (see e.g.~\cite{gorelik1992first} for the early history of quantum gravity). Among the most prominent ones are string theory~\cite{Polchinski:1998rq,Polchinski:1998rr}, loop quantum gravity~\cite{Rovelli:1997yv}, causal dynamical triangulation~\cite{Loll:2019rdj}, causal set theory~\cite{Surya:2019ndm}, holography~\cite{Maldacena:2024qlf} and non-commutative geometry~\cite{Moffat:2000gr}.
 
Given that GR passes all experimental tests at low energies with flying colors, the natural first step in obtaining a quantum gravity theory would be to formulate GR as a gauge theory and quantize it in the usual way. However, it turns out that due to the negative mass dimension of the gravitational coupling, i.e. the Newton constant, the resulting theory is perturbatively non-renormalizable. This can easily be seen by calculating the superficial degree of divergence of a loop diagram with $E$ external legs and $V_n$ vertices with $n$ legs via~\cite{Basile:2024oms}
\begin{equation} \label{degreeofdivergence}
    4-E-\sum_{n} V_n \Delta_n,
\end{equation}
where $\Delta_n$ are the mass dimensions of the couplings involved. Since the Newton coupling has a negative mass dimension, the sum in Eq.~(\ref{degreeofdivergence}) grows without bounds with increasing loop level and hence GR is perturbatively non-renormalizable. Indeed, explicit calculations of loop divergences have shown that in the absence of matter, GR is renormalizable at the one-loop level~\cite{tHooft:1974toh}, but non-renormalizable at the two-loop level~\cite{Goroff:1985sz,Goroff:1985th}, while in the presence of matter it is already non-renormalizable at the one-loop level~\cite{Deser:1974nb}. Thus, in order to absorb all divergences arising from loop corrections, one needs an infinite number of counterterms, whose coefficients would need to be determined experimentally, rendering the theory non-predictive. At this point we want to note that even though GR is perturbatively non-renormalizable, the theory might still be renormalizable in a non-perturbative fashion, provided that all the couplings of the theory flow to an interacting fixed point in the UV. This possibility is investigated in asymptotically safe gravity~\cite{Weinberg:1980gg}.
 
An alternative and perhaps more pragmatic approach is to treat GR as an effective field theory (EFT), which allows to derive unambiguous quantum corrections at low energies~\cite{Donoghue:1995cz,Donoghue:2017pgk,Donoghue:2022eay,Bjerrum-Bohr:2022ows}. In this framework the Einstein-Hilbert action is supplemented with all terms allowed by the symmetries of the theory (which are diffeomorphism invariance and local Lorentz invariance), i.e. with infinitely many higher-curvature terms appearing with unspecified coefficients. These additional terms encode the effects of the unknown UV-physics of the theory, while the fundamental degrees of freedom (DOF) of the EFT are still those of the original theory (e.g. the massless spin-2 graviton in GR). This approach is motivated by the fact that, due to their short range, interactions of massive DOF appearing in the UV look local from large distances (or equivalently at low energies). When these heavy DOF are integrated out, they lead to a running of the coefficients of the local terms in the action~\cite{Donoghue:1994dn}. 
 
Since all terms allowed by symmetry are already contained in the action, loop corrections cannot produce any new terms\footnote{This is true when working with the background field method~\cite{Abbott:1981ke}, which ensures that the counterterms still respect the symmetries of the original theory.}. However, one would still need an infinite number of measurements to determine all couplings of the theory. Consequently, the genuine predictions of an EFT are represented by terms that do not have the same form as those in the action~\cite{Donoghue:1995cz}. Such terms correspond to non-analytic contributions in momentum space arising from loop diagrams. While analytic contributions will give local terms after Fourier transformation and thus modify the action coefficients, the non-analytic contributions arise from massless particles and yield corrections to the power law~\cite{Donoghue:1995cz}. In the EFT of GR it was found that the non-analytic contributions at the one-loop level can be obtained from the Einstein-Hilbert term alone, while the higher-curvature terms only lead to analytic contributions~\cite{Bjerrum-Bohr:2002fji,Bjerrum-Bohr:2014zsa}. This allows one to work with the simplest possible truncation of the EFT and to derive robust model independent low-energy predictions without the knowledge of a concrete UV-completion. Given the large number of different quantum gravity models, this can be considered to be the biggest advantage of the EFT-approach.
 
Using the above method, one-loop corrections to the Newton Potential~\cite{Donoghue:1993eb,Bjerrum-Bohr:2002gqz,Bjerrum-Bohr:2013bxa}, to the bending angle of light-like matter in the gravitational field of a massive scalar object~\cite{Bjerrum-Bohr:2014zsa,Bjerrum-Bohr:2016hpa,Bai:2016ivl} and to the metrics of various black hole solutions~\cite{Donoghue:2001qc,Bjerrum-Bohr:2002fji} have been computed. It was found that the non-analytic terms arising at the one-loop level yield classical as well as quantum corrections. In all cases the leading classical corrections precisely reproduce the first term of the post-Newtonian expansion of GR in the harmonic gauge, illustrating that the perturbative approach perfectly captures the non-linear nature of the theory. The quantum corrections on the other hand are genuine low-energy quantum effects of gravity. Since any gravitational theory can be written as an effective field theory in the low-energy limit, these quantum corrections are universal in the sense that they will be the same for all quantum gravity theories that reproduce GR in the IR~\cite{Bjerrum-Bohr:2013bxa}. 
 
In all cases mentioned above, the leading quantum corrections are far too small to be measured experimentally. However, in~\cite{Woodard:2014jba} it is argued that it might be possible at some point in the future to resolve one-loop corrections to cosmological observables, and in~\cite{Bjerrum-Bohr:2004qcf} it is suggested to test the one-loop corrections in a setting where the leading quantum correction is enhanced at high energies, while the first post-Newtonian contribution is constant. Even if the quantum corrections remain below the observational threshold for the time being, one can still deduce general properties of quantum gravity from these results. For example, in the case of light-like matter scattering off a massive scalar object~\cite{Bjerrum-Bohr:2014zsa,Bjerrum-Bohr:2016hpa,Bai:2016ivl} it was found that the leading quantum correction to the bending angle depends on the spin of the scattered particle. This constitutes a clear violation of the weak equivalence principle and adds to the evidence that gravity might be no longer universal at the quantum level (see e.g.~\cite{Viola:1996de,Luo:2024nyo} and references therein). If the equivalence principle is only manifest at the macroscopic level, this motivates the study of modified gravity theories that do not rely on this principle. The deviations from the predictions of GR usually attributed to dark matter are another major motivation for the investigation of modifications of GR. It is known that the effects of dark matter can also be explained by modifications of the gravitational theory itself~\cite{Chae:2022oft}. Since no direct evidence for the existence of dark matter has been found so far~\cite{Misiaszek:2023sxe}, this explanation becomes more and more favorable.
 
Up to now, the EFT-approach has only been applied to pure curvature theories\footnote{See however~\cite{Mylova:2022ljr,Casadio:2021zai,Chen:2021oal} and~\cite{Brandt:2024kvs,Brandt:2024rsy} for the investigation of quantum aspects of theories with torsion.}. Here we extend the EFT-framework to theories with non-vanishing torsion, focusing on two types of theories. The first one, teleparallel gravity~\cite{Aldrovandi:2013wha,Bahamonde:2021gfp}, makes use of a connection with vanishing curvature, but non-vanishing torsion. Even though the setting of this theory differs greatly from GR, there exists a teleparallel model called the Teleparallel Equivalent of GR (TEGR)~\cite{Aldrovandi:2013wha}, which is an equivalent description of GR as a torsion theory. This formulation turns out to have several major advantages over traditional GR when it comes to the quantization of the theory. First, gravity in this theory is not described as a geometric property of spacetime, but as a force represented by torsion. Not only does this formulation of the gravitational interaction put the theory much closer to the well-established gauge theories of the Standard Model (SM), it also does not rely on the equivalence principle. Indeed, it was shown that a version of the theory can be formulated in which the equivalence principle is explicitly violated~\cite{Aldrovandi:2013wha}. Another advantage of the teleparallel formulation is that on a curvature-free geometry a clear separation between gravity and inertia can be achieved and a genuine gravitational field variable can be defined. While the mixing of gravitational and inertial effects is at the core of the geometric description of GR, it is suspected that inertial effects can lead to divergent behavior when being quantized~\cite{Casadio:2021zai}. Therefore, if the equivalence principle needs to be given up at the microscopic level, the clear separation of gravity and inertia achieved in teleparallel gravity might prove to be very advantageous. 
 
The second type of theories we investigate are Poincare gravity models~\cite{Hehl:2023khc,Obukhov:2022khx}, in which both curvature and torsion are non-vanishing. This theory is based on the observation that all fundamental particles of nature correspond to irreducible unitary representations of the Poincare group, which are labeled by mass and spin~\cite{Weinberg:1995mt}. Therefore, in order to treat both mass and spin on an equal footing, the spin density of matter is considered as an additional source of gravity, which leads to the gauging of the full Poincare group rather than just the translation group corresponding to energy and momentum. In contrast to mass, spin tends to average out in macroscopic matter, s.t. a coupling of gravity to spin can only produce deviations from GR at the microscopic level. 
 
The aim of this work is to review the EFT-treatment of GR and other curvature theories, to extend the formalism to theories with torsion and most importantly to provide all the Feynman rules needed for one-loop computations in teleparallel gravity and Poincare gravity. From the one-loop amplitudes one can then extract the leading quantum corrections arising in these theories. Even though we reserve the actual computation  of one-loop amplitudes for follow-up publications~\cite{EFT-Paper2,EFT-Paper3}, we still want to briefly outline the modern approach to these computations in curvature-based gravitational theories. While it is possible to obtain the one-loop amplitudes via the usual Feynman diagram method, this is very cumbersome due to the large number of terms involved in gravitational vertices. Modern computations of these amplitudes make use of the unitarity cut technique~\cite{Bern:1995db,Bern:1998ug,Bern:1998xc,Bern:2011qt,Bern:1994zx,Bern:1996je,Bern:1999ji,Bern:1999bx} to express the one-loop amplitudes in terms of products of tree-level amplitudes. This technique is best suited for amplitudes with massless particles in the loop, which is precisely the situation encountered in the calculation of universal quantum corrections. The tree-level gravitational amplitudes can then be written as products of gauge theory amplitudes via the KLT-relations~\cite{Bjerrum-Bohr:2003utn,Ananth:2007zy,He:2016mzd,Bern:2002kj,Bjerrum-Bohr:2004vlu}. While these relations were originally derived in string theory, they can also be applied to other gravitational theories. Specifically, in~\cite{Bjerrum-Bohr:2003hzh} it was verified that the KLT-relations hold in the EFT of GR. By combining the KLT-relations with the unitarity cut, one can obtain one-loop gravitational amplitudes from well-known tree-level gauge theory amplitudes. The spinor-helicity formalism~\cite{Dixon:2013uaa} can then be used to bring these amplitudes into a compact form. So far, these methods have only been applied to curvature-based gravity theories. At the moment it is unclear whether these methods can be directly applied to theories with non-vanishing torsion or whether a generalization to this case is possible. We hope to report on this issue in the future. On the other hand, the traditional approach making use of Feynman diagrams, despite being more laborious, can be applied to torsion theories in a completely straightforward way.
 
The remainder of this article is organized as follows. We start by introducing our notation and definitions in section \ref{Notation and Definitions}. In section \ref{Gauge Theories of Gravity} we review the formulations of GR, teleparallel gravity and Poincare gravity as gauge theories and discuss various concrete models. In section \ref{Gravity as an Effective Field Theory} we briefly recall the basics of perturbative gravity and comment on higher-order terms appearing in the effective action. Perturbative expressions for all relevant quantities to quartic order will be given in Appendix~\ref{Appendix A}. In section \ref{Gauge-Fixing Procedure and Ghost Contributions} we discuss the Faddeev-Popov gauge-fixing procedure and obtain the gauge-fixing terms, as well as the ghost actions for all theories under investigation. A list of all cubic and quartic ghost vertices can be found in Appendix~\ref{Appendix D1}. After fixing the gauge, in section \ref{Propagators and Degrees of Freedom} we obtain the propagators and extract the physical DOF of the individual models via the spin projector formalism. The kinetic terms, as well as the propagators of all models can be found in the form of spin projector coefficients in the appendices C1 and C2, respectively. In section \ref{Interaction Vertices and Tree-Level Graviton Scattering} we outline the computation of gravitational interaction vertices and use these vertices to calculate the four-graviton scattering amplitude at tree-level. Due to the large number of terms, the gravitational vertices will be given in the supplementary Mathematica notebooks. For theories for which it is known that they reproduce GR at tree-level we find perfect agreement of the amplitudes with the GR-result. Finally, we investigate the coupling of matter to the gravitational theories in section \ref{Matter Coupling} and compute the cubic and quartic gravity-matter vertices. These vertices can be found in Appendix~\ref{Appendix D2}. We conclude this article by discussing our findings and future applications in section \ref{Conclusions}. All results presented in this work can be reproduced via the Mathematica notebooks provided in the supplementary material.


\section{Notation and Definitions} \label{Notation and Definitions}

We use this section to fix our notation and conventions, and to provide the definitions of all relevant geometric quantities. Throughout this work we set $c=\hbar=1$, as well as $\kappa^2 \equiv 8\pi G_N=1$. The (anti-)symmetric operators are denoted by (square-)brackets, e.g. $A_{(\mu\nu)}=\frac{1}{2}(A_{\mu\nu} + A_{\nu\mu})$ and $A_{[\mu\nu]}=\frac{1}{2}(A_{\mu\nu} - A_{\nu\mu})$, respectively.


\subsection{Metric and Tetrad} \label{Metric and Tetrad}

Indices corresponding to the tangent space are denoted by Latin letters, while indices corresponding to the spacetime are denoted by Greek letters. For the tangent space metric we choose the convention $\eta_{a b}=\text{diag}(-1,1,1,1)$. The spacetime metric $g_{\mu \nu}$ is related to the tangent space metric via the tetrad $e^{a}_{\phantom{a} \mu}$ (also often called vielbein or frame field) and its inverse $E_{a}^{\phantom{a} \mu}$ according to 
\begin{equation} \label{smetric}
    g_{\mu \nu} = \eta_{ab} e^{a}_{\phantom{a} \mu} e^{b}_{\ \nu},
\end{equation}
\begin{equation} \label{tmetric}
    \eta_{ab} = g_{\mu \nu} E_{a}^{\phantom{a} \mu} E_{b}^{\phantom{b} \nu},
\end{equation}
which is why the tetrad is often called the 'square root' of the metric. Analogously, for the inverse tangent space and spacetime metrics we have
\begin{equation} \label{sinvmetric}
    g^{\mu \nu} = \eta^{ab} E_{a}^{\phantom{a} \mu} E_{b}^{\phantom{b} \nu},
\end{equation}
\begin{equation} \label{tinvmetric}
    \eta^{ab} = g^{\mu \nu} e^{a}_{\phantom{a} \mu} e^{b}_{\ \nu}.
\end{equation}
The tetrad and its inverse satisfy
\begin{equation} \label{tetradorthogonal1}
    e^{a}_{\phantom{a} \mu} E_{a}^{\phantom{a} \nu} = \delta^{\nu}_{\mu},
\end{equation}
\begin{equation} \label{tetradorthogonal2}
    e^{a}_{\phantom{a} \mu} E_{b}^{\phantom{b} \mu} = \delta^{a}_{b},
\end{equation}
and can be used to convert tangent space indices into spacetime indices and vice versa. The tetrad transforms as a vector under a local Lorentz transformation 
\begin{equation} \label{tetradLorentztrafo}
    e^{a}_{\phantom{a} \mu} \rightarrow \Lambda^{a}_{\ b}(x)e^{b}_{\ \mu}.
\end{equation}
Since the tangent space metric is invariant under Lorentz transformations, i.e.
\begin{equation} \label{metricLorentztrafo}
    \eta_{ab}\Lambda^{a}_{\ c}(x)\Lambda^{b}_{\ d}(x)=\eta_{cd},
\end{equation}
we can see from Eq.~(\ref{smetric}) that the spacetime metric is invariant under local Lorentz transformations. The metric determinant is denoted by $g$ and the tetrad determinant is denoted by $e$. By calculating the determinant of both sides of Eq.~(\ref{smetric}) we can see that $ \text{det}\left(g_{\mu \nu}\right)=-\text{det}\left(e^{a}_{\phantom{a} \mu}\right)^2 $ and \footnote{Restricting $e$ to positive values, i.e. $e=|e|$, in the following guarantees the full equivalence between a metric theory and its representation in terms of tetrads. For a different treatment in loop quantum gravity see e.g.~\cite{rovelli2015covariant}.} 
\begin{equation} \label{detrelation}
  e = \sqrt{-g}.
\end{equation}
%


\subsection{Connections and Covariant Derivatives} \label{Connections and Covariant Derivatives}

We now define covariant derivatives acting on tangent space indices and spacetime indices, respectively:
\begin{equation} \label{tcovD}
    D_{\mu} = \partial_{\mu} + \omega^{ab}_{\ \ \mu}S_{ab},
\end{equation}
\begin{equation} \label{scovD}
    \nabla_{\mu} = \partial_{\mu} + \Gamma^{\alpha \beta}_{\ \ \mu}\mathscr{S}_{\alpha \beta}.
\end{equation}
Here $\omega^{ab}_{\ \ \mu}$ is the spin connection and $\Gamma^{\alpha \beta}_{\ \ \mu}$ is the spacetime connection. The $S_{ab}$ are the generators of Lorentz transformations, taken in the representation appropriate for the field the derivative $D_{\mu}$ acts on, while $\mathscr{S}_{\alpha \beta}$ are the analogues for spacetime tensors. We will choose $S_{ab}$ and $\mathscr{S}_{\alpha \beta}$ in such a way that the action of the covariant derivatives on vector fields takes the standard form
\begin{equation} \label{actiontcovDvector}
    D_{\mu}V^{a}=\partial_{\mu}V^{a}+\omega^{a}_{\ b \mu}V^{b},
\end{equation}
\begin{equation} \label{actionscovDvector}
    \nabla_{\mu}V^{\alpha} = \partial_{\mu}V^{\alpha}+\Gamma^{\alpha}_{\phantom{\alpha} \beta \mu}V^{\beta}.
\end{equation}
More precisely, with this convention the action of $S_{ab}$ on Lorentz vectors and covectors is given by\footnote{Following~\cite{Hehl:2023khc} we note that $S_{ab}$, as operator, acts on everything to it's right.}
\begin{equation} \label{Lorentzgeneratoractionvector}
    [S_{ab},V^{c}] \equiv S_{ab}\left(V^{c} \right) \equiv \left(S_{ab} \right)_{\ d}^{c}V^{d} = -\frac{1}{2}\left( \eta_{ad}\delta^{c}_{b}-\eta_{bd}\delta^{c}_{a} \right)V^{d},
\end{equation}
\begin{equation} \label{Lorentzgeneratoractioncovector}
    [S_{ab},W_{c}] \equiv S_{ab}\left(W_{c} \right) \equiv \left( S_{ab} \right)_{c}^{\ d}W_{d}=\frac{1}{2}\left( \eta_{ac}\delta^{d}_{b} - \eta_{bc}\delta^{d}_{a}  \right)W_{d}.
\end{equation}
This can easily be generalized to higher-rank tensors. For example, the action of $S_{ab}$ on a $(2,0)$-Lorentz tensor is
\begin{equation} \label{Lorentzgeneratoraction2tensor}
    [S_{ab},A^{cd}] \equiv S_{ab}\left( A^{cd} \right) = \left(S_{ab} \right)^{c}_{\ e}A^{ed} + \left(S_{ab} \right)^{d}_{\ e}A^{ce}.
\end{equation}
The Lorentz generators satisfy the commutation relations of the Lorentz algebra~\cite{Hehl:2023khc}:
\begin{equation} \label{Lorentzcommutationrelations}
    \left[ S_{ab}, S_{cd} \right] = \frac{1}{2} \left(  \eta_{ca}S_{bd}-\eta_{cb}S_{ad}-\eta_{da}S_{bc}+\eta_{db}S_{ac} \right).
\end{equation}
The relations between the Lorentz connection and the spacetime connection
\begin{equation} \label{tctosc}
    \omega^{a}_{\ b \mu} = e^{a}_{\phantom{a} \nu}\partial_{\mu} E_{b}^{\phantom{b} \nu} + e^{a}_{\phantom{a} \nu} \Gamma^{\nu}_{\ \alpha \mu} E_{b}^{\phantom{b} \alpha},
\end{equation}
\begin{equation} \label{sctotc}
    \Gamma^{\alpha}_{\phantom{\alpha} \nu \mu} = E_{a}^{\phantom{a} \alpha}\partial_{\mu}e^{a}_{\phantom{a} \nu}+E_{a}^{\phantom{a} \alpha}\omega^{a}_{\ b \mu}e^{b}_{\ \nu},
\end{equation}
imply that the full covariant derivative $\mathscr{D}_{\mu}$ of the tetrad vanishes
\begin{equation} \label{tetradpostulate}
   \mathscr{D}_{\mu}e^{a}_{\phantom{a} \nu} \equiv \partial_{\mu}e^{a}_{\phantom{a} \nu} + \omega^{a}_{\ b \mu}e^{b}_{\ \nu} - \Gamma^{\alpha}_{\phantom{\alpha} \nu \mu}e^{a}_{\phantom{a} \alpha} \equiv 0.
\end{equation}
This is the so-called the 'tetrad postulate'.

These relations ensure that the tetrad is compatible with both covariant derivatives. For example, for a vector field $V$ we have that
\begin{equation} \label{tetradcompatibility}
    D_{\mu}V^{a} = e^{a}_{\phantom{a} \alpha}\nabla_{\mu}V^{\alpha},
\end{equation}
meaning that we can convert indices through covariant derivatives. Note that Eq.~(\ref{tetradcompatibility}) is only valid for vector fields, since for higher-rank tensors the covariant derivatives might act on multiple indices, s.t. the additional terms must be subtracted. For example, for a mixed rank-2 tensor $A^{a \mu}$ we have 
\begin{equation} \label{generaltetradcompatibility}
    D_{\mu}A^{a \nu} = e^{a}_{\phantom{a} \alpha}\left(\nabla_{\mu}A^{\alpha \nu} - \Gamma^{\nu}_{\ \beta \mu}A^{\alpha \beta}\right).
\end{equation}
%
Equation~(\ref{generaltetradcompatibility}) has a very natural interpretation: the second term on the RHS needs to cancel the term produced by the spacetime covariant derivative acting on the second index of $A$, since the tangent space covariant derivative on the LHS only acts on the first index of $A$. This argument can easily be generalized to tensors with arbitrary indices. After converting the covariant derivative one simply has to subtract all terms in which the new covariant derivative acts on indices that the original covariant derivative did not act on. We will only consider connections that are metric-compatible, i.e. those connections satisfying
\begin{equation}\label{metricity}
    \nabla_{\rho}g_{\mu \nu} = 0.
\end{equation}
Using Eqs.~(\ref{smetric}) and (\ref{sctotc}) in (\ref{metricity}), we find 
\begin{equation}
    \omega^{ab}_{\ \ \mu}=-\omega^{ba}_{\ \ \mu},
\end{equation}
i.e. every spin connection corresponding to a metric-compatible spacetime connection is anti-symmetric in its first two indices and thus a Lorentz connection.


\subsection{Curvature and Torsion} \label{Curvature and Torsion}

The curvature (or Riemann tensor) of a connection is defined as 
\begin{equation} \label{mixedcurvature}
    R^{ab}_{\ \ \mu \nu} = \partial_{\mu}\omega^{ab}_{\ \ \nu} - \partial_{\nu}\omega^{ab}_{\ \ \mu} + \omega^{a}_{\ e \mu}\omega^{eb}_{\ \ \nu} - \omega^{a}_{\ e \nu}\omega^{eb}_{\ \ \mu}.
\end{equation}
One can obtain a purely spacetime-indexed curvature by contracting the first two indices with inverse tetrads, which upon using the relation Eq.~(\ref{tctosc}) reads
\begin{equation} \label{spacetimecurvature}
    R^{\alpha \beta}_{\ \ \mu \nu} = \partial_{\mu}\Gamma^{\alpha \beta}_{\ \ \nu} - \partial_{\nu}\Gamma^{\alpha \beta}_{\ \ \mu} + \Gamma^{\alpha}_{\phantom{\alpha} \rho \mu}\Gamma^{\rho \beta}_{\ \ \nu} - \Gamma^{\alpha}_{\phantom{\alpha} \rho \nu}\Gamma^{\rho \beta}_{\ \ \mu}.
\end{equation}
By contracting indices of the Riemann tensor one obtains the the Ricci tensor
\begin{equation} \label{Riccitensor}
    R_{\mu \nu}= R^{\alpha}_{\phantom{\alpha} \mu \alpha \nu}
\end{equation}
and the Ricci scalar
\begin{equation} \label{Ricciscalar}
    R = R^{\alpha}_{\phantom{\alpha} \alpha}.
\end{equation}
From Eq.~(\ref{mixedcurvature}) one can see that the Riemann tensor is anti-symmetric in its last two indices. In the presence of torsion this anti-symmetry in the last two indices is the only symmetry of the Riemann tensor. Then, the Ricci tensor Eq.~(\ref{Riccitensor}) does not have any symmetries at all. In contrast, if the torsion vanishes, one can show by evaluating $\left[\nabla_{\mu},\nabla_{\nu} \right]g_{\alpha \beta}=0$ that the Riemann tensor is also anti-symmetric in the first two indices. Moreover, in this case the Riemann tensor is also symmetric under the exchange of the first two indices with the last two~\cite{Wald:1984rg}, i.e.
\begin{equation} \label{Riemannpairsymmetry}
    R_{\alpha \beta \mu \nu} = R_{\mu \nu \alpha \beta}
\end{equation}
and in addition also
\begin{equation} \label{Riemannpairsymmetry}
    R^{\alpha}_{\phantom{\alpha} [\beta \mu \nu]} = 0
\end{equation}
holds. It then follows that for vanishing torsion the Ricci tensor is symmetric in its indices. The torsion of a connection is defined as
\begin{equation} \label{mixedtorsion}
    T^{a}_{\phantom{a} \mu \nu} = \partial_{\mu}e^{a}_{\phantom{a} \nu} - \partial_{\nu}e^{a}_{\phantom{a} \mu} + \omega^{a}_{\ e \mu}e^{e}_{\ \nu} - \omega^{a}_{\ e \nu}e^{e}_{\ \mu}
\end{equation}
and is anti-symmetric in its last two indices. Similar to the curvature, one can also obtain a purely spacetime-indexed version of the torsion, which upon using Eq.~(\ref{tctosc}) reads
\begin{equation} \label{spacetimetorsion}
    T^{\alpha}_{\phantom{\alpha} \mu \nu} = \Gamma^{\alpha}_{\phantom{\alpha} \nu \mu} - \Gamma^{\alpha}_{\phantom{\alpha} \mu \nu}.
\end{equation}
From this expression it is clear that for a connection with vanishing torsion, the spacetime connection will be symmetric in its last two indices. Using the torsion one can also construct the contorsion (or contortion) tensor
\begin{equation} \label{spacetimecontorsion}
    K^{\alpha}_{\phantom{\alpha} \mu \nu} = \frac{1}{2}\left(T^{\ \alpha}_{ \nu \ \ \mu} + T^{\ \alpha}_{ \mu \ \ \nu} - T^{\alpha}_{\phantom{\alpha} \mu \nu} \right)
\end{equation}
In contrast to the torsion tensor, the contorsion is anti-symmetric in its first two indices. By applying the covariant derivative Eq.~(\ref{tcovD}) to the curvature Eq.~(\ref{mixedcurvature}) and the torsion Eq.~(\ref{mixedtorsion}) and summing over cyclic permutations of indices, one can show that these tensors satisfy the two Bianchi identities
\begin{equation} \label{tBianchi1}
    D_{[\mu}T^{a}_{\phantom{a} \nu \rho]} = R^{a}_{\ [\mu \nu \rho]},
\end{equation}
\begin{equation} \label{tBianchi2}
    D_{[\mu}R^{ab}_{\phantom{ab} \nu \rho]} = 0.
\end{equation}
Using the appropriate generalizations of Eq.~(\ref{generaltetradcompatibility}), one can rewrite these identities for purely spacetime-indexed quantities as
\begin{equation} \label{sBianchi1}
    \nabla_{[\mu}T^{\alpha}_{\phantom{\alpha} \nu \rho]} = R^{\alpha}_{\phantom{\alpha} [\mu \nu \rho]} + T^{\alpha}_{\phantom{\alpha} [\mu |\beta|}T^{\beta}_{\phantom{\alpha} \nu \rho]},
\end{equation}
\begin{equation} \label{sBianchi2}
    \nabla_{[\mu}R^{\alpha\beta}_{\phantom{\alpha\beta} \nu \rho]} = R^{\alpha\beta}_{\phantom{\alpha\beta} [\mu |\gamma|}T^{\gamma}_{\phantom{\gamma} \nu \rho]}.
\end{equation}
In the case of vanishing torsion, these two identities reduce to the well-known Bianchi identities of GR.


\subsection{Levi-Civita and Weitzenböck Connection} \label{Levi-Civita and Weitzenböck Connection}

There are two specific connections that play a fundamental role in the theories treated in this work. The first one is the Levi-Civita connection, which is the unique connection that is both metric-compatible and torsion-free. We will denote quantities corresponding to this connection with a °. The Levi-Civita spacetime connection is called the Christoffel symbols and can be expressed purely in terms of the spacetime metric as~\cite{Wald:1984rg}
\begin{equation} \label{Christoffel}
    \mathring{\Gamma}^{\alpha}_{\phantom{\alpha} \mu \nu} = \frac{1}{2}g^{\alpha \beta}\left( \partial_{\mu}g_{\beta \nu} + \partial_{\nu}g_{\mu \beta} - \partial_{\beta}g_{\mu \nu} \right).
\end{equation}
Since the connection has vanishing torsion, the Christoffels are symmetric in their last two indices. The corresponding spin connection can be expressed purely in terms of the tetrad as (\cite{Kiriushcheva:2009tg})
%
\begin{equation} \label{LeviCivitaspinconnection}
    \mathring{\omega}^{ab}_{\phantom{ab}\mu} = \frac{1}{2} \eta^{ac}E_{c}^{\phantom{c}\nu} \left( \partial_{\mu}e^{b}_{\phantom{b}\nu} - \partial_{\nu}e^{b}_{\phantom{b}\mu}  \right) -\frac{1}{2} \eta^{bc}E_{c}^{\phantom{c}\nu} \left( \partial_{\mu}e^{a}_{\phantom{a}\nu} - \partial_{\nu}e^{a}_{\phantom{a}\mu}  \right)  -\frac{1}{2}\eta^{ac}\eta^{bd}\eta_{fg}e^{g}_{\phantom{g}\mu} E_{c}^{\phantom{c}\rho}E_{d}^{\phantom{d}\sigma} \left( \partial_{\rho}e^{f}_{\phantom{f}\sigma} - \partial_{\sigma}e^{f}_{\phantom{f}\rho} \right).
\end{equation}
It is a well-known fact originally derived by Cartan and discussed e.g. in~\cite{Hehl:1976kj} that every connection can be decomposed into the Levi-Civita connection and the contorsion tensor of the original connection. For the spacetime connection this reads
\begin{equation} \label{sconnectionrelation}
    \Gamma^{\alpha}_{\phantom{\alpha} \mu \nu} = \mathring{\Gamma}^{\alpha}_{\phantom{\alpha} \mu \nu} + K^{\alpha}_{\phantom{\alpha} \mu \nu}.
\end{equation}
By using Eq.~(\ref{sctotc}) one can obtain a similar relation for the spin connection\footnote{We note that for connections with non-metricity (i.e. $\nabla_{\rho}g_{\mu \nu} \neq 0$) an additional contribution, the so-called disformation tensor appears in Eqs.~(\ref{sconnectionrelation}) and (\ref{tconnectionrelation}). However, as mentioned before, such connections will not be considered herein.}
\begin{equation} \label{tconnectionrelation}
    \omega^{ab}_{\ \ c} = \mathring{\omega}^{ab}_{\ \ c} + K^{ab}_{\ \ c},
\end{equation}
where $K^{ab}_{\ \ c}$ is the purely tangent space-indexed contorsion tensor obtained from Eq.~(\ref{spacetimecontorsion}) by suitable tetrad contractions. Using the relation Eq.~(\ref{sconnectionrelation}) in Eq.~(\ref{spacetimecurvature}) one can express the Riemann tensor of an arbitrary connection in terms of the Levi-Civita Riemann tensor via
\begin{equation} \label{Riemannrelation}
    R^{\alpha}_{\phantom{\alpha} \beta \mu \nu} = \mathring{R}^{\alpha}_{\phantom{\alpha} \beta \mu \nu} + Q^{\alpha}_{\phantom{\alpha} \beta \mu \nu},
\end{equation}
with the tensor $Q$ being given by
\begin{equation} \label{Qtensor}
\begin{split}
    Q^{\alpha}_{\phantom{\alpha} \beta \mu \nu} = \ &\partial_{\mu}K^{\alpha}_{\phantom{\alpha} \beta \nu} - \partial_{\nu}K^{\alpha}_{\phantom{\alpha} \beta \mu} + \Gamma^{\alpha}_{\phantom{\alpha} \rho \mu}K^{\rho}_{\ \beta \nu} - \Gamma^{\alpha}_{\phantom{\alpha} \rho \nu}K^{\rho}_{\ \beta \mu} \\
    -& \Gamma^{\rho}_{\ \beta \mu}K^{\alpha}_{\phantom{\alpha} \rho \nu} + \Gamma^{\rho}_{\ \beta \nu}K^{\alpha}_{\phantom{\alpha} \rho \mu} + K^{\alpha}_{\phantom{\alpha} \rho \nu}K^{\rho}_{\ \beta \mu} - K^{\alpha}_{\phantom{\alpha} \rho \mu}K^{\rho}_{\ \beta \nu}.
\end{split}
\end{equation}
Contracting this equation twice yields an analogous relation for the Ricci scalars
\begin{equation} \label{Qscalarrelation}
    R = \mathring{R} + Q,
\end{equation}
where $Q=Q^{\alpha \beta}_{\phantom{\alpha \beta} \alpha \beta}$. The second connection we consider is a connection with vanishing curvature, which is called the Weitzenböck connection. Quantities corresponding to this connection will be denoted with a $\dot{}$. We start by noting that the spin connection transforms under a local Lorentz transformation as~\cite{Aldrovandi:2013wha}
\begin{equation} \label{spinconnectionLorentztrafo}
    \dot{\omega}^{a}_{\ b \mu} = \Lambda^{a}_{\ c}(x)\dot{\omega}'^{c}_{\ \ d \mu}\Lambda_{b}^{\phantom{b} d}(x) + \Lambda^{a}_{\ c}(x)\partial_{\mu}\Lambda_{b}^{\phantom{b} c}(x),
\end{equation}
which is obtained by using that the corresponding spacetime connection Eq.~(\ref{sctotc}) is invariant under local Lorentz transformations\footnote{For a Levi-Civita connection this is immediately apparent, since the space-time metric is Lorentz invariant (see Eqs.~(\ref{smetric}), (\ref{sinvmetric}) and (\ref{Christoffel})).}. In the absence of curvature, it is possible to work in a frame in which $\dot{\omega}'^{c}_{\ \ d \mu}=0$, which we refer to as an inertial frame. The Lorentz-transformed spin connection is then given by
\begin{equation}
    \dot{\omega}^{a}_{\ b \mu} =\Lambda^{a}_{\ c}(x)\partial_{\mu}\Lambda_{b}^{\phantom{b} c}(x).
\end{equation}
Thus, in contrast to the Levi-Civita connection there is no unique Weitzenböck connection, but rather an infinite family of such connections related by local Lorentz transformations. Since the spacetime connection is invariant under local Lorentz transformations, we can simply choose $\Lambda^{a}_{\ b}(x)=const.$ to achieve $\dot{\omega}^{ab}_{\ \ \mu}=0$. It is this specific choice which we refer to as the Weitzenböck connection in this work. By applying Eq.~(\ref{sctotc}) we find that the corresponding spacetime connection then is
\begin{equation} \label{Weitzenböckconnection}
    \dot{\Gamma}^{\alpha}_{\phantom{\alpha} \mu \nu} = E_{a}^{\phantom{a} \alpha}\partial_{\nu}e^{a}_{\phantom{a} \mu},
\end{equation}
and the torsion tensor Eq.~(\ref{spacetimetorsion}) reduces to
\begin{equation} \label{Weitzenböcktorsion}
    \dot{T}^{\alpha}_{\phantom{\alpha} \mu \nu} = E_{a}^{\phantom{a} \alpha}\partial_{\mu}e^{a}_{\phantom{a} \nu} - E_{a}^{\phantom{a} \alpha}\partial_{\nu}e^{a}_{\phantom{a} \mu}.
\end{equation}
The corresponding torsion with mixed indices is simply given by
\begin{equation} \label{Weitzenböckmixedtorsion}
    \dot{T}^{a}_{\phantom{a} \mu \nu} = \partial_{\mu}e^{a}_{\phantom{a} \nu} - \partial_{\nu}e^{a}_{\phantom{a} \mu}.
\end{equation}


\section{Gauge Theories of Gravity} \label{Gauge Theories of Gravity}

The gravitational theories analyzed in this work can be distinguished by 
two main properties\footnote{We note again that we do not analyze theories with non-metricity (i.e. $\nabla_{\rho}g_{\mu \nu} \neq 0$) herein.}. The first one is the type of connection used to define the theory. Pure curvature theories are naturally formulated in terms of the Levi-Civita connection. On the other hand, teleparallel gravity makes use of the Weitzenböck connection. Finally, in a theory with both curvature and torsion the connection becomes an independent field and thus remains unspecified. The second property regards the symmetry group that is chosen to be gauged. If one wants to treat gravity as an effective field theory, it is advantageous to first formulate the gravitational theory as a gauge theory. In contrast to standard gauge theories, in the case of gravity one does not gauge an internal symmetry group, but the group of spacetime symmetries  itself (or a subgroup thereof). Even though the gauge structures of GR and teleparallel gravity can be understood as special cases of the gauge structure of Poincare gravity, we find it to be more pedagogical to first deal with the former two theories and then generalize this discussion to Poincare gravity. We will also present various concrete models that we wish to analyze in the subsequent sections.


\subsection{Curvature Theories} \label{Curvature Theories}


\subsubsection{Gauge Structure of General Relativity} \label{Gauge Structure of General Relativity}

For our presentation of GR as a gauge theory we follow~\cite{Donoghue:2017pgk}. In GR, the gravitational field is sourced by the energy-momentum tensor of matter, the divergence of which encodes the conservation of energy and momentum in SR. The latter are the conserved charges associated with the global symmetry of spacetime translations
\begin{equation} \label{spacetimetranslation}
    x^{\mu} \rightarrow x'^{\mu}= x^{\mu}+a^{\mu}.
\end{equation}
In order to formulate GR as a gauge theory, this global symmetry now needs to be gauged, i.e. we consider the local transformations
\begin{equation} \label{localspacetimetranslation}
    x^{\mu} \rightarrow x'^{\mu} = x^{\mu}+a^{\mu}(x).
\end{equation}
The vanishing covariant divergence of the energy-momentum tensor of matter encodes now the local energy-momentum balance between matter and gravitation. Since the above is equivalent to $x^{\mu}\rightarrow \tilde{x}^{\mu}(x)$ for an arbitrary $\tilde{x}^{\mu}(x)$, these transformations are often referred to as general coordinate transformations (GCT). A general $(p,q)$-tensor $A$ transforms under a general coordinate transformation as~\cite{Wald:1984rg}
\begin{equation} \label{GCT}
    \tilde{A}^{\mu_{1}\dots \mu_{p}}_{\nu_{1}\dots \nu_{q}} = \frac{\partial \tilde{x}^{\mu_{1}}}{\partial x^{\alpha_{1}}} \dots \frac{\partial \tilde{x}^{\mu_{p}}}{\partial x^{\alpha_{p}}} \frac{\partial x^{\beta_{1}}}{\partial \tilde{x}^{\nu_{1}}} \dots \frac{\partial x^{\beta_{q}}}{\partial \tilde{x}^{\nu_{q}}}  A^{\alpha_{1}\dots \alpha_{p}}_{\beta_{1}\dots \beta_{q}}.
\end{equation}
On the other hand, partial derivatives of tensor fields do not transform covariantly under general coordinate transformations\footnote{The only exception are partial derivatives of scalar fields.}. In order to compensate for this non-tensorial transformation behavior, one replaces all partial derivatives with the covariant derivatives defined in Eq.~(\ref{scovD}), with the spacetime connection being given by the Christoffel symbols Eq.~(\ref{Christoffel})\footnote{Geometrically, the reason for this non-tensorial transformation behavior of partial derivatives of tensors is due to it relating tensor components at infinitesimally separated points of the manifold.}. Like any connection, the Christoffels transform inhomogeneously under GCT's as well~\cite{padmanabhan2010gravitation}:
\begin{equation} \label{GTCChristoffel}
    \tilde{\mathring{\Gamma}}^{\lambda}_{\ \mu \nu} = \frac{\partial \tilde{x}^{\lambda}}{\partial x^{\alpha}}\frac{\partial x^{\beta}}{\partial \tilde{x}^{\mu}}\frac{\partial x^{\gamma}}{\partial \tilde{x}^{\nu}}\mathring{\Gamma}^{\alpha}_{\phantom{\alpha} \beta \gamma} - \frac{\partial^2 \tilde{x}^{\lambda}}{\partial x^{\beta} \partial x^{\gamma}}\frac{\partial x^{\beta}}{\partial \tilde{x}^{\mu}}\frac{\partial x^{\gamma}}{\partial \tilde{x}^{\nu}}.
\end{equation}
The second term in Eq.~(\ref{GTCChristoffel}) precisely cancels the inhomogeneous term arising in the transformation of the partial derivative of a tensor, s.t. the covariant derivative of a tensor transforms according to Eq.~(\ref{GCT}). This transformation behavior ensures that any scalar expression constructed from tensors and covariant derivatives is invariant under local GCT's. The commutator of covariant derivatives now defines the gravitational field strength. For a scalar field we get
\begin{equation} \label{GRcovDcommutatorscalar}
\begin{split}
    \left[\mathring{\nabla}_{\mu}, \mathring{\nabla}_{\nu} \right] \phi = \mathring{T}^{\alpha}_{\phantom{\alpha} \mu \nu}\partial_{\alpha}\phi = 0,
\end{split}
\end{equation}
which vanishes since the torsion of the Levi-Civita connection is zero. On the other hand, for a general rank $(p,q)$-tensor we get
\begin{equation} \label{GRcovDcommutatorgeneral}
    \left[\mathring{\nabla}_{\mu}, \mathring{\nabla}_{\nu} \right] A^{\alpha_{1}\dots \alpha_{p}}_{\beta_{1}\dots \beta_{q}} = \mathring{R}^{\alpha_{1}}_{\ \gamma \mu \nu}A^{\gamma \dots \alpha_{p}}_{\beta_{1}\dots \beta_{q}} + \dots + \mathring{R}^{\alpha_{p}}_{\ \gamma \mu \nu}A^{\alpha_{1} \dots \alpha_{p-1} \gamma}_{\beta_{1}\dots \beta_{q}} - \mathring{R}^{\gamma}_{\ \beta_{1}\mu \nu}A^{\alpha_{1}\dots \alpha_{p}}_{\gamma\dots \beta_{q}} - \dots - \mathring{R}^{\gamma}_{\ \beta_{q}\mu \nu}A^{\alpha_{1}\dots \alpha_{p}}_{\beta_{1}\dots \beta_{q-1} \gamma}.
\end{equation}
From this we can identify the Riemann tensor as the gravitational field strength. We have thus constructed GR as a gauge theory for the spacetime translation group, or alternatively for the group of general coordinate transformations. Other curvature theories are based on the same gauge structure and only differ in the choice of the action.


\subsubsection{Curvature Models} \label{Curvature Models}

As we have seen in the previous section, any scalar expression constructed from tensors and covariant derivatives will be invariant under GCT's. Since the curvature is the field strength of the connection, which in turn is obtained from the metric, the gravitational action should be constructed from the Riemann tensor. It is important to note that in order for the action to be gauge invariant, one must also replace the flat measure in the integral with the appropriate generalization~\cite{Wald:1984rg}
\begin{equation} \label{GRmeasure}
    \int d^4x \rightarrow \int d^4x \sqrt{-g}.
\end{equation}
In addition to the invariance of the gravitational action, one also needs to ensure that the action of matter fields coupled to gravity is invariant under the corresponding gauge symmetry. However, for now we restrict ourselves to the pure gravity theory and postpone the discussion of matter coupling to section \ref{Matter Coupling}. At linear order in the contraction of the Riemann tensor to a scalar\footnote{This corresponds to the second order w.r.t. derivatives of the metric.} there is only one action that can be constructed from the curvature, which is
\begin{equation} \label{GRaction}
    S_{GR}=\frac{1}{2}\int d^4x \sqrt{-g} \mathring{R}.
\end{equation}
This is the well-known Einstein-Hilbert action underlying GR. We neglect the possibility of a cosmological constant term, since in the setting of perturbative gravity this term is too small to provide any measurable effects~\cite{Donoghue:2017pgk}. The EOM are obtained by varying the above action w.r.t. the metric. For the variation of the square root of the metric determinant and the Ricci scalar we have~\cite{Wald:1984rg}
\begin{equation} \label{variationmetricdeterminant}
    \delta \sqrt{-g}=-\frac{1}{2}\sqrt{-g}g_{\mu \nu}\delta g^{\mu \nu},
\end{equation}
\begin{equation} \label{variationRicciscalar}
    \delta \mathring{R} = \mathring{R}_{\mu \nu}\delta g^{\mu \nu} + \text{surface term}.
\end{equation}
The variation of the action Eq.~(\ref{GRaction}) then is
\begin{equation} \label{variationGRaction}
    \delta S_{GR} = \frac{1}{2}\int d^4x \sqrt{-g} \left[ -\frac{1}{2}g_{\mu \nu}\mathring{R} + \mathring{R}_{\mu \nu} \right]\delta g^{\mu \nu},
\end{equation}
from which we can read off the vacuum Einstein-equations
\begin{equation} \label{GREOM}
    \mathring{R}_{\mu \nu} -\frac{1}{2}\mathring{R} g_{\mu \nu}=0.
\end{equation}
While the Einstein-Hilbert action describes the simplest curvature theory, one can also think of curvature models constructed from higher powers of the Riemann tensor. Recall that in the absence of torsion the Ricci tensor is symmetric, while the Riemann tensor is anti-symmetric in its first two indices, anti-symmetric in its last two indices and symmetric under the exchange of both index pairs. Consequently, at quadratic order there are three different terms that can be constructed from the curvature, which are $\mathring{R}^2$, $\mathring{R}^{\mu \nu}\mathring{R}_{\mu \nu}$ and $\mathring{R}^{\mu \nu \alpha \beta}\mathring{R}_{\mu \nu \alpha \beta}$. These three terms are however not independent, since in four dimension one has the Gauss-Bonnet-identity~\cite{hayashi1981gravity,nieh1980gauss,babourova1996gauss,Obukhov:2022khx}
\begin{equation} \label{GBidentity}
    \mathring{R}^{\alpha \beta \mu \nu}\mathring{R}_{\mu \nu \alpha \beta} - 4 \mathring{R}^{\nu \mu}\mathring{R}_{\mu \nu} + \mathring{R}^2 = \mathscr{T},
\end{equation}
where $\mathscr{T}$ is a surface term that does not change the EOM and can thus be dropped. This allows one to express one of the quadratic curvature terms via of the other two. Denoting by $\mathring{W}_{\mu \nu \alpha \beta}$ the Weyl-tensor, which is the traceless part of the Riemann tensor, we can write the squared Riemann term as~\cite{Basile:2024oms}
\begin{equation} \label{RiemanntoWeyl}
    \mathring{R}^{\mu \nu \alpha \beta}\mathring{R}_{\mu \nu \alpha \beta} = \mathring{W}^{\mu \nu \alpha \beta}\mathring{W}_{\mu \nu \alpha \beta} +2 \mathring{R}^{\mu \nu}\mathring{R}_{\mu \nu}-\frac{1}{3}\mathring{R}^2.
\end{equation}
 After replacing the Riemann tensor with the Weyl-tensor, the Gauss-Bonnet identity Eq.~(\ref{GBidentity}) reads~\cite{Basile:2024oms}
\begin{equation} \label{WeylGBidentity}
    \mathring{W}^{\mu \nu \alpha \beta}\mathring{W}_{\mu \nu \alpha \beta}-2\mathring{R}^{\mu \nu}\mathring{R}_{\mu \nu}+\frac{2}{3}\mathring{R}^2=\mathscr{T}.
\end{equation}
After eliminating the squared Ricci tensor, the most general action at quadratic order is
\begin{equation} \label{QGaction0}
    \tilde{S}_{QG} = \int d^4x \sqrt{-g} \left[\frac{1}{2}\mathring{R}+\frac{c_0}{12}\mathring{R}^2-\frac{c_2}{4}\mathring{W}^{\mu \nu \alpha \beta}\mathring{W}_{\mu \nu \alpha \beta} \right].
\end{equation}
This is the action of Quadratic Gravity (QG). Later on we will see that the squared Ricci scalar gives rise to an additional massive scalar field, while the squared Weyl term gives rise to a massive spin-2 field. While the above form of the action is very transparent regarding the encoding of the new DOF, for computational reasons we choose to eliminate the squared Weyl-term rather than the squared Ricci tensor by the means of Eq.~(\ref{WeylGBidentity}). We do however keep the parametrization of the terms as in Eq.~(\ref{QGaction0}), since this choice allows for a straightforward identification of the new DOF. After eliminating $\mathring{W}^{\mu \nu \alpha \beta}\mathring{W}_{\mu \nu \alpha \beta}$, one arrives at
\begin{equation} \label{QGaction}
    S_{QG} = \int d^4x \sqrt{-g} \left[\frac{1}{2}\mathring{R}+\frac{1}{12}\left(c_0+2c_2 \right)\mathring{R}^2 -\frac{c_2}{2}\mathring{R}^{\mu \nu}\mathring{R}_{\mu \nu} \right].
\end{equation}
Due to the additional derivatives in the quadratic curvature terms, the propagator of QG falls off with $\frac{1}{p^4}$ instead of $\frac{1}{p^2}$ as in GR, and the additional momentum suppression is sufficient to render the theory renormalizable~\cite{Stelle:1976gc}. In fact, it has been shown that QG is the unique theory in four dimensions that is strictly renormalizable while preserving the structures of GR, more precisely the metric compatibility, vanishing torsion and the invariance under GCT's~\cite{Basile:2024oms}. The renormalizability of the theory does however come at the cost of introducing a spin-2 ghost to the spectrum, which leads to issues like the violation of causality or unitarity. For more information on quadratic gravity, see e.g.~\cite{Salvio:2018crh,Donoghue:2021cza,Basile:2024oms}. 
 
Already at quadratic order, numerical computations become increasingly cumbersome. At the cubic level, such computations turn out to be completely unfeasible. The only exception are models consisting of higher powers of the Ricci scalar like $f(R)$-gravity~\cite{Sotiriou:2008rp}. For this reason, even though cubic curvature theories have been investigated in the literature~\cite{Oliva:2010eb,Oliva:2010zd,Metsaev:1986yb,Sisman:2011gz}, with the exception of $f(R)$-gravity we will restrict to at most quadratic curvature theories. Since we will only be interested in interaction vertices with at most four fields, we can restrict to terms that are at most quartic in the curvature. Also, we do not consider any inverse powers of the Ricci scalar here. The action of $f(R)$-gravity then is 
\begin{equation} \label{fRaction}
    S_{f(R)} = \int d^4x \sqrt{-g} \left[ \frac{1}{2}\mathring{R} + \frac{c_0}{12}\mathring{R}^2 + c_1\mathring{R}^3 +c_2\mathring{R}^4 \right].
\end{equation}
The coefficient of the $\mathring{R}^2$-term is the same as in the QG-action and will again be convenient when analyzing the new degrees of freedom. For more information on $f(R)$-gravity, see e.g.~\cite{Sotiriou:2008rp,DeFelice:2010aj}. To conclude our discussion of pure curvature theories, we want to note that all the models given above can also be formulated in terms of the tetrad instead of the metric, by making use of the relations given in section \ref{Notation and Definitions}. 


\subsection{Torsion Theories} \label{Torsion Theories}


\subsubsection{Gauge Structure of Teleparallel Gravity} \label{Gauge Structure of Teleparallel Gravity}

We closely follow~\cite{Aldrovandi:2013wha} in our discussion of the gauge structure of teleparallel gravity. This theory is based on the curvature-free Weitzenböck connection. The corresponding geometric quantities can be expressed purely in terms of the tetrad, which therefore plays the role of the fundamental field variable. In teleparallel gravity it is again the group of spacetime translations that is gauged, although this is done in a slightly different fashion than in GR. Recall that in gauge theories like electromagnetism, gauge transformations take place in the fibers of a principal bundle, with spacetime as the base manifold. In the case of gravity, the fibers at each point of spacetime are the tangent spaces, i.e. the theory is defined in the tangent bundle. Thus, in order to work closer to the standard gauge theory paradigm, instead of gauging spacetime translations Eq.~(\ref{spacetimetranslation}), in teleparallel gravity one starts with translations on the tangent space
\begin{equation} \label{tangenttranslation}
    x^{a} \rightarrow x'^{a}=x^{a}+\epsilon^{a}.
\end{equation}
These translations are generated by the differential operators
\begin{equation} \label{teleparalleltranslationgenerator}
    P_{a} = \partial_{a},
\end{equation}
which satisfy the commutation relations $\left[ P_{a},P_{b} \right] = 0$, i.e. the translation group on the tangent space is abelian. We will now investigate the transformation behavior of a source field $\Psi$ representing an unspecified matter field. Note that the source field is defined on the tangent space, $\Psi \equiv \Psi\left(x^{a}(x^{\mu})\right)$, meaning that it depends on the tangent space coordinates, which themselves depend on the spacetime coordinates. In contrast, geometric quantities like the tetrad only depend on the spacetime coordinates, so the partial derivative $\partial_{a}$ only acts on the source field\footnote{We note that the dependence of the tetrad $e^{a}_{\phantom{a}\mu}$ on the tangent space coordinates via its index $a$ does not affect that.}. Under an infinitesimal translation, the source field transforms as
\begin{equation} \label{translationtrafosource}
    \delta \Psi = \epsilon^{a} \partial_{a}\Psi.
\end{equation}
If we now promote the translations to local transformations, the partial derivative of the source field again transforms non-covariantly. In order to compensate for this non-covariant transformation behavior, one introduces the covariant derivative
\begin{equation} \label{teleparallelcovD}
    \tilde{\dot{D}}_{\mu}\Psi = \partial_{\mu}\Psi + B^{a}_{\phantom{a} \mu}\partial_{a}\Psi,
\end{equation}
where the gauge potential $B^{a}_{\phantom{a} \mu}$ transforms according to
\begin{equation} \label{teleparallelgaugepotentialtrafo}
    \delta B^{a}_{\phantom{a} \mu} = -\partial_{\mu}\epsilon^{a},
\end{equation}
so that 
\begin{equation} 
    \delta(\tilde{\dot{D}}_{\mu} \Psi) = \epsilon^{a} \partial_{a}\tilde{\dot{D}}_{\mu}\Psi.
\end{equation}
Let us denote by $\tilde{e}^{a}_{\phantom{a} \mu}$ a tetrad corresponding to a frame with no inertial or gravitational effects, meaning that it can be written as $\tilde{e}^{a}_{\phantom{a} \mu}=\partial_{\mu}\tilde{x}^a$ for some coordinates $\tilde{x}^a$. Then, due to $\partial_{\mu}\Psi=\tilde{e}^{a}_{\phantom{a} \mu}\partial_{a}\Psi$ one can also write the covariant derivative Eq.~(\ref{teleparallelcovD}) in the form
\begin{equation} \label{teleparallelcovDtetrad}
    \tilde{\dot{D}}_{\mu}\Psi = e^{a}_{\phantom{a} \mu}\partial_{a}\Psi
\end{equation}
with 
\begin{equation} \label{teleparallelfulltetrad}
    e^{a}_{\phantom{a} \mu} = \tilde{e}^{a}_{\phantom{a} \mu} + B^{a}_{\phantom{a} \mu}.
\end{equation}
Thus, in order to generalize the partial derivative to the appropriate covariant derivative, one simply adds to the non-gravitational tetrad $\tilde{e}^{a}_{\phantom{a} \mu}$ the gravitational gauge potential $B^{a}_{\phantom{a} \mu}$. This is the translational coupling prescription of teleparallel gravity. A comment is in order. In teleparallel gravity, one of the core principles is the clear separation of gravitational and inertial effects. This is achieved by encoding the gravitational effects in the tetrad, while the inertial effects are encoded in the spin connection. By inertial effects we here mean fictitious forces arising in an accelerated coordinate system. Recall from section \ref{Levi-Civita and Weitzenböck Connection} that in the absence of curvature we can always work in a frame in which the spin connection vanishes. The tangent space covariant derivative Eq.~(\ref{tcovD}) then reduces to a partial derivative. However, in the presence of gravity the tangent space covariant derivative also needs to account for gravitational effects, which is precisely what is done in Eq.~(\ref{teleparallelcovD}) by adding the gravitational gauge potential. The covariant derivative $\tilde{\dot{D}}$ thus differs from the covariant derivative defined in Eq.~(\ref{tcovD}), since the former encodes the gravitational effects, while the latter encodes the inertial effects originating from the coordinates used. By making use of Eq.~(\ref{teleparallelgaugepotentialtrafo}) and taking into account that $\delta x^{a}=\epsilon^{b}\partial_{b}x^{a}=\epsilon^{a}$ we find
\begin{equation}
    \delta e^{a}_{\phantom{a} \mu}=0,
\end{equation}
i.e. the gravitational tetrad is invariant under local translations. Acting with the commutator of two covariant derivatives on the source field $\Psi$ yields
\begin{equation} \label{teleparallelcovDcommutatorsource}
    \left[\tilde{\dot{D}}_{\mu},\tilde{\dot{D}}_{\nu}  \right]\Psi = \dot{T}^{a}_{\phantom{a} \mu \nu}\partial_{a}\Psi,
\end{equation}
where the torsion is given by
\begin{equation} \label{Weitzenböckreducedtorsion}
    \dot{T}^{a}_{\phantom{a} \mu \nu} = \partial_{\mu}B^{a}_{\phantom{a} \nu} - \partial_{\nu}B^{a}_{\phantom{a} \mu}.
\end{equation}
For a tetrad corresponding to an inertial frame we have that 
\begin{equation} \label{inertialtorsion}
    \partial_{\mu}\tilde{e}^{a}_{\phantom{a} \nu} - \partial_{\nu}\tilde{e}^{a}_{\phantom{a} \mu} = 0,
\end{equation}
and we can rewrite Eq.~(\ref{Weitzenböckreducedtorsion})
as
\begin{equation}
    \dot{T}^{a}_{\phantom{a} \mu \nu} = \partial_{\mu}\left(\tilde{e}^{a}_{\phantom{a} \nu} + B^{a}_{\phantom{a} \nu}  \right) - \partial_{\nu}\left(\tilde{e}^{a}_{\phantom{a} \mu} + B^{a}_{\phantom{a} \mu}  \right) = \partial_{\mu}e^{a}_{\phantom{a} \nu} - \partial_{\nu}e^{a}_{\phantom{a} \mu},
\end{equation}
which coincides with the Weitzenböck torsion Eq.~(\ref{Weitzenböckmixedtorsion}). Since the gravitational tetrad is invariant under local translations, the same is true for the Weitzenböck torsion. At this point it is important to note that the above coupling prescription is only the translational part of the full gravitational coupling prescription of teleparallel gravity. While the covariant derivative constructed above is indeed the one used in the gravitational sector of the theory, for the coupling of matter one also uses an additional Lorentz coupling prescription~\cite{Aldrovandi:2013wha}
\begin{equation} \label{teleparallelLorentzprescription}
    \partial_{a}\Psi \rightarrow \dot{\mathcal{D}}_{a}\Psi = \partial_{a}\Psi +\left( \dot{\omega}^{bc}_{\ \ a} - \dot{K}^{bc}_{\ \ a} \right)S_{bc} \Psi,
\end{equation}
such that the full gravitational coupling prescription for matter fields is
\begin{equation} \label{teleparallelmatterprescription}
    \tilde{e}^{a}_{\phantom{a} \mu}\partial_{a}\Psi \rightarrow e^{a}_{\phantom{a} \mu}\dot{\mathcal{D}}_{a}\Psi.
\end{equation}
This additional Lorentz coupling prescription is obtained from the general covariance principle by demanding that any physical law is formulated in such a way that it takes the same form in any frame. Put differently, according to the teleparallel formulation of this principle, any law of nature should be invariant under local Lorentz transformations plus invariance under local translations~\cite{Aldrovandi:2013wha}, which is achieved by Eq.~(\ref{teleparallelmatterprescription}). We can also rewrite Eq.~(\ref{teleparallelLorentzprescription}) in terms of spacetime derivatives as
\begin{equation} \label{teleparallelspacetimematterprescription}
    \partial_{\mu}\Psi \rightarrow \dot{\mathcal{D}}_{\mu}\Psi = \partial_{\mu}\Psi +\left( \dot{\omega}^{ab}_{\ \ \mu} - \dot{K}^{ab}_{\ \ \mu} \right)S_{ab}\Psi.
\end{equation}
By making use of Eq.~(\ref{tconnectionrelation}) we arrive at
\begin{equation} \label{teleparallelLCcouplingprescription}
    \dot{\mathcal{D}}_{\mu}\Psi = \partial_{\mu}\Psi+ \mathring{\omega}^{ab}_{\ \ \mu}S_{ab}\Psi = \mathring{D}_{\mu}\Psi.
\end{equation}
This means that matter in teleparallel gravity is coupled via the Levi-Civita connection, precisely as in GR. On the other hand, the covariant derivative used in the gravitational sector of the theory is the translational one Eq.~(\ref{teleparallelcovD}). Even though a clear separation between gravitational and inertial effects is maintained in the gravitational sector of the theory, the Lorentz coupling prescription Eq.~(\ref{teleparallelLorentzprescription}) for matter effectively adds inertial effects back into the theory, which is clear from the fact that frames related by local Lorentz transformations experience different inertial effects, as can be seen from the transformation behavior Eq.~(\ref{spinconnectionLorentztrafo}) of the Lorentz connection. In~\cite{Casadio:2021zai} it was found that this re-introduction of inertial effects leads to the appearance of quartic torsion terms at the one-loop level, potentially spoiling the renormalizability of the theory. Thus, while the Lorentz coupling prescription is essential to uphold the equivalence between TEGR and GR, this choice is not strictly necessary and its usefulness might be questioned, if this strict equivalence is given up. For the time being we will however stick to the full coupling prescription Eq.~(\ref{teleparallelmatterprescription}). 
 
We now want to obtain the spacetime covariant derivative corresponding to Eq.~(\ref{teleparallelcovD}). Since the gravitational effects can be completely absorbed into the tetrad Eq.~(\ref{teleparallelcovDtetrad}), the spacetime covariant derivative can be obtained by using relation Eq.~(\ref{sctotc}) for the Lorentz connection $\dot{\omega}^{ab}_{\ \ \mu}=0$. The spacetime covariant derivative then takes the standard form Eq.~(\ref{scovD}), with the spacetime connection being given by the Weitzenböck connection Eq.~(\ref{Weitzenböckconnection}). In contrast to the Lorentz connection, the Weitzenböck connection does encode gravitational effects, since it explicitly depends on the gravitational tetrad. The action of the commutator of two spacetime covariant derivatives on an arbitrary $(p,q)$-tensor $A$ is then given by
\begin{equation} \label{teleparallelcovDcommutatorgeneral}
    \left[ \dot{\nabla}_{\mu},\dot{\nabla}_{\nu} \right] A^{\alpha_{1}\dots \alpha_{p}}_{\beta_{1}\dots \beta_{q}} = -\dot{T}^{\gamma}_{\ \mu \nu}\dot{\nabla}_{\gamma}A^{\alpha_{1}\dots \alpha_{p}}_{\beta_{1}\dots \beta_{q}}.
\end{equation}
From this it is clear that the Weitzenböck torsion is the field strength corresponding to the gravitational gauge potential $B^{a}_{\phantom{a} \mu}$. One might ask the question why in the case of GR the role of the gravitational field strength is played by the curvature, while in teleparallel gravity this field strength is given by the torsion, even though in both cases the translation group was gauged. The reason for this will become very clear in section \ref{Gauge Structure of Poincare Gravity} when we analyze the gauge structure of Poincare gravity. 


\subsubsection{Teleparallel Models} \label{Teleparallel Models}

In the previous section we have seen that the Weitzenböck torsion is invariant under local translations, so any theory constructed from the torsion will automatically be gauge-invariant, as long as one again replaces the flat space measure in the integral with the appropriate measure in the presence of gravity. Due to the index-structure of the torsion tensor it is not possible to construct a scalar expression linear in the torsion tensor. Therefore, any Lagrangian must contain an even number of torsion tensors. At quadratic order, there are three independent torsion contractions. The most general quadratic action then is~\cite{Aldrovandi:2013wha}
\begin{equation} \label{teleparallelaction}
   S_{teleparallel} = \frac{1}{2}\int d^4x e \left[\left( \tfrac{1}{4}+c_1 \right) \dot{T}^{\alpha}_{\phantom{\alpha} \mu \nu}\dot{T}_{\alpha}^{\phantom{\alpha} \mu \nu} + \left( \tfrac{1}{2}+c_2 \right) \dot{T}^{\alpha}_{\phantom{\alpha} \mu \nu}\dot{T}_{\ \ \alpha}^{\nu \mu} + \left( -1+c_3 \right) \dot{T}^{\alpha}_{\phantom{\alpha} \mu \alpha}\dot{T}^{\beta \mu}_{\ \ \beta} \right].
\end{equation}
We refer to this action as the action of teleparallel gravity. The coefficients $c_i$ parametrize the deviation of the integrand from the torsion scalar
\begin{equation} \label{torsionscalar}
\begin{split}
    \mathcal{T} &= \frac{1}{4}\dot{T}^{\alpha}_{\phantom{\alpha} \mu \nu}\dot{T}_{\alpha}^{\phantom{\alpha} \mu \nu} + \frac{1}{2}\dot{T}^{\alpha}_{\phantom{\alpha} \mu \nu}\dot{T}_{\ \ \alpha}^{\nu \mu} - \dot{T}^{\alpha}_{\phantom{\alpha} \mu \alpha}\dot{T}^{\beta \mu}_{\ \ \beta}
    \\ &= \dot{K}^{\alpha}_{\phantom{\alpha} \mu \nu}\dot{K}^{\nu \mu}_{\ \ \alpha} - \dot{K}^{\alpha}_{\phantom{\alpha} \mu \alpha}\dot{K}^{\beta \mu}_{\ \ \beta}.
\end{split}
\end{equation}
The action of the teleparallel equivalent of GR (TEGR) simply is~\cite{Aldrovandi:2013wha}
\begin{equation} \label{TEGRaction}
   S_{TEGR}= \frac{1}{2}\int d^4x e \mathcal{T}.
\end{equation}
and can thus be obtained from Eq.~(\ref{teleparallelaction}) by setting $c_i=0$\footnote{As we will see below, this action only coincides with the Einstein-Hilbert action of GR up to a sign. As a result, the Feynman rules obtained from this action have a relative sign compared to the familiar GR-expressions.}. In order to see that the TEGR-action is indeed equivalent to the action of GR, we use relation Eq.~(\ref{Qscalarrelation}) to obtain
\begin{equation} \label{teleparallelQrelation}
     \dot{Q} = - \mathring{R}.
\end{equation}
A rather lengthy but straightforward calculation yields~\cite{Aldrovandi:2013wha}
\begin{equation} \label{TEGRrelation}
    \dot{Q} = \frac{2}{e} \partial_{\alpha}\left( e \dot{T}^{ \beta \alpha}_{\ \ \beta} \right) + \mathcal{T},
\end{equation}
The inverse factor of the tetrad determinant in the first term of the last line cancels the tetrad determinant in the action integral, s.t. this term becomes a total derivative. From Eq.~(\ref{teleparallelQrelation}) we then see that $-\mathring{R} = \mathcal{T}+\text{total derivative}$. Thus, up to a sign and a boundary term, the actions of TEGR and GR coincide. Remarkably, the additional boundary term precisely coincides with the Gibbons-Hawking-York boundary term~\cite{Aldrovandi:2013wha}. Also, since the coupling of matter in teleparallel gravity still uses the Levi-Civita connection instead of the Weitzenböck connection, the theories are fully equivalent at the classical level. We will see later on that the perturbative action of TEGR coincides (up to the aforementioned surface term) with the perturbative action of GR in the tetrad formulation. Then, all propagators and interaction vertices agree as well, s.t. both theories make the same physical predictions. However, for the theory corresponding to the general action of teleparallel gravity Eq.~(\ref{teleparallelaction}) the predictions might differ from those of GR. Another important remark is that there are phenomena for which surface terms cannot be neglected and actually play an important role, such as the entropy of black holes or holography. We will however not deal with these issues in this work. The equivalence of TEGR and GR can also be seen from the EOM of the two theories. The EOM of TEGR in vacuum are~\cite{Aldrovandi:2013wha}
\begin{equation} \label{TEGREOM}
    \partial_{\nu}\left( e \dot{S}_{a}^{\phantom{a} \mu \nu} \right) - e \dot{J}_{a}^{\phantom{a} \mu} = 0,
\end{equation}
where 
\begin{equation}  \label{superpotential}
    \dot{S}_{a}^{\phantom{a} \mu \nu} = \dot{K}^{\mu \nu}_{\ \ a} - E_{a}^{\phantom{a} \nu}\dot{T}^{\alpha \mu}_{\ \ \alpha} + E_{a}^{\phantom{a} \mu}\dot{T}^{\alpha \nu}_{\ \ \alpha}
\end{equation}
is the so-called superpotential and
\begin{equation} \label{TEGRgravitationalcurrent}
    \dot{J}_{a}^{\phantom{a} \mu} = E_{a}^{\phantom{a} \alpha}\dot{S}_{b}^{\phantom{b} \beta \mu}\dot{T}^{c}_{\ \beta \alpha} - \frac{1}{2}E_{a}^{\phantom{a} \mu}\mathcal{T}
\end{equation}
is the gauge current of gravity. This current represents the energy-momentum density of the gravitational field itself. Eq.~(\ref{TEGRgravitationalcurrent}) is covariantly conserved 
\begin{equation} 
    \partial_\mu(e \dot{J}_{a}^{\phantom{a} \mu})=0
\end{equation}
in a frame with vanishing Lorentz connection and, in contrast to the energy-momentum tensor of GR, it is truly tensorial. Via a tedious calculation one can then show that~\cite{Aldrovandi:2013wha}
\begin{equation} \label{TEGRGREOMequivalence}
    \partial_{\nu}\left( e \dot{S}_{a}^{\phantom{a} \mu \nu} \right)- e \dot{J}_{a}^{\phantom{a} \mu} = e\left( \mathring{R}_{a}^{\phantom{a} \mu} -\frac{1}{2}E_{a}^{\phantom{a} \mu}\mathring{R} \right).
\end{equation}
Thus, the EOM of teleparallel gravity are equivalent to the Einstein-equations~(\ref{GREOM}).
 
In the previous section we mentioned that the results of~\cite{Casadio:2021zai} show the appearance of quartic torsion terms at the one-loop level in TEGR coupled to matter. If it turns out that these terms cannot be eliminated\footnote{We will discuss how quartic torsion terms might be eliminated in section \ref{Conclusions}.}, this would demonstrate the non-renormalizability of the theory, which is of course expected from the equivalence with GR. However, it was also found that when the Lorentz part Eq.~(\ref{teleparallelLorentzprescription}) of the coupling prescription is dropped and the translational covariant derivative Eq.~(\ref{teleparallelcovD}) is used instead, the resulting one-loop divergences are only quadratic in torsion and can in principle be absorbed by the terms already present in the action. This requires to work with the general teleparallel action Eq.~(\ref{teleparallelaction}), since the divergent terms do not come with the same prefactors as the terms in the torsion scalar Eq.~(\ref{torsionscalar}). Dropping the Lorentz part of the gravitational coupling prescription for the general teleparallel theory seems rather natural considering the fact that while the TEGR-action is indeed invariant under local Lorentz transformations in addition to the invariance under local translations, this additional symmetry is generally lost for arbitrary coefficients $c_i$\footnote{This can e.g. be seen from the fact that for unspecified $c_i$ the kinetic term of the general teleparallel gravity action Eq.~(\ref{teleparallelaction}) can be inverted without adding a gauge-fixing term for the local Lorentz symmetry, which is not possible for the TEGR-action Eq.~(\ref{TEGRaction}).}. By giving up the equivalence with GR, one ends up with a theory that is renormalizable at the one-loop level without the need to add any higher-order terms, thus bypassing the issues related to Ostrogradsky instabilities~\cite{Woodard:2015zca} arising in higher-derivative theories.
 
Using the relation Eq.~(\ref{Riemannrelation}), one can also formulate the theories of QG and $f(R)$-gravity in terms of the torsion tensor. Since in both cases the perturbative actions coincide with the perturbative actions of the curvature-based theories in the tetrad formulation, by the same argument made above these theories will be fully equivalent to their standard version at tree-level. Taking into account the relative minus sign in Eq.~(\ref{teleparallelQrelation}), the action of the teleparallel equivalent of QG (TEQG) then is
\begin{equation} \label{TEQGaction}
   S_{TEQG} = \int d^4x e \left[-\frac{1}{2}\dot{Q} + \left(\frac{c_0}{12}+\frac{c_2}{6} \right)\dot{Q}^2 -\frac{c_2}{2}\dot{Q}^{\mu \nu}\dot{Q}_{\mu \nu} \right].
\end{equation}
Analogously, the action of the teleparallel equivalent of $f(R)$-gravity is
\begin{equation} \label{TEfRaction}
    S_{TEf(R)} = \int d^4x e \left[ -\frac{1}{2}\dot{Q} + \frac{c_0}{12}\dot{Q}^2 - c_1\dot{Q}^3 +c_2\dot{Q}^4 \right].
\end{equation}
As the total derivative in Eq.~(\ref{TEGRrelation}) is part of the $Q$-tensor, the actions of the two theories fully agree, without a difference in boundary terms.
 
Beyond the quadratic level, two difficulties present themselves. First, similar to the situation in curvature theories, it quickly becomes unfeasible to do numerical calculations. The second issue is that already at the quartic level there are 33 independent torsion contractions, s.t. finding interesting models is rather difficult. A noteworthy exception is $f(\mathcal{T})$-gravity, which contains arbitrarily high powers of the torsion scalar Eq.~(\ref{torsionscalar}). Again, since we are only interested in at most quartic vertices, we can restrict to terms at most quartic in the torsion. The action of $f(\mathcal{T})$-gravity then is
\begin{equation} \label{fTaction}
   S_{f(\mathcal{T})} = \int d^4x e \left[ \frac{1}{2} \mathcal{T}+c_0\mathcal{T}^2 \right].
\end{equation}
Note that the total derivative on the RHS of relation Eq.~(\ref{TEGRrelation}) can no longer be neglected if one works with higher powers of the torsion scalar or the $\dot{Q}$-tensor. Thus we have that $\dot{Q}^2 \neq \mathcal{T}^2$ and $f(\mathcal{T})$-gravity differs from $f(R)$-gravity. Later on we will see that the square of the total derivative term entering the action of $f(R)$-gravity actually encodes the additional scalar DOF of this theory, which is therefore absent in $f(\mathcal{T})$-gravity.


\subsection{Poincare Theories} \label{Poincare Theories}


\subsubsection{Gauge Structure of Poincare Gravity} \label{Gauge Structure of Poincare Gravity}

We have seen that GR and teleparallel gravity are both based on the translation group as the gauge group. The corresponding field strengths are then used to construct the gravitational actions of the two theories. However, translations are not the only symmetries on Minkowski space that could be gauged. In fact, the full isometry group of Minkowski space is the Poincare group, which is the semi-direct product of the group of translations and the group of Lorentz transformations. Since it is well-established that gravity is sourced by energy and momentum, which are the conserved charges arising from the translational symmetry, in "traditional" approaches only the translation group is considered as the gauge group of gravity. On the other hand, if one considers spin-angular momentum, i.e. the conserved charges associated with the Lorentz symmetry, as an additional source of gravity, it is the full Poincare group that should be gauged. This leads to the theory of Poincare gravity. In this section we closely follow~\cite{Hehl:2023khc}. The generators of translations are chosen as
\begin{equation} \label{ECtranslationgenerator}
    D_{a} \equiv E_{a}^{\phantom{a} \mu}D_{\mu},
\end{equation}
where $D_{\mu}$ is defined in Eq.~(\ref{tcovD}). Note that in the absence of gravity and inertial effects we have $E_{a}^{\phantom{a} \mu}D_{\mu}=\tilde{E}_{a}^{\phantom{a} \mu}\partial_{\mu}=\partial_{a}$, s.t. this definition of the generators is consistent with Eq.~(\ref{teleparalleltranslationgenerator}). The generators of Lorentz transformations are given by $S_{ab}$, which satisfy the commutation relations Eq.~(\ref{Lorentzcommutationrelations}). We now also want to compute the commutation relations for the other generators. We start by noting that the covariant derivatives $D_{\mu}$ commute with the Lorentz generators, $\left[ S_{ab},D_{\mu} \right]$ so that $\left[ S_{ab},D_{c} \right]=\left[ S_{ab},E_{c}^{\phantom{c} \mu} \right]D_{\mu}$, since the Lorentz generators only act on tangent space indices. Using Eq.~(\ref{Lorentzgeneratoractioncovector}) we immediately obtain
\begin{equation} \label{ECmixedcommutator}
    \left[ S_{ab},D_{c} \right] \equiv S_{ab}\left(D_{c} \right) = \frac{1}{2}\eta_{ac}D_{b} - \frac{1}{2} \eta_{bc}D_{a}.
\end{equation}
For the commutator of the translation generators we first calculate
\begin{equation} \label{ECtranslationcommutatorcalculation}
\begin{split}
    \left[ D_{\mu},D_{\nu} \right]\Psi = R^{cd}_{\ \ \mu \nu}S_{cd}\Psi,
\end{split}
\end{equation}
where we have used Eqs.~(\ref{Lorentzcommutationrelations}) and (\ref{Lorentzgeneratoraction2tensor}). We then have that
\begin{equation} \label{ECtranslationcommutatorcalculation2}
\begin{split}
    \left[ D_{\mu},D_{\nu} \right]\Psi = e^{a}_{\phantom{a} \mu}e^{b}_{\ \nu}\left[D_{a},D_{b} \right]\Psi + T^{b}_{\ \mu \nu}D_{b}\Psi.
\end{split}
\end{equation}
By combining Eqs.~(\ref{ECtranslationcommutatorcalculation}) and (\ref{ECtranslationcommutatorcalculation2}) we get
\begin{equation} \label{ECtranslationcommutator}
    \left[ D_{a},D_{b} \right] = -T^{c}_{\ ab}D_{c}+R^{cd}_{\ \ ab}S_{cd}.
\end{equation}
From Eq.~(\ref{ECtranslationcommutator}) one can immediately see why the field strength of GR is curvature, while the one of teleparallel gravity is torsion. In both cases the translation group is gauged, so the field strength is given by the commutator of translation generators. Since both curvature and torsion appear in this commutator, in a theory where one of the two quantities is zero, the other quantity naturally plays the role of the field strength. It is also worth noting that the translation algebra only closes in the absence of curvature, as is the case e.g. in teleparallel gravity. This theory can therefore be seen as a genuine gauge theory based on the translation group, whereas the translation algebra does not close in theories with curvature like GR.
 
Since we now need to gauge two different symmetries, we also need two gauge potentials. The gauge potential of the four-parameter translation group is the tetrad $e^{a}_{\phantom{a} \mu}$, in a similar fashion as in teleparallel gravity. On the other hand, the gauge potential of the six-parameter Lorentz group will be the spin connection $\omega^{ab}_{\ \ \mu}$. A theory based on the gauging of the Poincare group will thus necessarily be formulated in a first-order formalism, with the tetrad and the spin connection being independent fields. Note that working with an independent tetrad and an independent spin connection means working within an arbitrary frame. Thus, in contrast to the situation in teleparallel gravity we cannot assume inertial effects to be absent, since this would involve a specific choice for the spin connection. As can be seen from the commutation relations Eq.~(\ref{ECtranslationcommutator}), it is not possible to determine from the commutator of two covariant derivatives which field strength corresponds to which gauge potential. Instead, it is useful to define the field strengths as covariant curls of the gauge potentials~\cite{Obukhov:2022khx}
\begin{equation} \label{ECtranslationfieldstrenth}
\begin{split}
    T^{a}_{\phantom{a} \mu \nu} \equiv D_{\mu}e^{a}_{\phantom{a} \nu} - D_{\nu}e^{a}_{\phantom{a} \mu} = \partial_{\mu}e^{a}_{\phantom{a} \nu} - \partial_{\nu}e^{a}_{\phantom{a} \mu} + \omega^{a}_{\ b \mu}e^{b}_{\ \nu} - \omega^{a}_{\ b \nu}e^{b}_{\ \mu},
\end{split}
\end{equation}
\begin{equation} \label{ECLorentzfieldstrength}
    R^{ab}_{\ \ \mu \nu} = \partial_{\mu}\omega^{ab}_{\ \ \nu} - \partial_{\nu}\omega^{ab}_{\ \ \mu} + \omega^{a}_{\ c \mu}\omega^{cb}_{\ \ \nu} - \omega^{a}_{\ c \nu}\omega^{cb}_{\ \ \mu}.
\end{equation}
The torsion can thus be naturally identified as the field strength of the translational gauge potential given by the tetrad, while the curvature is identified as the field strength of the rotational gauge potential, which is the spin connection. This view is also supported by the following observation. It is well-known that in the presence of curvature a vector that is parallel transported along a closed path does not return to itself, but instead experiences a rotation. Similarly, in the presence of torsion the vector experiences a translation when transported along the path~\cite{Kapoor:2020bdp}. Therefore, it is natural to associate torsion with translations, while curvature is related to rotations. The mixing of the gauge potentials in the definition of the torsion can be seen as a consequence of the existence of angular momentum~\cite{Hehl:2023khc}. Now that we have identified the gauge potentials and the field strengths, the next step is to gauge the Poincare symmetry. Under a local Poincare transformation $\Pi$ a source field $\Psi$ representing an unspecified matter field transforms as
\begin{equation} \label{Poincaretrafosourcefield}
    \Pi \Psi = \Psi - \epsilon^{a}(x)D_{a}\Psi + \lambda^{ab}(x)S_{ab}\Psi.
\end{equation}
One now demands that both the covariant derivative of the source field, as well as the Lorentz generators acting on the source field transform covariantly under a local Poincare transformation:
\begin{equation} \label{ECgeneratorsPoincaretrafo}
    D_{a}\Psi \rightarrow \Pi D_{a}\Psi, \ \ \ \ \ S_{ab}\Psi \rightarrow \Pi S_{ab}\Psi.
\end{equation}
The commutation relation Eq.~(\ref{ECtranslationcommutator}) then implies that curvature and torsion also transform covariantly under these transformations. Consequently, any scalar expression constructed from the curvature and the torsion will be invariant under local Poincare transformations. From the conditions Eq.~(\ref{ECgeneratorsPoincaretrafo}) one can also deduce the transformation behavior of the gauge potentials as~\cite{Hehl:2023khc}
\begin{equation} \label{ECtetradPoincaretrafo}
    \delta e^{a}_{\phantom{a} \mu} = -D_{\mu}\epsilon^{a} + \lambda_{\ b}^{a}e^{b}_{\ \mu} + T^{a}_{\phantom{a} \mu b}\epsilon^{b},
\end{equation}
\begin{equation} \label{ECconnectionPoincaretrafo}
    \delta \omega^{ab}_{\ \ \mu} = -D_{\mu}\lambda^{ab} + R^{ab}_{\ \ \mu c}\epsilon^{c}.
\end{equation}
In order to make contact with the discussion of teleparallel gravity, we note that Poincare gravity can be reduced to teleparallel gravity by making an appropriate gauge choice to set $\omega^{ab}_{\ \ \mu}=0$. The curvature then vanishes and the connection takes the Weitzenböck form Eq.~(\ref{Weitzenböckconnection}). It is also possible to obtain GR as a special case of Poincare gravity. This is however more complicated, as it requires a non-minimal coupling between matter and the Einstein-Cartan geometry, see~\cite{Obukhov:2022khx} for a detailed discussion. This concludes the construction of Poincare gravity as a gauge theory.


\subsubsection{Poincare Gravity Models} \label{Poincare Gravity Models}

Due to the fact that in Poincare gravity the tetrad and the spin connection are independent field variables, both curvature and torsion are generally non-vanishing. From the discussion of the last section we know that torsion is the field strength corresponding to the translational symmetry, while curvature is the field strength associated with the Lorentz symmetry. Both quantities are invariant under local Poincare transformations, so any scalar constructed from these tensors can be used as a gravitational Lagrangian. There is a large number of models discussed in the literature, some of which we are going to analyze in this work. The simplest one is Einstein-Cartan theory (EC-theory)~\cite{Hehl:1976kj,Kapoor:2020bdp}, which is the only model that can be constructed from just one curvature or torsion term. Even though this theory has the same action as GR Eq.~(\ref{GRaction}), we will use a slightly different version of this action for better comparability with the literature. The Einstein-Cartan action then is
\begin{equation} \label{ECaction}
    S_{EC} = -\int d^4x e R^{ab}_{\ \ \mu \nu}E_{a}^{\phantom{a} \mu}E_{b}^{\phantom{b} \nu},
\end{equation}
which differs from the usual Einstein-Hilbert action Eq.~(\ref{GRaction}) by a factor of $-2$. Even though torsion is a priori non vanishing in this model, in the absence of matter the EOM of the theory actually set the torsion to zero. This can easiest be seen in the following way. Since every connection can be expressed in terms of the Levi-Civita connection and the contorsion (see section \ref{Levi-Civita and Weitzenböck Connection}), the former being fully determined by the metric, it is possible to work with the metric and the contorsion tensor as the independent variables instead of the tetrad and the spin connection. One can then use Eq.~(\ref{Qscalarrelation}) to express the Ricci scalar in Eq.~(\ref{ECaction}) in terms of the Levi-Civita Ricci scalar and the $Q$-scalar. The latter can then be expressed in terms of the contorsion tensor via Eqs.~(\ref{TEGRrelation}) and (\ref{torsionscalar}) after dropping the surface term. The action of EC-theory then takes the form
\begin{equation} \label{ECactionalt}
    S_{EC} = -\int d^4x \sqrt{-g} \left[\mathring{R} + K^{\gamma}_{\ \beta \alpha}K^{\alpha \beta}_{\ \ \gamma} - K^{\alpha}_{\phantom{\alpha} \gamma \alpha}K^{\beta \gamma}_{\ \ \beta} \right] .
\end{equation}
Variation of this action w.r.t. the contorsion then yields
\begin{equation} \label{ECcontorsionEOM}
    K^{\alpha \beta}_{\ \ \gamma}-\delta^{\alpha}_{\gamma}K^{\rho \beta}_{\ \ \rho}=0.
\end{equation}
Setting $\gamma=\alpha$ in this equation shows that $K^{\alpha \beta}_{\ \ \alpha}=0$. Plugging this back into Eq.~(\ref{ECcontorsionEOM}) then gives $K^{\alpha \beta}_{\ \ \gamma}=0$. Finally, from the definition of the contorsion Eq.~(\ref{spacetimecontorsion}) we can see that $K^{\alpha}_{\phantom{\alpha} \mu \nu}-K^{\alpha}_{\phantom{\alpha} \nu \mu}=-T^{\alpha}_{\phantom{\alpha} \mu \nu}$, s.t. the vanishing of the contorsion tensor implies that torsion itself vanishes. Thus, the EOM for the contorsion obtained from the EC-action Eq.~(\ref{ECactionalt}) dynamically set the torsion to zero. The action Eq.~(\ref{ECactionalt}) then reduces to the Einstein-Hilbert action and the variation w.r.t. the metric yields the standard Einstein-equations for vacuum. Since torsion vanishes, the spin connection necessarily takes the form of the Levi-Civita spin connection Eq.~(\ref{LeviCivitaspinconnection}). One can also arrive at the same conclusion by working with the tetrad and the spin connection. In this case the EOM obtained by varying Eq.~(\ref{ECaction}) w.r.t. the spin connection give an algebraic relation that expresses the spin connection in terms of the tetrad~\cite{Mitsou:2019nhj}. This relation is precisely Eq.~(\ref{LeviCivitaspinconnection}), i.e. the spin connection is again that of the Levi-Civita connection, for which the torsion vanishes. We conclude that in the absence of matter the spin connection of EC-theory is non-propagating and the theory is equivalent to GR. For a non-vanishing matter distribution, we define the energy-momentum tensor of matter as the variation of the matter action w.r.t. the metric and the spin density as the variation w.r.t. the contorsion or equivalently w.r.t. the torsion
\begin{equation} \label{energymomentumtensor}
    \mathbf{T}_{\mu \nu} =  \frac{1}{\sqrt{-g}}\frac{\delta \left(\sqrt{-g} \mathcal{L}_{matter} \right)}{\delta g^{\mu \nu}},
\end{equation}
\begin{equation} \label{spindensity}
    \mathbf{S}_{\alpha \mu \nu} = - \frac{1}{\sqrt{-g}}\frac{\delta \left(\sqrt{-g} \mathcal{L}_{matter} \right)}{\delta T^{ \alpha\mu \nu}}.
\end{equation}
Instead of setting the torsion to zero, the EOM for the contorsion yield an algebraic relation between the torsion and the spin density~\cite{Hehl:1976kj}, which allows one to replace all occurrences of the contorsion in the action with a function of the spin density. These additional terms are then moved to the RHS of the Einstein-equations, where they lead to a modification of the energy-momentum tensor. Therefore, the torsion is again non-propagating, but the additional terms in the energy-momentum tensor lead to modifications due to spinning matter compared to GR. A similar conclusion can be drawn when working with the tetrad and the spin connection. In this case the spin density is defined as the variation of the matter action w.r.t. the spin connection rather than the torsion.
 
As a guiding principle for the construction of more general Poincare gravity theories, one demands that the field equations are linear in derivatives of the tetrad and the spin connection, thus restricting the action to being at most quadratic in the torsion and the curvature~\cite{Hehl:2023khc}. Due to the non-vanishing torsion, the symmetries of the Riemann tensor are reduced, s.t. there are more independent quadratic curvature terms compared to the situation in higher-curvature theories like QG. Cross-terms between curvature and torsion are usually avoided \cite{Hehl:2023khc}. Also, we do not consider parity-odd terms or terms involving covariant derivatives of the curvature and the torsion here. Taking these conditions into consideration, the general action of quadratic Poincare gravity (QPG) is
\begin{equation} \label{QPGaction}
\begin{split}
    S_{QPG}=\int d^4x e \bigg[ &-c_0 R + c_1 R^2 + c_2 R^{\mu \nu}R_{\mu \nu} + c_3 R^{\mu \nu}R_{\nu \mu}
    \\ &+ c_4 R^{\mu \nu \alpha \beta}R_{\mu \nu \alpha \beta} + c_5 R^{\mu \nu \alpha \beta}R_{\mu \alpha \nu \beta} + c_6 R^{\mu \nu \alpha \beta}R_{\alpha \beta \mu \nu}
    \\ &+d_1 T^{\alpha}_{\phantom{\alpha} \mu \nu}T_{\alpha}^{\phantom{\alpha} \mu \nu} + d_2 T^{\alpha}_{\phantom{\alpha} \mu \nu}T_{\ \ \alpha}^{\nu \mu} + d_3 T^{\alpha}_{\phantom{\alpha} \mu \alpha}T^{\beta \mu}_{\ \ \beta} \bigg].
\end{split}
\end{equation}
While it would be possible to eliminate one of the quadratic curvature terms via the Gauss-Bonnet-identity Eq.~(\ref{GBidentity}), we keep all the terms for now, as this allows us to reproduce all the models discussed in the literature. The EOM of QPG are obtained by varying the action Eq.~(\ref{QPGaction}) w.r.t. the tetrad and the spin connection. Their explicit form is rather complicated, so we will not display them here and instead refer to~\cite{Obukhov:2022khx}. The EOM are very similar to those of EC-theory. There is an Einstein-like equation obtained from the variation w.r.t. the tetrad and sourced by energy-momentum, and an additional equation arising from the variation w.r.t. the spin connection, which is sourced by the spin density. Note that while the spin connection is non-propagating in EC-theory, the presence of higher-curvature terms in Eq.~(\ref{QPGaction}) can equip the spin connection with dynamics of it own, s.t. both EOM are generally dynamical equations. From the general Lagrangian Eq.~(\ref{QPGaction}) we can obtain many different models by suitable parameter choices. Starting with a small modification of EC-theory, the action of EC+-theory (or modified Einstein-Cartan theory)~\cite{Blagojevic:2002du,Obukhov:2022khx} is obtained by setting $c_0=1$ and $c_i=0, \ \forall i>0$, while keeping the torsion terms arbitrary. The action then is
\begin{equation} \label{EC+action}
    S_{EC+} = \int d^4x e \left[ -R + d_1 T^{\alpha}_{\phantom{\alpha} \mu \nu}T_{\alpha}^{\phantom{\alpha} \mu \nu} + d_2 T^{\alpha}_{\phantom{\alpha} \mu \nu}T_{\ \ \alpha}^{\nu \mu} + d_3 T^{\alpha}_{\phantom{\alpha} \mu \alpha}T^{\beta \mu}_{\ \ \beta} \right].
\end{equation}
In this theory, torsion is still algebraically related to the spin density of matter and thus again non-propagating. EC+-theory is therefore qualitatively very similar to standard EC-theory. A major difference however is that the additional terms that are absorbed into the energy momentum tensor now depend on the coefficients of the torsion terms in the action. Depending on the values of these parameters, the contribution of spin can become of the order of the original energy-momentum tensor, even for spin densities much smaller than the Planck density~\cite{Obukhov:2022khx}, and thus might lead to measurable deviations from GR. Another relatively simple model one can think of is $f(R,\mathcal{T})$-gravity, whose action can be obtained by setting $c_0=1$, $c_1$ arbitrary, $d_1=\frac{1}{4}c_7$, $d_2=\frac{1}{2}c_7$, $d_3=-c_7$ and all other coefficients to zero. This yields
\begin{equation} \label{fRTaction}
    S_{f(R,\mathcal{T})} = \int d^4x e \left[ - R + c_1 R^2 + c_7 \mathcal{T}  \right].
\end{equation}
Note that this model should not be confused with $f(R,T)$-theories of gravity, where $T$ denotes the trace of the energy momentum tensor. There is also the Van-der-Heyde-model (VdH-model)~\cite{Hehl:1979gp,Obukhov:2022khx}, whose action can be obtained by setting $d_1=-\frac{1}{2}$, $d_3=1$, keeping $c_4$ arbitrary and setting all other coefficients to zero. This model is rather unique due to its similarity with standard EC-theory even though the Einstein-Hilbert term is absent. The action is
\begin{equation} \label{VdHaction}
    S_{VdH} = \int d^4x e \left[c_4 R^{\mu \nu \alpha \beta}R_{\mu \nu \alpha \beta} -\frac{1}{2}T^{\alpha}_{\phantom{\alpha} \mu \nu}T_{\alpha}^{\phantom{\alpha} \mu \nu} + T^{\alpha}_{\phantom{\alpha} \mu \alpha}T^{\beta \mu}_{\ \ \beta} \right].
\end{equation}
The action is quite similar to the "gravitons + rotons" toy model discussed in~\cite{Hehl:2023khc}. Finally, the generalized Cembranos-Valcarcel-model (CV-model)~\cite{Cembranos:2017pcs} can be obtained by setting $c_0=1$, $c_1=\tfrac{1}{4}(c_2+c_3)$, $c_6=\tfrac{1}{4}(c_2+c_3+4c_4+2c_5)$, while keeping all other parameters unspecified. The general action of this model features every possible term in Eq.~(\ref{QPGaction}), so we will not display it here. We also want to include the models presented in~\cite{Sezgin:1979zf} in our analysis. The authors used a different parametrization for their action, which is better suited for the identification of new degrees of freedom. Their version of the quadratic Poincare gravity action is
\begin{equation} \label{QPGaction2}
\begin{split}
    \tilde{S}_{QPG} = \int d^4x e \bigg[ &-\tilde{c}_0 R +(\tilde{c}_2+\tilde{c}_3)R^{\mu \nu}R_{\mu \nu} + (\tilde{c}_2-\tilde{c}_3) R^{\mu \nu}R_{\nu \mu} 
    \\ &+\frac{1}{6}(2\tilde{c}_4+\tilde{c}_5)R^{\mu \nu \alpha \beta}R_{\mu \nu \alpha \beta}+\frac{2}{3}(\tilde{c}_4-\tilde{c}_5)R^{\mu \nu \alpha \beta}R_{\mu \alpha \nu \beta} 
    \\ &+\frac{1}{6}(2\tilde{c}_4+\tilde{c}_5-6\tilde{c}_6)R^{\mu \nu \alpha \beta}R_{\alpha \beta \mu \nu } + \frac{1}{12}(4\tilde{d}_1+\tilde{d}_2+3\tilde{c}_0)T^{\alpha}_{\phantom{\alpha} \mu \nu}T_{\alpha}^{\phantom{\alpha} \mu \nu}
    \\ &+\frac{1}{6}(2\tilde{d}_1-\tilde{d}_2+3\tilde{c}_0)T^{\alpha}_{\phantom{\alpha} \mu \nu}T_{\ \ \alpha}^{\nu \mu} + \frac{1}{3}(-\tilde{d}_1+2\tilde{d}_3-3\tilde{c}_0)T^{\alpha}_{\phantom{\alpha} \mu \alpha}T^{\beta \mu}_{\ \ \beta}  \bigg].
\end{split}
\end{equation}
As one can see, the $R^2$-term has been eliminated by means of the Gauss-Bonnet-identity Eq.~(\ref{GBidentity}), which corresponds to $\tilde{c}_1=0$. In order to make contact with our parametrization Eq.~(\ref{QPGaction}) of the quadratic Poincare gravity action, we give the relations between the old and the new parameters in Tables \ref{QPGparameterrelation} and \ref{QPGinverseparameterrelation}.
\begin{table}[htbp]
\centering
\begin{tabular}{|c||c|}
\hline
\ \ \ $c_i$ \ \ \ & Expression in terms of $\tilde{c}_i$ \\
\hline\hline
$c_0$ & $\tilde{c}_0$ \\
\hline
$c_2$ & $\tilde{c}_2+\tilde{c}_3$ \\
\hline
$c_3$ & $\tilde{c}_2-\tilde{c}_3$ \\
\hline
$c_4$ & $\tfrac{1}{6}(2\tilde{c}_4+\tilde{c}_5)$ \\
\hline
$c_5$ & $\tfrac{2}{3}(\tilde{c}_4-\tilde{c}_5)$ \\
\hline
$c_6$ & $\tfrac{1}{6}(2\tilde{c}_4+\tilde{c}_5-6\tilde{c}_6)$ \\
\hline
$d_1$ & $\tfrac{1}{12}(4\tilde{d}_1+\tilde{d}_2+3\tilde{c}_0)$ \\
\hline
$d_2$ & $\tfrac{1}{6}(2\tilde{d}_1-\tilde{d}_2+3\tilde{c}_0)$ \\
\hline
$d_3$ & $\tfrac{1}{3}(-\tilde{d}_1+2\tilde{d}_3-3\tilde{c}_0)$ \\
\hline
\end{tabular}
\caption{old parameters $c_i$ in terms of the new parameters $\tilde{c}_i$}
\label{QPGparameterrelation}
\end{table}
\begin{table}[htbp]
\centering
\begin{tabular}{|c||c|}
\hline
\ \ \ $\tilde{c}_i$ \ \ \ & Expression in terms of $c_i$ \\
\hline\hline
$\tilde{c}_0$ & $c_0$ \\
\hline
$\tilde{c}_1$ & $0$ \\
\hline
$\tilde{c}_2$ & $\tfrac{1}{2}(c_2+c_3)$ \\
\hline
$\tilde{c}_3$ & $\tfrac{1}{2}(c_2-c_3)$ \\
\hline
$\tilde{c}_4$ & $\tfrac{1}{2}(4c_4+c_5)$ \\
\hline
$\tilde{c}_5$ & $2c_4-c_5$ \\
\hline
$\tilde{c}_6$ & $c_4-c_6$ \\
\hline
$\tilde{d}_1$ & $-c_0+2d_1+d_2$ \\
\hline
$\tilde{d}_2$ & $c_0+4d_1-4d_2$ \\
\hline
$\tilde{d}_3$ & $\tfrac{1}{2}(2c_0+2d_1+d_2+3d_3)$ \\
\hline
\end{tabular}
\caption{new parameters $\tilde{c}_i$ in terms of the old parameters $c_i$}
\label{QPGinverseparameterrelation}
\end{table}
Note that if we want to compare a model that contains a non-vanishing $R^2$-term with the classification of models parametrized by Eq.~(\ref{QPGaction2}), we first need to eliminate the $R^2$-term via the Gauss-Bonnet-identity Eq.~(\ref{GBidentity}), which leads to the corrections 
\begin{equation} \label{QPGparametercorrection}
    c_3 \rightarrow \bar{c}_3 = c_3+4c_1, \ \ \ c_6 \rightarrow \bar{c}_6 = c_6 - c_1,
\end{equation}
and then plug the barred coefficients $\bar{c}_3, \bar{c}_6$ into the relations listed in table~(\ref{QPGinverseparameterrelation}). In~\cite{Sezgin:1979zf} the authors found five different types of models with an action of the form Eq.~(\ref{QPGaction2}) that are free of both ghosts and tachyons. The first model is Einstein-Cartan theory itself, while the second one is the so-called Neville-model~\cite{Neville:1978bk} with parameters
\begin{equation} 
\begin{split}
    \tilde{c}_2 = \tilde{c}_3 = \tilde{c}_4 = \tilde{c}_6 = 0, \ \ \ \ \  \tilde{d}_1 = -\tilde{c}_0, \ \ \ \ \  \tilde{d}_2 = \tilde{c}_0, \ \ \ \ \  \tilde{d}_3 = \tilde{c}_0,
\end{split}
\end{equation}
and hence the action
\begin{equation} \label{Nevilleaction}
    S_{Neville} = \int d^4x e \left[ -\tilde{c}_0R + \frac{1}{6}\tilde{c}_5 R^{\mu \nu \alpha \beta}\left( R_{\mu \nu \alpha \beta} + R_{\alpha \beta \mu \nu} - 4 R_{\mu \alpha \nu \beta} \right) \right].
\end{equation}
Additionally, they find three new ghost-free and tachyon-free models, which they refer to as models of type I, type II and type III. The respective parameters and action of type I are given by
\begin{equation} 
\begin{split}
    \tilde{c}_2 = 0, \ \ \ \ \  \tilde{c}_4 = \frac{5}{6}\tilde{c}_6, \ \ \ \ \  \tilde{c}_5 = \frac{1}{3}\tilde{c}_6, \ \ \ \ \  \tilde{d}_2 = -\tilde{d}_1,
\end{split}
\end{equation}
and
\begin{equation} \label{typeIaction}
\begin{split}
    S_{I} = \int d^4x e \bigg[ &-\tilde{c}_0R +\tilde{c}_3 R^{\mu \nu}\left( R_{\mu \nu}-R_{\nu \mu} \right) +\frac{1}{3}\tilde{c}_6 R^{\mu \nu \alpha \beta}(R_{\mu \nu \alpha \beta}-2R_{\alpha \beta \mu \nu}+R_{\mu \alpha \nu \beta})
    \\ &+\frac{1}{4}(\tilde{d}_1+\tilde{c}_0)T^{\alpha \mu \nu}\left( T_{\alpha \mu \nu} + 2T_{\nu \mu \alpha} \right) +\frac{1}{3}(2\tilde{d}_3-\tilde{d}_1-3\tilde{c}_0)T^{\alpha}_{\phantom{\alpha} \mu \alpha}T^{\beta \mu}_{\ \ \beta} \bigg],
\end{split}
\end{equation}
for type II
\begin{equation} 
\begin{split}
    \tilde{c}_2 = -\tilde{c}_3, \ \ \ \ \  \tilde{c}_4 = 0, \ \ \ \ \  \tilde{d}_1 = -\tilde{c}_0, \ \ \ \ \  \tilde{d}_3 = \tilde{c}_0,
\end{split}
\end{equation}
and
\begin{equation} \label{typeIIaction}
\begin{split}
    S_{II} = \int d^4x e \bigg[ &-\tilde{c}_0R -2 \tilde{c}_3 R^{\mu \nu}R_{\nu \mu} + \frac{1}{6}\tilde{c}_5 R^{\mu \nu \alpha \beta}(R_{\mu \nu \alpha \beta}-4R_{\mu \alpha \nu \beta}) 
    \\ &+ \left(\frac{1}{6}\tilde{c}_5-\tilde{c}_6 \right)R^{\mu \nu \alpha \beta}R_{\alpha \beta \mu \nu} + \frac{1}{12}(\tilde{d}_2-\tilde{c}_0)T^{\alpha \mu \nu}\left( T_{\alpha \mu \nu}-2 T_{\nu \mu \alpha} \right)
    \bigg],
\end{split}
\end{equation}
and finally for type III
\begin{equation} 
\begin{split}
    \tilde{c}_2 = 2\tilde{c}_6, \ \ \ \ \  \tilde{c}_3 = -2\tilde{c}_6, \ \ \ \ \  \tilde{c}_4 = 0,
\end{split}
\end{equation}
and
\begin{equation} \label{typeIIIaction}
\begin{split}
    S_{III} = \int d^4x e \bigg[ &-\tilde{c}_0R +4\tilde{c}_6R^{\mu \nu}R_{\nu \mu} + \frac{1}{6}\tilde{c}_5 R^{\mu \nu \alpha \beta}(R_{\mu \nu \alpha \beta}-4R_{\mu \alpha \nu \beta}) 
    \\ &+ \left(\frac{1}{6}\tilde{c}_5-\tilde{c}_6 \right)R^{\mu \nu \alpha \beta}R_{\alpha \beta \mu \nu} +\frac{1}{12}(4\tilde{d}_1+\tilde{d}_2+3\tilde{c}_0)T^{\alpha \mu \nu} T_{\alpha \mu \nu}
    \\ &+\frac{1}{6}(2\tilde{d}_1-\tilde{d}_2+3\tilde{c}_0)T^{\alpha \mu \nu}T_{\nu \mu \alpha} + \frac{1}{3}(-\tilde{d}_1+2\tilde{d}_3-3\tilde{c}_0)T^{\alpha}_{\phantom{\alpha} \mu \alpha}T^{\beta \mu}_{\ \ \beta}
    \bigg].
\end{split}
\end{equation}
Apart from the specific form of the Lagrangian, the parameters of the ghost-free and tachyon-free models also need to satisfy some additional constraints, see~\cite{Sezgin:1979zf} for more details. We can now check whether the Poincare gravity models discussed before can be accommodated into this classification. Note that apart from EC-theory itself this classification only contains theories that actually have new degrees of freedom compared to EC-theory, since any theory with the same DOF as EC-theory will automatically be free of ghosts and tachyons. One example of such a model is EC+-theory, which is therefore not included in the classification. An analysis of the DOF of all the Poincare gravity models listed above will be done in section \ref{Propagators and Degrees of Freedom}. Moving on to $f(R,\mathcal{T})$-gravity, we find that this theory does have new degrees of freedom, but does not fit into the classification, meaning that the new DOF are either ghosts or tachyons. The reason for this is that the Neville-model, as well as the models of type I-III, all require squared Riemann terms, which are absent in $f(R,\mathcal{T})$-gravity. Next, the VdH-model can also not be accommodated in the classification, since the absence of the Ricci scalar leads to changes in the massless sector and thus to the potential appearance of new gauge symmetries in addition to the standard ones, which are diffeomorphism invariance and local Lorentz invariance. This rather complicated case is not covered in~\cite{Sezgin:1979zf}, so we cannot make any statement about the healthiness of the degrees of freedom of this model. Finally, for the generalized CV-model we find that this can be seen as an example of a type-II model, provided that we set $c_2=0$, $c_4=-\frac{1}{4}c_5$, $d_1=-\frac{1}{2}d_2$, $d_3=0$, respectively, $\tilde{c}_0=1$, $\tilde{c}_2=\frac{1}{2}c_3$, $\tilde{c}_3=-\frac{1}{2}c_3$, $\tilde{c}_4=0$, $\tilde{c}_5=-\frac{3}{2}c_5$, $\tilde{c}_6=-\frac{1}{4}c_5 - c_6$, $\tilde{d}_1=-1$, $\tilde{d}_2=1 - 6d_2$ and $\tilde{d}_3=1$. Additionally, we also need to impose the following conditions on the remaining parameters
\begin{equation} \label{CVparameterconstraints}
\begin{split}
    c_0 >0, \ \ \ c_3>-2c_5, \ \ \ c_5<2c_4, \ \ \ d_2>0.
\end{split}
\end{equation}
From these we can also deduce $c_3>0$ and $c_5<0$. This particular version of the generalized CV-model will therefore be analyzed as a special case of the type-II model. One might ask the question why all the Poincare gravity models listed above contain at least one curvature term, while there are models like the Neville-model or EC-theory that do not have any torsion terms. The reason for this is rather intricate. In field theory, it is natural to expect that any term compatible with the underlying principles and the symmetries of a theory should also be present in the corresponding action. Applying this to a gravitational theory with Einstein-Cartan geometry, this means that if both curvature and torsion are non-zero, both quantities should appear in the gravitational action. However, in Einstein-Cartan theory, the action only consists of the Einstein-Hilbert term, even though torsion is a priori non-vanishing in this theory. The reason for this is that in the absence of matter torsion is dynamically set to zero via the EOM of the theory. It is important to note that this is only possible because torsion can arise from curvature when varying the action. One can convince oneself that the opposite is not possible, i.e. curvature can never arise from the variation of a pure torsion term. This can easily be seen from the definitions Eqs.~(\ref{mixedcurvature}) and (\ref{mixedtorsion}) of the two quantities. When varying the curvature w.r.t. the spin connection, one obtains terms that are linear in derivatives of the tetrad and terms that are linear in the spin connection. These are precisely the types of terms found in the torsion tensor. On the other hand, since the torsion tensor is linear in the spin connection, the quadratic spin connection terms found in the curvature can never arise from a variation of the torsion. Consequently, while one can construct pure curvature theories on an Einstein-Cartan geometry, in which the torsion is dynamically set to zero (as is the case in EC-theory), there cannot exist a pure torsion theory in which the curvature is dynamically set to zero. The rationale of field theory then dictates that curvature terms should be present in the action. One could also try to manually set one of these quantities to zero via a Lagrange multiplier, but we will not consider this possibility here.
 
There is also a more practical reason why no pure torsion models on an Einstein-Cartan geometry exist in the literature. It turns out that without any derivatives of the spin connection, as e.g. provided by the Riemann tensor Eq.~(\ref{mixedcurvature}), the kinetic structure of the theory becomes degenerate and the kinetic matrix Eq.~(\ref{quadraticECaction}) is no longer invertible. Interestingly, the absence of derivatives of the tetrad in pure curvature theories does not lead to any such issues. Thus, while it is possible to formulate a theory on an Einstein-Cartan geometry that is equivalent to GR in vacuum (namely EC-theory), this is not possible for TEGR or any other pure torsion theories\footnote{Of course, instead in a curvature-free geometry this problem does not arise and e.g. TEGR provides a theory equivalent to GR.}. 


\section{Gravity as an Effective Field Theory} \label{Gravity as an Effective Field Theory}

In order to treat the gravitational theories described in the previous section as quantum field theories, we first need to expand the action around a background obeying the EOM and quantum fluctuations of the fundamental field variables. From the perturbative action one can then obtain the Feynman rules for the theory. This perturbative approach to gravity is well-established and is described e.g. in~\cite{Veltman:1975vx,Basile:2024oms}. Here we briefly recap the fundamentals of perturbative gravity and also comment on the occurrence of higher-order terms in the effective action.


\subsection{Perturbative Gravity} \label{Perturbative Gravity}

Since we are mainly interested in the computation of scattering amplitudes, we only consider an expansion around flat space. In this case, the metric and the tetrad are then expanded around a Minkowski background as
\begin{equation} \label{metricpert}
    g_{\mu \nu} = \bar{g}_{\mu \nu} + 2 h_{\mu \nu}= \eta_{\mu \nu} + 2 h_{\mu \nu},
\end{equation}
\begin{equation} \label{tetradpert}
    e^{a}_{\phantom{a} \mu} = \bar{e}^{a}_{\phantom{a} \mu} + B^{a}_{\phantom{a} \mu} = \delta^{a}_{\phantom{a} \mu} + B^{a}_{\phantom{a} \mu}.
\end{equation}
While the metric fluctuation $h_{\mu \nu}$ is symmetric in its indices, the tetrad fluctuation $B^{a}_{\phantom{a} \mu}$ does not have any symmetries. For the spin connection used in Poincare theories, the background part vanishes and hence $\omega^{ab}_{\ \ \mu}$ denotes the quantum fluctuation as well as the full field. We want to emphasize that after expanding the action into background and quantum fluctuations, spacetime indices are raised and lowered with the flat background metric $\eta_{\mu \nu}$, tangent space indices are still manipulated with the tangent space metric $\eta_{ab}$ and both index types can be converted into each other via the background tetrad $\delta^{a}_{\mu}$ and its inverse $\delta^{\mu}_{a}$. Also, even though the covariant derivatives defined in Eqs.~(\ref{tcovD}) and (\ref{scovD}) act differently on tangent space indices and spacetime indices, after the perturbative expansion only partial derivatives remain. Consequently, when working with perturbative quantities around flat space there is no need to distinguish between the two types of indices anymore, as they are manipulated in the same way and can be freely converted into each other. We will however distinguish the index types most of the time, since it allows for a more intuitive understanding of most expressions. In the following we will work with an arbitrary field $\Phi^i$, which is decomposed into a background field satisfying the EOM and a quantum fluctuation as
\begin{equation}
    \Phi^i \equiv \bar{\varphi}^i+\varphi^i.
\end{equation}
One now expands the full gravitational action as a power series in quantum fluctuations
\begin{equation} \label{pertaction}
    S[\Phi^i] \equiv S[\bar{\varphi}^i+\varphi^i] = S^{(0)}[\bar{\varphi}^i] + S^{(1)}[\bar{\varphi}^i,\varphi^i] + S^{(2)}[\bar{\varphi}^i,\varphi^i] + \dots,
\end{equation}
where the superscript denotes the order in fluctuations. The lowest-order term $S^{(0)}[\bar{\varphi}^i]$ corresponds to the full action evaluated on the background quantities. Since both curvature and torsion vanish on Minkowski space, this term will be zero for all theories considered here. The linear term can be obtained from the action as

\begin{equation} \label{linearaction}
    S^{(1)}[\bar{\varphi}^i,\varphi^i] = \int d^4y \frac{\delta S[\Phi^i]}{\delta \Phi^i(y)}\bigg\rvert_{\Phi^i=\bar{\varphi}^i}\varphi^i(y).
\end{equation}
\\
One can see that this expression is proportional to the EOM evaluated on the background $\bar{\varphi}^i$ and can thus be dropped. The higher-order terms in Eq.~(\ref{pertaction}) can be calculated via
\begin{equation}
    S^{(n)}[\bar{\varphi}^i,\varphi^i] = \frac{1}{n!} \int d^4y_1 \dots \int d^4y_n \frac{\delta S[\Phi^i]}{\delta \Phi^{i_1}(y_1) \dots \delta \Phi^{i_n}(y_n)}\bigg\rvert_{\Phi^i=\bar{\varphi}^i}\varphi^{i_1}(y_1) \dots \varphi^{i_n}(y_n).
\end{equation}
Note that the above expression is correct only for terms in the perturbative action that contain $n$ powers of the quantum fluctuation of the same field. In a theory with more than one field, mixed terms will occur and the numerical factor needs to be generalized in this case. For example, when calculating a mixed term of order $n$ containing $n_1$ powers of quantum fluctuations of one field and $n_2$ powers of fluctuations of a different field, s.t. $n=n_1+n_2$, the prefactor needs to be chosen as $\frac{1}{n_1!}\frac{1}{n_2!}$ instead. The term $S^{(2)}[\bar{\varphi}^i,\varphi^i]$ quadratic in quantum fluctuations corresponds to the kinetic operator of the quantum field(s), while the higher-order terms encode gravitational interaction vertices. In order to compute these individual terms, we need to expand all quantities appearing in the action in terms of the quantum fluctuations and then collect all terms of a given perturbative order. If we restrict to $2 \rightarrow2$ scattering calculations involving at most one loop and at most one external graviton, it is sufficient to know the propagators, as well as the cubic and quartic interaction vertices of the fields involved. It then follows that we only need the terms in Eq.~(\ref{pertaction}) that are at most quartic in fluctuations. In the following we will outline how the perturbative expansion of all relevant quantities can be obtained, while referring to Appendix~\ref{Appendix A} and the supplementary material for most of the explicit expressions. 
 
We start by noting that Eq.~(\ref{smetric}) allows us to obtain a relation between the metric fluctuation and the tetrad fluctuation Eq.~(\ref{tetradpert})
\begin{equation} \label{fluctuationrelation}
    h_{\mu \nu} = \frac{1}{2} \left( B_{\mu \nu} + B_{\nu \mu} +B^{a}_{\phantom{a} \mu}B_{a \nu} \right).
\end{equation}
The metric fluctuation is thus not linear, but rather quadratic in the tetrad fluctuation. As a result, the expansion of the action in terms of tetrad fluctuations is rather different from the expansion in metric fluctuations. The inverse metric $g^{\mu \nu}$ is determined in terms of the metric fluctuation Eq.~(\ref{metricpert}) by making a suitable ansatz and solving $g_{\mu \alpha}g^{\alpha \nu} = \delta_{\mu}^{\nu}$ at each order. This gives
\begin{equation} \label{pertinvmetricm}
    g^{\mu \nu} = \eta^{\mu \nu } - 2 h^{\mu \nu } + 4 h^{\mu \alpha } h^{\nu }{}_{\alpha } - 8 h_{\alpha \beta } h^{\mu \alpha } h^{\nu \beta } + 16 h_{\alpha }{}^{\rho } h_{\beta \rho } h^{\mu \alpha } h^{\nu \beta }.
\end{equation}
The inverse tetrad is determined in a similar fashion, i.e. by making a suitable ansatz and solving Eq.~(\ref{tetradorthogonal1}) at each order. We find 
\begin{equation} \label{pertinvtetrad}
    E_{a}^{\phantom{a} \mu} = \delta_{a}{}^{\mu } - B^{\mu }{}_{a} + B^{\mu }{}_{\alpha }B^{\alpha }{}_{a}  -  B^{\mu }{}_{\alpha }B^{\alpha }{}_{\beta } B^{\beta }{}_{a}  + B^{\mu }{}_{\alpha }B^{\alpha }{}_{\beta } B^{\beta }{}_{\rho } B^{\rho }{}_{a}.
\end{equation}
By plugging this expression into Eq.~(\ref{sinvmetric}), one can also obtain the inverse metric in terms of the tetrad fluctuation, resulting in Eq.~(\ref{pertinvmetrict}). 
In order to obtain the perturbative expansion of the square root of the metric determinant we first write 
\begin{equation} \label{metricdetexpansion}
    \sqrt{-g} = \sqrt{-\det \left(\eta+2h \right)} = \exp \left( \ln \left( \sqrt{-\det \left(\eta+2h \right)} \right) \right)
\end{equation}
and then use $\ln \left( \det \left(A \right) \right)=\text{tr} \left( \ln \left(A \right) \right)$ and $\det \left(A+B \right)=\det \left(A \right)\det \left(\mathbbm{1} + A^{-1}B \right)$ for matrices $A,B$ together with the Taylor series for the exponential function and the logarithm. This results in Eq.~(\ref{pertmetricdet}). The tetrad determinant can be computed by plugging the relation Eq.~(\ref{fluctuationrelation}) between the metric fluctuation and the tetrad fluctuation into Eq.~(\ref{pertmetricdet}), which yields Eq.~(\ref{perttetraddet}). By making use of the above relations, one can then obtain the perturbative expansion of all geometrical quantities defined in section \ref{Curvature and Torsion}. The explicit expressions are typically rather large and are thus given either in Appendix~\ref{Appendix A} or the supplementary material. With these results at hand, any action constructed from curvature and torsion can now be written in terms of background and quantum fluctuations. 


\subsection{Higher-Order Terms in the Effective Action} \label{Higher-Order Terms in the Effective Action}

In perturbative gravity, even if no higher-order terms are included in the action, such terms are typically generated by loop corrections. Taking GR in vacuum as an example, quadratic curvature terms arise at the one-loop level~\cite{tHooft:1974toh}. Since these additional terms are not present in the original action, this signals a violation of renormalizability. However, by making use of the Gauss-Bonnet identity Eq.~(\ref{GBidentity}) together with the EOM of the theory in vacuum Eq.~(\ref{GREOM}), all quadratic curvature terms can be eliminated, preserving renormalizability. On the other hand, the cubic curvature terms induced at two loops cannot be fully eliminated, rendering the theory non-renormalizable~\cite{Goroff:1985sz,Goroff:1985th}. We thus see that at each loop level, more and more terms need to be added to the action. In the setting of effective field theory, one goes so far as to include all higher-order terms compatible with the symmetries of the underlying theory in the action, in order to account for the unknown UV-completion of the theory. At this point we want to stress that there is a fundamental difference between the higher-order terms in the effective action and those terms already present in the action of the original theory. Since the renormalized coefficients of the terms generated by quantum corrections are typically very small, these terms only lead to tiny corrections to the original theory. Also, since these terms are not part of the original action, they do not contribute to the propagators of the theory and thus do not lead to new physical DOF. In contrast, higher-order terms in the original action can produce significant contributions depending on the values of their coefficients. These terms also change the EOM of the theory, contribute to the propagator and can give rise to new DOF. Consequently, a higher-curvature theory like QG differs fundamentally from the EFT of GR, even though the effective action of GR might contain the same quadratic curvature terms as the QG-action\footnote{In this context it is important to note that while the quadratic curvature terms in GR can be fully eliminated as outlined above, this is no longer possible in QG, since the EOM of this theory differ from Eq.~(\ref{GREOM}) due to the additional terms in the action.}~\cite{Basile:2024oms}. 
 
We now want to assess the relevance of higher-order terms in the effective action of a gravitational theory for practical calculations on scales much smaller than the cosmological scale. In the case of GR, it is known that the curvature terms arising from quantum corrections only produce negligibly small corrections already at quadratic order~\cite{Donoghue:1994dn}. Also, when calculating the leading low-energy quantum corrections, only the non-analytic contributions from loop diagrams need to be considered. At the one-loop level, it was found that these contributions arise from the Einstein-Hilbert term alone, s.t. higher-curvature terms can be safely neglected~\cite{Bjerrum-Bohr:2002fji,Bjerrum-Bohr:2014zsa}. Therefore, if one is only interested in the leading quantum corrections at low energies, one can simply use the original action of the theory, without the need for any additional terms. While this is only well-established for the EFT of GR, we will assume that the same is true for any other curvature theory. We now try to extend this argument to the other gravitational theories discussed in section \ref{Gauge Theories of Gravity}. For teleparallel gravity, we can see from Eqs.~(\ref{torsionscalar}), (\ref{teleparallelQrelation}) and (\ref{TEGRrelation}) that the Levi-Civita Ricci scalar can be expressed via linear and quadratic Weitzenböck torsion terms, while quadratic curvature terms correspond to a combination of quadratic, cubic and quartic torsion terms\footnote{We provide some comments on the relevance of the surface term in Eq.~\ref{TEGRrelation} at a later place.}. If the quadratic curvature terms are negligible, the same should be true for the higher-order torsion terms. The situation is different in Poincare gravity. From Eq.~(\ref{Riemannrelation}) we can only conclude that a specific combination of curvature and torsion quantities gives the Levi-Civita curvature. This does not tell us anything about the magnitude of corrections induced by individual higher-order curvature or torsion terms. However, given that the leading quantum corrections themselves will probably be well below the observational threshold, it seems safe to assume that contributions from terms induced by quantum corrections will again be negligible.


\section{Gauge-Fixing Procedure and Ghost Contributions} \label{Gauge-Fixing Procedure and Ghost Contributions}

Due to the gauge redundancies present in the gravitational theories discussed above, the kinetic operators of these theories have non-trivial kernels and are therefore non-invertible. This issue can be resolved by introducing a gauge-fixing term that explicitly breaks gauge invariance to the action, rendering the kinetic operators invertible. However, the addition of a gauge-fixing term constitutes a non-trivial modification of the theory, which somehow needs to be compensated. In this section, following~\cite{Brandt:2024rsy}, we review the Faddeev-Popov ghost method~\cite{Faddeev:1980be,Henneaux:1992ig,Peskin:1995ev}, which systematizes the gauge-fixing procedure and the subsequent compensation of the additional terms via the introduction of ghost fields\footnote{This interpretation refers to the Faddeev-Popov procedure at the level of the Lagrangian. In terms of the total path integral of the theory it amounts to an advantageous rewriting of the path integral.}. We then choose suitable gauge conditions and construct the ghost sectors for all theories described in section \ref{Gauge Theories of Gravity}. 


\subsection{Faddeev-Popov Ghost Method} \label{Faddeev-Popov Ghost Method}

We will focus on the case of two fields subject to the same two gauge symmetries. This is the situation we encounter in Poincare gravity, and the results can easily be adapted to GR and teleparallel gravity. Suppose we have two fields $\varphi_i$ and $\Phi_I$, where $i$ and $I$ are the collective indices of these fields. Both fields transform under the same two infinitesimal gauge transformations
\begin{equation} \label{gaugetrafo1}
    \delta \varphi_{i}= r_{i\tilde{j}} (\varphi)\varepsilon^{\tilde{j}}+ r_{i \tilde{J}}(\varphi)\Theta^{\tilde{J}},
\end{equation}
\begin{equation} \label{gaugetrafo2}
    \delta \Phi_{I} = R_{I \tilde{j}}(\Phi)\varepsilon^{\tilde{j}} + R_{I \tilde{J}}(\Phi)\Theta^{\tilde{J}},
\end{equation}
with the gauge-parameters $\varepsilon^{\tilde{j}}$ and $\Theta^{\tilde{J}}$, which will generally have a different index structure than the fields themselves. We then impose a gauge condition for each field
\begin{equation} \label{generalgaugeconditions}
    f_{\tilde{i}j}\varphi^{j}=0, \ \ \ \ \ F_{\tilde{I}J}\Phi^{J}=0.
\end{equation}
%
Starting from the path integral
\begin{equation} \label{pathintegral}
    \int\mathcal{D} \varphi_{i} \int\mathcal{D} \Phi_{I} e^{i S[\varphi, \Phi]},
\end{equation}
one introduces a copy of the identity element in the form
\begin{equation} \label{FDidentity1}
    1 = \int\mathcal{D} \varepsilon^{\tilde{i}} \int\mathcal{D} \Theta^{\tilde{I}} \delta \left[ \begin{pmatrix}
        f_{\tilde{i} j} \ \ \ 0 \\ 0 \ \ \ F_{\tilde{I} J}
    \end{pmatrix} \left( \begin{pmatrix}
        \varphi^{j} \\ \Phi^{J}
    \end{pmatrix} + \begin{pmatrix}
        r^{j}_{\ \tilde{k}} \ \ \ r^{j}_{\ \tilde{K}} \\ R^{J}_{\ \tilde{k}} \ \ \ R^{J}_{\ \tilde{K}}
    \end{pmatrix} \begin{pmatrix}
        \varepsilon^{\tilde{k}} \\ \Theta^{\tilde{K}}
    \end{pmatrix} \right) - \begin{pmatrix}
        p_{\tilde{i}} \\ P_{\tilde{I}}
    \end{pmatrix} \right] (\det)_{FP},
\end{equation}
where $p_{\tilde{i}}$ and $P_{\tilde{I}}$ are auxiliary field variables and the Faddeev-Popov determinant $(\det)_{FP}$ can be written in terms of ghost fields $c, d$ and anti-ghost fields $\bar{c}, \bar{d}$ as 
\begin{equation} \label{FDdeterminant}
    (\det)_{FP} = \int\mathcal{D} c^{\tilde{i}} \int\mathcal{D} \bar{c}^{\tilde{i}} \int\mathcal{D} d^{\tilde{I}} \int\mathcal{D} \bar{d}^{\tilde{I}} \exp \left( i \int d^4x \begin{pmatrix}
        \bar{c}^{\tilde{i} }\ \ \ \bar{d}^{\tilde{I}} 
    \end{pmatrix} \begin{pmatrix}
        f_{\tilde{i} j}r^{j}_{\ \tilde{k}} \ \ \ f_{\tilde{i} j}r^{j}_{\ \tilde{K}} \\ F_{\tilde{I} J}R^{J}_{\ \tilde{k}} \ \ \ F_{\tilde{I} J}R^{J}_{\ \tilde{K}}
    \end{pmatrix} \begin{pmatrix}
        c^{\tilde{k}} \\ d^{\tilde{K}}
    \end{pmatrix} \right).
\end{equation}
The Grassmann fields $c^{\tilde{i}}, \bar{c}^{\tilde{i}}$ have the same index structure and the same symmetries as the gauge parameter $\varepsilon^{\tilde{i}}$, while the fields $d^{\tilde{I}}, \bar{d}^{\tilde{I}}$ have the same index structure and the same symmetries as $\Theta^{\tilde{I}}$\footnote{The symmetries here refer e.g. to Lorentz symmetries but not to gauge symmetries.}. Note that independent of its tensorial type, a Faddeev-Popov ghost field always satisfies anti-commutation relations, meaning that these fields are fermionic. In order to fully implement the gauge-fixing one needs another identity element
\begin{equation} \label{FDidentity2}
    1 = \int d p^{\tilde{i}} \int\mathcal{D} P^{\tilde{I}} \int\mathcal{D} b^{\tilde{i}} \int\mathcal{D} B^{\tilde{I}} \exp \left( i \int\mathcal{D}^4x \left( \frac{\alpha}{2} b^{\tilde{i}}b_{\tilde{i}} + \frac{\lambda}{2} B^{\tilde{I}}B_{\tilde{I}} - b^{\tilde{i}}p_{\tilde{i}} - B^{\tilde{I}}P_{\tilde{I}} \right) \right).
\end{equation}
Here $b^{\tilde{i}}$ and $B^{\tilde{I}}$ are Nakanishi-Lautrup auxiliary fields~\cite{Lautrup:1967zz}. After inserting both Eqs.~(\ref{FDidentity1}) and (\ref{FDidentity2}) into the path integral Eq.~(\ref{pathintegral}), one performs inverse gauge transformations corresponding to the parameters $-\varepsilon^{\tilde{i}}$ and $-\Theta^{\tilde{I}}$ and carries out the integration over $p^{\tilde{i}}$ and $P^{\tilde{I}}$ via the Dirac delta function in Eq.~(\ref{FDidentity1}). This leads to the replacements
\begin{equation} \label{auxiliaryreplacement}
    p_{\tilde{i}} \rightarrow f_{\tilde{i} j}\varphi^{j}, \ \ \ \ \ P_{\tilde{I}} \rightarrow F_{\tilde{I} J}\Phi^{J}.
\end{equation}
The modified Lagrangian appearing in the path integral then is
\begin{equation} \label{FDLagrangian}
\begin{split}
    \mathcal{L} & \underbrace{ + \frac{\alpha}{2} b^{\tilde{i}}b_{\tilde{i}} + \frac{\lambda}{2} B^{\tilde{I}}B_{\tilde{I}} - b^{\tilde{i}}f_{\tilde{i} j}\varphi^{j} - B^{\tilde{I}}F_{\tilde{I} J} \varphi^{J}}_{\text{gauge-fixing}}
    \\ & \underbrace{+\bar{c}^{\tilde{i}}f_{\tilde{i} j}r^{j}_{\ \tilde{k}}c^{\tilde{k}} + \bar{D}^{\tilde{I}}F_{\tilde{I} J}R^{J}_{\ \tilde{K}}d^{\tilde{K}} + \bar{c}^{\tilde{i}}f_{\tilde{i} j}r^{j}_{\ \tilde{K}}d^{\tilde{K}} + \bar{d}^{\tilde{I}}F_{\tilde{I} J}R^{J}_{\ \tilde{k}}c^{\tilde{k}}}_{\text{ghost Lagrangian}}.
\end{split}
\end{equation}
The integral over the gauge-parameters in Eq.~(\ref{FDidentity1}) only gives a multiplicative factor and can thus be dropped. Also, the Nakanishi-Lautrup fields are non-dynamical and can thus be eliminated via their EOM. If we define $\mathcal{F}_{\tilde{i}}=f_{\tilde{i} j}\varphi^{j}$ and $\mathcal{F}_{\tilde{I}}=F_{\tilde{I} J} \varphi^{J}$, the EOM of the Nakanishi-Lautrup fields are
\begin{equation} \label{NLEOM1}
    \alpha b_{\tilde{i}} - \mathcal{F}_{\tilde{i}} = 0,
\end{equation}
\begin{equation} \label{NLEOM2}
    \lambda B_{\tilde{I}} - \mathcal{F}_{\tilde{I}} = 0.
\end{equation}
Plugging these back into Eq.~(\ref{FDLagrangian}) the gauge-fixing part takes the form
\begin{equation} \label{gaugefixingLagrangian}
    \mathcal{L}_{GF} = -\frac{1}{2 \alpha} \mathcal{F}_{\tilde{i}}\mathcal{F}^{\tilde{i}} -\frac{1}{2 \lambda} \mathcal{F}_{\tilde{I}}\mathcal{F}^{\tilde{I}}.
\end{equation}
Thus, in order to fix the gauge, one simply adds Eq.~(\ref{gaugefixingLagrangian}) to the Lagrangian of the theory. However, as one can see from Eq.~(\ref{FDLagrangian}), the gauge-fixing procedure is only consistent if one also adds a ghost part 
\begin{equation} \label{FDghostLagrangian}
    \mathcal{L}_{ghost} = \bar{c}^{\tilde{i}}f_{\tilde{i} j}r^{j}_{\ \tilde{k}}c^{\tilde{k}} + \bar{D}^{\tilde{I}}F_{\tilde{I} J}R^{J}_{\ \tilde{K}}d^{\tilde{K}} + \bar{c}^{\tilde{i}}f_{\tilde{i} j}r^{j}_{\ \tilde{K}}d^{\tilde{K}} + \bar{d}^{\tilde{I}}F_{\tilde{I} J}R^{J}_{\ \tilde{k}}c^{\tilde{k}}.
\end{equation}
The full action of the theory then is
\begin{equation} \label{gaugefixedaction}
    S_{full}= S -\frac{1}{2 \alpha} \int d^4x \mathcal{F}_{\tilde{i}}\mathcal{F}^{\tilde{i}} -\frac{1}{2 \lambda} \int d^4x \mathcal{F}_{\tilde{I}}\mathcal{F}^{\tilde{I}} + \int d^4x \mathcal{L}_{ghost}.
\end{equation}


\subsection{Gauge-Fixing and Ghost Actions for Gravitational Theories} \label{Gauge-Fixing and Ghost Actions for Gravitational Theories}

Now we apply the above method to metric theories, tetrad theories and Poincare theories and construct the corresponding gauge-fixing terms and the ghost actions.


\subsubsection{Metric Theories} \label{GF Metric Theories}

The simplest case are theories formulated in terms of the metric, since the only symmetry that requires gauge-fixing is GCT-invariance. A standard choice for the gauge condition is deDonder gauge~\cite{Landau:1975pou, Basile:2024oms}
\begin{equation} \label{deDonder}
    \mathcal{F}^{h}_{\mu} = \partial_{\nu}h^{\nu}_{\  \mu} - \frac{1}{2}\partial_{\mu}h^{\nu}_{\ \nu},
\end{equation}
which leads to a very simple propagator in GR. The corresponding gauge-fixing term that is added to the action then is
\begin{equation} \label{GRgaugefixing}
    S_{GF}[h_{\mu \nu}] = -\frac{1}{\alpha} \int d^4x \mathcal{F}^{h}_{\mu}\mathcal{F}^{h, \mu}.
\end{equation}
When working with higher-curvature theories, it might be beneficial to allow for higher derivatives in the gauge-fixing action. For such theories we therefore consider a generalization of the deDonder gauge condition~\cite{Basile:2024oms}
\begin{equation} \label{generalizeddeDonder}
    \tilde{\mathcal{F}}^{h}_{\mu} = \partial_{\nu}h^{\nu}_{\  \mu} - \frac{1+\beta}{4}\partial_{\mu}h^{\nu}_{\ \nu}
\end{equation}
and a gauge-fixing term
\begin{equation} \label{QGgaugefixing}
    \tilde{S}_{GF}[h_{\mu \nu}] = -\frac{1}{\alpha} \int d^4x \tilde{\mathcal{F}}^{h}_{\mu} \mathcal{Y}^{\mu \nu} \tilde{\mathcal{F}}^{h}_{\nu}
\end{equation}
with
\begin{equation} \label{Yoperator}
    \mathcal{Y}^{\mu \nu} = \eta^{\mu \nu}(1+ \gamma \Box) + \omega \partial^{\mu} \partial^{\nu}.
\end{equation}
Note that the gauge-fixing term Eq.~(\ref{QGgaugefixing}) cannot be brought to the form Eq.~(\ref{gaugefixingLagrangian}) encountered in the Faddeev-Popov ghost action. More precisely, in the derivation of the ghost action the operator $\mathcal{Y}$ enters the Lagrangian Eq.~(\ref{FDLagrangian}), s.t. the Nakanishi-Lautrup fields become dynamical and therefore can no longer be eliminated via their EOM. This leads to a significant complication of the ghost sector, see e.g.~\cite{Ohta:2016jvw}. Here we will restrict the computation of the ghost sector for the standard gauge-fixing term Eq.~(\ref{GRgaugefixing}), which is sufficient to calculate the propagators for all metric theories. However, one can still use propagators obtained via the higher-derivative gauge-fixing term Eq.~(\ref{QGgaugefixing}) for tree-level calculations, since the ghost fields do not contribute at this level. Also, by setting $\gamma=\omega=0$ the higher derivatives are eliminated, s.t. the ghost action is again given by Eq.~(\ref{FDghostLagrangian}). In order to apply the Faddeev-Popov method we need to analyze how the metric transforms under an infinitesimal local GCT Eq.~(\ref{localspacetimetranslation}). Applying Eq.~(\ref{GCT}) to the metric yields (with $x'^{\alpha} = x^{\alpha} - \varepsilon^{\alpha}(x)$)
\begin{equation} \label{linearizeddiffeometric}
\begin{split}
    g'_{\mu \nu}(x') &= \frac{\partial x^{\alpha}}{\partial x'^{\mu}} \frac{\partial x^{\beta}}{\partial x'^{\nu}} g_{\alpha \beta}(x)
    \\ &= \left( \delta^{\alpha}_{\mu}+\frac{\varepsilon^{\alpha}(x)}{\partial x'^{\mu}} \right) \left( \delta^{\beta}_{\nu}+\frac{\varepsilon^{\beta}(x)}{\partial x'^{\nu}} \right)g_{\alpha \beta}(x)
    \\ &= g_{\mu \nu}(x) + g_{\mu \alpha}(x)\partial_{\nu}\varepsilon^{\alpha}(x) + g_{\nu \alpha}(x)\partial_{\mu}\varepsilon^{\alpha}(x) + \mathcal{O}(\varepsilon^2).
\end{split}
\end{equation}
We can also expand the metric as a Taylor series, which gives
\begin{equation} \label{Taylormetric}
    g'_{\mu \nu}(x') = g'_{\mu \nu}(x)-\varepsilon^{\alpha}(x)\partial_{\alpha}g_{\mu \nu}(x) + \mathcal{O}(\varepsilon^2).
\end{equation}
In order to deduce how the metric transforms under an active GCT, we need to compare the original and the transformed metric at the same spacetime coordinate~\cite{Basile:2024oms}. This results in
\begin{equation} \label{activediffeometric}
\begin{split}
    \delta_{\varepsilon}g_{\mu \nu}(x) &= g'_{\mu \nu}(x) - g_{\mu \nu}(x)
    \\ &= \varepsilon^{\alpha}(x)\partial_{\alpha}g_{\mu \nu}(x) + g_{\mu \alpha}(x)\partial_{\nu}\varepsilon^{\alpha}(x) + g_{\nu \alpha}(x)\partial_{\mu}\varepsilon^{\alpha}(x)
    \\ &= \nabla_{\mu}\varepsilon_{\nu}(x) + \nabla_{\nu}\varepsilon_{\mu}(x).
\end{split}
\end{equation}
From this we can read off the transformation behavior of the metric fluctuation. By using Eq.~(\ref{metricpert}) we get
\begin{equation} \label{diffeoh}
\begin{split}
    \delta_{\varepsilon}h_{\mu \nu} &= \nabla_{\mu}\varepsilon_{\nu} + \nabla_{\nu}\varepsilon_{\mu}.
\end{split}
\end{equation}
Comparing with Eq.~(\ref{gaugetrafo1}) we can read off
\begin{equation} \label{FDmetricgaugetrafo}
    r_{\mu \nu \alpha} = \frac{\delta} {\delta\varepsilon^\alpha}\delta_{\varepsilon}h_{\mu \nu} =
    \nabla_{\mu}\eta_{\alpha \nu} + \nabla_{\nu}\eta_{\mu \alpha}.
\end{equation}
We will work out the ghost sector for the gauge condition Eq.~(\ref{generalizeddeDonder}), which reduces to the gauge condition Eq.~(\ref{deDonder}) used in GR for $\beta=1$. The gauge condition can be written as $\tilde{\mathcal{F}}_{\mu}^{h} = \tilde{f}_{\mu}^{\ \alpha \beta}h_{\alpha \beta}$ with
\begin{equation} \label{FDmetricgaugecondition}
    \tilde{f}_{\mu}^{\ \alpha \beta} = \frac{1}{2}\delta^{\alpha}_{\mu}\partial^{\beta} + \frac{1}{2}\delta^{\beta}_{\mu}\partial^{\alpha} - \frac{1+\beta}{4}\eta^{\alpha \beta}\partial_{\mu}.
\end{equation}
Since there is only one gauge symmetry, we only need one Faddeev-Popov ghost-anti-ghost pair, which are of the same tensorial type as the gauge parameter $\varepsilon^{\mu}$ and thus spacetime vectors. The ghost Lagrangian Eq.~(\ref{FDghostLagrangian}) then is
\begin{equation} \label{GRghostLagrangian}
\begin{split}
    \mathcal{L}_{ghost} &= \bar{c}^{\nu} \tilde{f}_{\nu}^{\ \alpha \beta} r_{\alpha \beta \mu}c^{\mu} = -  \frac{1}{2}(1+\beta) \bar{c}^{\alpha } \partial_{\alpha }\nabla^{\beta }c_{\beta } + \bar{c}^{\alpha } \partial^{\beta }\nabla_{\alpha }c_{\beta } + \bar{c}^{\alpha } \partial_{\beta }\nabla^{\beta }c_{\alpha }.
\end{split}
\end{equation}
We can expand Eq.~(\ref{GRghostLagrangian}) in metric fluctuations in order to obtain the ghost propagator and the interactions with gravity. This will be done in Appendix~\ref{Appendix D1}. 


\subsubsection{Tetrad Theories} \label{GF Tetrad Theories}

In theories formulated in terms of the tetrad, there are generally two gauge symmetries that require gauge-fixing, the local Lorentz symmetry of the tangent space indices and the GCT symmetry of the spacetime indices. The general Faddeev-Popov procedure discussed above can be applied to this situation by taking both $\varphi^{i}$ and $\Phi^{I}$ to be the tetrad. We then need two gauge conditions, one for each symmetry that needs to be broken. For the GCT symmetry we again use the deDonder gauge condition in a form appropriate for the tetrad fluctuation, which is obtained from the gauge conditions for $h_{\mu\nu}$ and using Eq.~(\ref{fluctuationrelation}) to linear order
\begin{equation} \label{tetraddeDonder}
    \mathcal{F}^{B}_{\mu} = \frac{1}{2}\left( \partial_{\nu}B^{\nu}_{\phantom{\nu}\mu} + \partial_{\nu}B_{\mu}^{\ \nu} \right) - \beta \partial_{\mu}B^{\nu}_{\ \nu}
\end{equation}
and the gauge-fixing term
\begin{equation} \label{tetraddiffeogaugefixing}
    S_{GF}^{diffeo}[B_{\mu \nu}] = -\frac{1}{\alpha} \int d^4x \mathcal{F}^{B}_{\mu}\mathcal{F}^{B,\ \mu}.
\end{equation}
For higher-derivative theories formulated in terms of the tetrad, one can use the generalization 
\begin{equation} \label{tetradgeneralizeddeDonder}
    \tilde{\mathcal{F}}^{B}_{\mu} = \frac{1}{2}\left( \partial_{\nu}B^{\nu}_{\phantom{\nu}\mu} + \partial_{\nu}B_{\mu}^{\ \nu} \right) - \frac{1+\beta}{4} \partial_{\mu}B^{\nu}_{\ \nu}
\end{equation}
and the gauge-fixing term
\begin{equation} \label{tetradQGgaugefixing}
    \tilde{S}^{diffeo}_{GF}[B_{\mu \nu}] = -\frac{1}{\alpha} \int d^4x \tilde{\mathcal{F}}^{B}_{\mu} \mathcal{Y}^{\mu \nu} \tilde{\mathcal{F}}^{B}_{\nu},
\end{equation}
where $\mathcal{Y}^{\mu \nu}$ is given by Eq.~(\ref{Yoperator}). Similar to the situation in GR, we restrict the construction of the ghost action to the standard gauge-fixing Eq.~(\ref{tetraddiffeogaugefixing}), since the higher-derivative gauge-fixing term Eq.~(\ref{tetradQGgaugefixing}) is incompatible with the specific Faddeev-Popov method as employed here. Propagators obtained via Eq.~(\ref{tetradQGgaugefixing}) will therefore only be used for tree-level calculations. The local Lorentz symmetry can be broken via the gauge condition~\cite{Deser:1974cy}
\begin{equation} \label{tetradLorentzcondition}
    \mathcal{F}^{B}_{\mu \nu} = B_{\mu \nu} - B_{\nu \mu}
\end{equation}
and the gauge-fixing term
\begin{equation} \label{tetradLorentzgaugefixing}
    S_{GF}^{Lorentz}[B_{\mu \nu}] = -\frac{1}{\lambda} \int d^4x \mathcal{F}^{B}_{\mu \nu}\mathcal{F}^{B, \mu \nu}.
\end{equation}
Note that for the action of teleparallel gravity Eq.~(\ref{teleparallelaction}) the local Lorentz invariance is generally lost, except for the special case of TEGR. In theories where the local Lorentz symmetry is absent, there is no need to include the gauge-fixing term Eq.~(\ref{tetradLorentzgaugefixing}) and the GCT gauge-fixing Eq.~(\ref{tetraddiffeogaugefixing}) is sufficient. The gauge conditions Eqs.~(\ref{tetraddeDonder}) and (\ref{tetradLorentzcondition}) can now be written as $\mathcal{F}^{B}_{\nu}=f_{\nu a}^{\ \ \mu}B^{a}_{\phantom{a} \mu}$ and $\mathcal{F}_{bc}^{B} = F_{bc a}^{\ \ \ \mu}B^{a}_{\phantom{a} \mu}$ with
\begin{equation} \label{FDtetraddiffeogaugecondition}
    f_{\nu a}^{\ \ \mu} = \frac{1}{2}\left( \delta^{\mu}_{\nu} \partial_{a} + \eta_{a \nu}\partial^{\mu} \right) - \beta \delta^{\mu}_{a} \partial_{\nu},
\end{equation}
\begin{equation} \label{FDtetradLorentzgaugecondition}
    F_{bc a}^{\ \ \ \mu} = \eta_{ab}\delta_{c}^{\mu} - \eta_{ac}\delta_{b}^{\mu}.
\end{equation}
We then need the transformation behavior of the tetrad under both GCT's and Lorentz transformations. In section \ref{Gauge Structure of Poincare Gravity} we have seen that under an infinitesimal local Poincare transformation the tetrad transforms according to Eq.~(\ref{ECtetradPoincaretrafo}). At linear order we then have
\begin{equation} \label{Lorentztetrad}
    \delta_{\lambda}e^{a}_{\phantom{a} \mu} = \lambda^{a}_{\ b}e^{b}_{\ \mu},
\end{equation}
\begin{equation} \label{diffeotetrad}
\begin{split}
    \delta_{\varepsilon}e^{a}_{\phantom{a} \mu} = - \varepsilon^{\alpha}\partial_{\alpha}e^{a}_{\phantom{a} \mu} - e^{a}_{\phantom{a} \alpha}\partial_{\mu} \varepsilon^{\alpha}.
\end{split}
\end{equation}
From this we can deduce the transformation behavior of the tetrad fluctuation under these symmetries\footnote{We note that, following 't Hooft, only the quantum fluctuations are transformed, while the background field stays untransformed. Hence, via the Faddeev-Popov procedure the symmetries will be broken only for the quantum fluctuations but not the the background field.}
\begin{equation} \label{diffeoB}
    \delta_{\varepsilon}B^{a}_{\phantom{a} \mu} = - \varepsilon^{\alpha}\partial_{\alpha}B^{a}_{\phantom{a} \mu} - \delta^{a}_{\alpha}\partial_{\mu} \varepsilon^{\alpha} - B^{a}_{\phantom{a} \alpha}\partial_{\mu} \varepsilon^{\alpha},
\end{equation}
\begin{equation} \label{LorentzB}
    \delta_{\lambda}B^{a}_{\phantom{a} \mu} = \lambda^{a}_{\ b}\delta^{b}_{\mu} + \lambda^{a}_{\ b}B^{b}_{\mu},
\end{equation}
allowing us to read off
\begin{equation} \label{FDtetraddiffeotrafo}
    r^{a}_{\phantom{a} \mu \alpha} = -\partial_{\alpha}B^{a}_{\phantom{a} \mu} - B^{a}_{\phantom{a} \alpha}\partial_{\mu} - \delta^{a}_{\alpha}\partial_{\mu},
\end{equation}
\begin{equation} \label{FDtetradLorentztrafo}
    r^{a}_{\phantom{a} \mu bc} = \delta^{a}_{[b}\eta_{c] \mu} + \delta^{a}_{[b}B_{c] \mu}.
\end{equation}
The ghost pair for the GCT symmetry is the same as for the metric theories. For the local Lorentz symmetry we need an additional ghost pair, $\bar{d}^{ab},d^{ab}$, which are anti-symmetric rank-2 tensors that again obey Fermi statistics. The ghost Lagrangian following from Eq.~(\ref{FDghostLagrangian}) and the corresponding Feynman rules can be found in Appendix~\ref{Appendix D1}1. 


\subsubsection{Poincare Theories} \label{GF Poincare Theories}

Finally, in Poincare theories we need to gauge-fix the local Poincare symmetry, which is done by individually gauge-fixing the GCT symmetry and the local Lorentz symmetry in the same way as for tetrad theories. The main difference is that now we have two fields that are both subject to these gauge transformations. This is however the exact situation discussed in section \ref{Faddeev-Popov Ghost Method}, so the Faddeev-Popov method can be applied in a straightforward way. We start by imposing one gauge condition on each of the two fields. For the tetrad we use a rescaled version of the (generalized) deDonder gauge condition, which reads
\begin{equation} \label{ECdiffeocondition}
    \bar{\mathcal{F}}^{B}_{\mu} =  \partial_{\nu}B^{\nu}_{\phantom{\nu}\mu} + \partial_{\nu}B_{\mu}^{\ \nu}  - 2\beta \partial_{\mu}B^{\nu}_{\ \nu},
\end{equation}
while for the spin connection we choose
\begin{equation} \label{ECLorentzcondition}
    \mathcal{F}^{\omega}_{ab} = \partial^{\mu}\omega_{ab \mu}.
\end{equation}
The full gauge-fixing action then is
\begin{equation} \label{ECgaugefixing}
    S_{GF}[B_{\mu \nu}, \omega^{ab}_{\ \ \rho}] = -\frac{1}{2 \alpha} \int d^4x \bar{\mathcal{F}}^{B}_{\mu}\bar{\mathcal{F}}^{B, \mu} -\frac{1}{2 \lambda} \int d^4x \mathcal{F}^{\omega}_{ab}\mathcal{F}^{\omega, ab}.
\end{equation}
Note that in the first-order formalism, in which $e^{a}_{\phantom{a}\mu}$ and $\omega^a_{\phantom{a}b\mu}$ are independent, all terms included in the QPG-action Eq.~(\ref{QPGaction}) contain at most two derivatives, s.t. there is no need for higher-derivative gauge-fixing terms. We can write the gauge-fixing conditions Eqs.~(\ref{ECdiffeocondition}) and (\ref{ECLorentzcondition}) as $\bar{\mathcal{F}}^{B}_{\nu}=f_{\nu a}^{\ \ \mu}B^{a}_{\phantom{a} \mu}$ and $\mathcal{F}^{\omega}_{cd}=F_{cdab}^{\ \ \ \ \ \mu}\omega^{ab}_{\ \ \mu}$ with
\begin{equation} \label{FDECtetradgaugecondition}
    f_{\nu a}^{\ \ \mu} = \delta^{\mu}_{\nu}\partial_{a} + \eta_{a \nu}\partial^{\mu} - 2\beta \delta^{\mu}_{a}\partial_{\nu},
\end{equation}
\begin{equation} \label{FDECspinconnectiongaugecondition}
    F_{cdab}^{\ \ \ \ \ \mu} = \eta_{c[a}\eta_{b]d}\partial^{\mu}.
\end{equation}
The transformation behavior of the tetrad under GCT's and local Lorentz transformations is still given by Eqs.~(\ref{diffeotetrad}) and (\ref{Lorentztetrad}). For the spin connection we found in section \ref{Gauge Structure of Poincare Gravity} the transformation behavior Eq.~(\ref{ECconnectionPoincaretrafo}), which at linear order yields\footnote{To obtain Eq.~(\ref{diffeospinconnection}) we have performed the shift $\lambda^{ab}\to\lambda^{ab} + \omega^{ab}_{\ \ \nu}\varepsilon^{\nu}$, which amounts to the elimination of an unphysical "surface term".}
\begin{equation} \label{Lorentzspinconnection}
    \delta_{\lambda} \omega^{ab}_{\ \ \mu} = - \partial_{\mu}\lambda^{ab} + \lambda^{a}_{\ c}\omega^{cb}_{\ \ \mu} + \lambda^{b}_{\ c}\omega^{ac}_{\ \ \mu},
\end{equation}
\begin{equation} \label{diffeospinconnection}
    \delta_{\varepsilon} \omega^{ab}_{\ \ \mu} = -\varepsilon^{\alpha}\partial_{\alpha}\omega^{ab}_{\ \ \mu} - \omega^{ab}_{\ \ \alpha}\partial_{\mu}\varepsilon^{\alpha}.
\end{equation}
From these we can read off
\begin{equation} \label{FDspinconnectiondiffeotrafo}
    R_{ab \mu \alpha} = -\partial_{\alpha}\omega_{ab \mu} - \omega_{ab \alpha}\partial_{\mu},
\end{equation}
\begin{equation} \label{FDspinconnectionLorentztrafo}
    R_{ab \mu cd} = -\eta_{a[c}\eta_{d]b}\partial_{\mu} + \omega_{b[c|\mu|}\eta_{d]a} + \omega_{a[d|\mu|}\eta_{c]b}.
\end{equation}
The ghost fields are the same as in the tetrad theories and the ghost Lagrangian can be obtained via Eq.~(\ref{FDghostLagrangian}). We again refer to Appendix~\ref{Appendix D1} for the Feynman rules arising from this Lagrangian.


\section{Propagators and Degrees of Freedom} \label{Propagators and Degrees of Freedom}

Having the gauge-fixing terms for all relevant symmetries at hand, we can now proceed to the computation of the propagators of the theories described in section \ref{Gauge Theories of Gravity}. We start by reviewing the spin projector formalism, which is extremely useful for the handling of kinetic terms and propagators. Next we discuss the inversion of the kinetic operators and give explicit expressions for the propagators of many concrete models. Finally, we also use the spin projector formalism to deduce the physical DOF encoded in each model. 


\subsection{Spin Projector Formalism} \label{Spin Projector Formalism}

The spin projector formalism can be used for the computation of propagators, as well as for the extraction of the physical DOF. We follow~\cite{Basile:2024oms} in our presentation of this formalism. One makes use of the fact that every Lorentz tensor can be decomposed into irreducible representations of the subgroup $SO(3)$ of the full Lorentz group, which are labeled by the spin $J$ of the representation. The dimension of each representation is given by $2J+1$. The spin projectors then project a tensor onto the individual representations. For the analysis of the theories listed in section \ref{Gauge Theories of Gravity} we need spin projectors for the metric, the tetrad and the spin connection. We start by noting that a four-vector $V^{\mu}$ can be decomposed into a scalar representation and a three-dimensional vector representation
\begin{equation} \label{vectordecomposition}
    V^{\mu} \in \mathbf{0} \oplus \mathbf{1}.
\end{equation}
A rank-two tensor $A^{\mu \nu}$ is given by the tensor product of two four-vectors, s.t. we can write
\begin{equation} \label{rank2rep}
    A^{\mu \nu} \in (\mathbf{0} \oplus \mathbf{1}) \otimes (\mathbf{0} \oplus \mathbf{1}).
\end{equation}
In order to simplify the above expression we use that
\begin{equation} \label{reptensorproduct}
    J_1 \otimes J_2 =   \bigoplus_{J=|J_1 - J_2 |}^{J_1 + J_2} \ J
\end{equation}
to obtain
\begin{equation} \label{rank2decomposition}
    A^{\mu \nu} \in (\mathbf{0} \oplus \mathbf{1}) \otimes (\mathbf{0} \oplus \mathbf{1}) = \underbrace{\mathbf{0} \oplus \mathbf{0} \oplus \mathbf{1} \oplus \mathbf{2}}_{\text{symm}} \ \ \oplus \underbrace{\mathbf{1} \oplus \mathbf{1}}_{\text{anti-symm}}.
\end{equation}
As indicated in Eq.~(\ref{rank2decomposition}), a general rank-2 tensor consists of a symmetric part and an anti-symmetric part. While the metric is symmetric and thus has a vanishing anti-symmetric part, for the tetrad both the symmetric part and the anti-symmetric part will be non-vanishing. Moving on to the spin connection, a general rank-3 tensor will be given as a tensor product of three vector representations
\begin{equation}
    \omega^{ab}_{\ \ \mu} \in (\mathbf{0} \oplus \mathbf{1}) \otimes (\mathbf{0} \oplus \mathbf{1}) \otimes (\mathbf{0} \oplus \mathbf{1}).
\end{equation}
However, since the spin connection is anti-symmetric in its first two indices, we only need the anti-symmetric part of the first factor $(\mathbf{0} \oplus \mathbf{1}) \otimes (\mathbf{0} \oplus \mathbf{1})$, which can be seen from Eq.~(\ref{rank2decomposition}) to be $(\mathbf{1} \oplus \mathbf{1})$. We thus have
\begin{equation} \label{rank3decomposition}
    \omega^{ab}_{\ \ \mu} \in (\mathbf{1} \oplus \mathbf{1}) \otimes (\mathbf{0} \oplus \mathbf{1}) = \mathbf{0} \oplus \mathbf{0} \oplus \mathbf{1} \oplus \mathbf{1} \oplus \mathbf{1} \oplus \mathbf{1} \oplus \mathbf{2} \oplus \mathbf{2}.
\end{equation}
To each of the terms in Eqs.~(\ref{rank2decomposition}) and (\ref{rank3decomposition}) now corresponds a spin projector that projects the field onto the respective representation. These operators do however not form complete bases in the spaces of rank-2 tensors and rank-3 tensors, respectively. Thus, if one wants to utilize the spin projectors to decompose kinetic operators and propagators, one has to include additional operators to obtain complete bases. For the tetrad and the spin connection, a full list of spin projectors and basis elements has been obtained in~\cite{Sezgin:1979zf}. For simplicity we will refer to all these operators as spin projectors, even though the additional basis elements are not actual projectors. A complete list of spin projectors can be found in Appendix~\ref{Appendix B}. The spin projectors needed for a rank-2 tensor are given in Eqs.~(\ref{hprojector2p}) - (\ref{hprojector1mx}). For the metric one only needs the subset Eqs.~(\ref{hprojector2p})-(\ref{hprojector0px}) corresponding to the symmetric part in Eq.~(\ref{rank2decomposition}), while for the tetrad all of the operators are needed. For the spin connection, the relevant operators are given in Eqs.~(\ref{wprojector2p}) - (\ref{wprojector2m}). In theories where both curvature and torsion are non-vanishing, we will also encounter propagators that mix the tetrad and the spin connection. These can be decomposed in terms of the operators Eqs.~(\ref{Bwprojector2p}) - (\ref{Bwprojector1md}), as well as the ones defined via Eq.~(\ref{WBprojectors}).


\subsection{Kinetic Terms, Propagators and Degrees of Freedom} \label{Kinetic Terms, Propagators and Degrees of Freedom}

By expanding the action in terms of quantum fluctuations and collecting all terms quadratic in the quantum fields one obtains the quadratic action $S^{(2)}[\bar{\varphi}^i,\varphi^i]$. Via partial integration this can be brought into the form
\begin{equation} \label{quadraticaction}
    S^{(2)}[\bar{\varphi}^i,\varphi^i] = \int d^4x \varphi^{i}_{I} \mathbb{K}^{I J} \varphi^{j}_{J}.
\end{equation}
Here $\mathbb{K}^{IJ}$ is the kinetic operator and $I,J$ denote the index sets of the fields in the quadratic action. The indices $i,j$ account for the possibility of mixed terms between different fields. In the following we will compute the kinetic operators for all models listed in section \ref{Gauge Theories of Gravity} and invert them to obtain the propagators. By decomposing these propagators into spin projector bases one can then read off the physical DOF present in each model.


\subsubsection{Metric Theories} \label{Kin Metric Theories}

In the case of metric theories, the quadratic action reads
\begin{equation} \label{quadraticmetricaction}
    S^{(2)}[h_{\mu \nu}] = \frac{1}{2} \int d^4x h_{\mu \nu} \mathbb{K}^{\mu \nu \alpha \beta} h_{\alpha \beta},
\end{equation}
where a factor of $\frac{1}{2}$ has been pulled out to bring the kinetic term to a canonical form. The kinetic operator in Eq.~(\ref{quadraticmetricaction}) is symmetric in $\{\mu,\nu \}$, $\{\alpha,\beta \}$ and under the exchange $\{\mu,\nu \} \leftrightarrow \{\alpha,\beta \}$. Next we also write the gauge-fixing term in the form
\begin{equation} \label{quadraticmetricgaugefixingaction}
    -\frac{1}{\alpha} \int d^4x \mathcal{F}^{h}_{\mu}\mathcal{F}^{h,\ \mu} = \frac{1}{2} \int d^4x h_{\mu \nu} \mathbb{K}_{GF}^{\mu \nu \alpha \beta} h_{\alpha \beta}.
\end{equation}
For GR we use the gauge-fixing Eq.~(\ref{GRgaugefixing}), while for QG and $f(R)$-gravity we use the higher-derivative gauge-fixing Eq.~(\ref{QGgaugefixing}). Eq.~(\ref{quadraticmetricgaugefixingaction}) is then added to Eq.~(\ref{quadraticmetricaction}) to obtain
\begin{equation} \label{quadraticmetricfullaction}
    \tilde{S}^{(2)}[h_{\mu \nu}] = \frac{1}{2} \int d^4x h_{\mu \nu} \tilde{\mathbb{K}}^{\mu \nu \alpha \beta} h_{\alpha \beta},
\end{equation}
with $\tilde{\mathbb{K}}^{\mu \nu \alpha \beta}=\mathbb{K}^{\mu \nu \alpha \beta}+\mathbb{K}_{GF}^{\mu \nu \alpha \beta}$. Since the explicit expressions for the kinetic operators are typically rather cumbersome, we find it convenient to decompose them into the appropriate spin projector basis and present them in the form of spin projector coefficients. The coefficients for the gauge-fixed kinetic operators of GR, QG and $f(R)$-gravity can be found in Appendix~\ref{Appendix C1}. The next step is to invert the kinetic operator in Eq.~(\ref{quadraticmetricfullaction}) to obtain the propagator. More precisely, the propagator $\mathcal{G}_{h}$ of a metric theory is the unique solution to the equation
\begin{equation} \label{metricpropagator}
    \mathcal{G}_{h, \mu \nu \rho \sigma}\tilde{\mathbb{K}}^{\rho \sigma \alpha \beta} = i \mathbbm{1}_{h, \mu \nu}^{\ \ \ \ \alpha \beta },
\end{equation}
where $\mathbbm{1}_{h}$ is defined in Eq.~(\ref{Idh}). In the same way as the kinetic term, the propagator can be decomposed into the spin projectors Eqs.~(\ref{hprojector2p})-(\ref{hprojector0px}). One can therefore use these operators to form an ansatz for the propagator and determine the coefficients by solving Eq.~(\ref{metricpropagator}). Note that the propagator will have the same symmetries as the corresponding kinetic term. The propagators will be presented in the same way as the kinetic terms, namely in the form of spin projector coefficients. These can be found in Appendix~\ref{Appendix C2}, while here we only give the propagators for specific choices of the gauge-fixing parameters. In GR, the standard gauge choice is $\alpha=1$, for which the propagator reads
\begin{equation} \label{GRreducedpropagator}
    \mathcal{G}_{h, \mu \nu \alpha \beta}^{GR} = - \frac{i }{2 p^{2}{}}( \eta_{\mu \beta } \eta_{\nu \alpha } + \eta_{\mu \alpha } \eta_{\nu \beta }- \eta_{\alpha \beta } \eta_{\mu \nu }).
\end{equation}
This is the well-known graviton propagator in deDonder gauge. We now want to deduce the physical on-shell DOF of GR from the propagator coefficients Eq.~(\ref{GRpropagator}). The terms in the propagator that depend on the gauge-fixing parameters correspond to pure gauge degrees of freedom, so we only need to consider the terms in the coefficients that are independent of all gauge-fixing parameters. Also, any terms proportional to the momentum $P_{\mu}$ vanish when contracting the propagator with a conserved source, allowing us to drop any contributions with uncontracted momenta~\cite{Basile:2024oms}. In the case of a metric theory, only the spin projectors Eqs.~(\ref{hprojector2p}) and (\ref{hprojector0pa}) contain terms without uncontracted momenta. Finally, we are only interested in propagating degrees of freedom, so we can ignore any terms with no momentum dependence. Taking these considerations into account, the part of the GR-propagator encoding the physical on-shell DOF is
\begin{equation} \label{GRDOF}
    \mathcal{\bar{G}}_h^{GR} =-\frac{i}{p^2}\left( \mathcal{P}^{(2,+)} - \frac{1}{2}\mathcal{P}^{(0,+,a)} \right).
\end{equation}
The first term encodes five DOF corresponding to the helicities $\{-2,\dots,+2 \}$. The $\pm 1$-modes drop out on-shell,
 while the longitudinal $0$-mode is canceled by the contribution from $\mathcal{P}^{(0,+,a)}$, thus only leaving the two helicities $\pm 2$~\cite{Basile:2024oms}. These are precisely the physical DOF of the massless graviton. For QG we set $\alpha=1, \ \beta=0, \ \gamma=-c_2, \ \omega=\frac{1+c_2 p^2}{3p^2}$ and define $m_0^2 = \frac{1}{c_0}, \ m_2^2 = \frac{1}{c_2}$. The propagator then takes the form
\begin{equation} \label{QGreducedpropagator}
\begin{split}
    \mathcal{G}_{h, \mu \nu \alpha \beta}^{QG} =  & -\frac{i m_{2}^2 }{2 p^{2}{} (m_{2}^2 + p^{2}{})} \left(\eta_{\mu \beta } \eta_{\nu \alpha } + \eta_{\mu \alpha } \eta_{\nu \beta }   \right) -  \frac{i m_{2}^2 }{3 p^{4}{} (m_{2}^2 + p^{2}{})} \left( \eta_{\mu \nu } P_{\alpha } P_{\beta } + \eta_{\alpha \beta } P_{\mu } P_{\nu } \right)
    \\ &+\frac{i \bigl(2 m_{2}^2 p^{2}{} + m_{0}^2 (3 m_{2}^2 + p^{2}{})\bigr) \eta_{\alpha \beta } \eta_{\mu \nu }}{6 p^{2}{} (m_{0}^2 + p^{2}{}) (m_{2}^2 + p^{2}{})}.
\end{split}
\end{equation}
The mass parameters $m_0$ and $m_2$ in Eq.~(\ref{QGreducedpropagator}) already indicate the appearance of new degrees of freedom. Indeed, the part of the propagator encoding the physical on-shell DOF reads
\begin{equation} \label{QGDOF}
\begin{split}
    \mathcal{\bar{G}}_h^{QG} =&-\frac{i}{p^2}\left( \frac{m_2^2}{p^2+m_2^2}\mathcal{P}^{(2,+)} - \frac{1}{2} \frac{m_0^2}{p^2+m_0^2}\mathcal{P}^{(0,+,a)} \right) \\ = &-\frac{i}{p^2}\left( \mathcal{P}^{(2,+)} - \frac{1}{2}\mathcal{P}^{(0,+,a)} \right) + \frac{i}{p^2+m_2^2}\mathcal{P}^{(2,+)} - \frac{1}{2}\frac{i}{p^2+m_0^2}\mathcal{P}^{(0,+,a)},
\end{split}
\end{equation}
where we have used a partial fraction decomposition w.r.t. $p^2$ to separate the massless contributions from the massive ones. We recover the DOF of the graviton, as well as two additional massive contributions, a scalar field of mass $m_0$ and a spin-2 field of mass $m_2$. While the scalar field is a healthy new DOF, the massive spin-2 field turns out to be a ghost~\cite{Donoghue:2021cza,Basile:2024oms}, leading to potential issues like causality or unitarity violations related to Ostrogradsky instabilities~\cite{Ostrogradsky:1850fid,Woodard:2015zca}. There are however numerous approaches to resolve this ghost issue, see e.g.~\cite{Kuntz:2024rzu,Salvio:2018crh,Lee:1969fy,Anselmi:2018bra,Donoghue:2019fcb}. For $f(R)$-gravity we use the same gauge-fixing parameters as for QG, but for $c_2=0$. More precisely, we set $\alpha=1, \ \beta=0, \ \gamma=0, \ \omega=\frac{1}{3p^2}$ and again define $m_{0}^2=\frac{1}{c_0}$. The propagator then is
\begin{equation} \label{fRreducedpropagator}
    \mathcal{G}_{h, \mu \nu \alpha \beta}^{f(R)} = -  \frac{i }{3 p^{4}{}} \left(\eta_{\mu \nu } P_{\alpha } P_{\beta } + \eta_{\alpha \beta } P_{\mu } P_{\nu } \right) -  \frac{i }{2 p^{2}{}} \left(\eta_{\mu \beta } \eta_{\nu \alpha } + \eta_{\mu \alpha } \eta_{\nu \beta } \right) + \frac{i (3 m_{0}{}^2 + 2 p^{2}{}) \eta_{\alpha \beta } \eta_{\mu \nu }}{6 p^{2}{} (m_{0}{}^2 + p^{2}{})}.
\end{equation}
This propagator can also be obtained from Eq.~(\ref{QGreducedpropagator}) by taking the limit $m_2 \rightarrow \infty$. The physical on-shell DOF of $f(R)$-gravity can also be obtained from those of QG Eq.~(\ref{QGDOF}) in this limit. One obtains
\begin{equation} \label{fRDOF}
    \mathcal{\bar{G}}_h^{f(R)} = -\frac{i}{p^2}\left(\mathcal{P}^{(2,+)} - \frac{1}{2} \frac{m_0^2}{p^2+m_0^2}\mathcal{P}^{(0,+,a)} \right) = -\frac{i}{p^2}\left( \mathcal{P}^{(2,+)} - \frac{1}{2}\mathcal{P}^{(0,+,a)} \right) - \frac{1}{2}\frac{i}{p^2+m_0^2}\mathcal{P}^{(0,+,a)}.
\end{equation}
We thus find the same new scalar DOF as in quadratic gravity, while the massive spin-2 ghost is absent. Even though the absence of the ghost field is an advantage of $f(R)$-gravity over QG, in contrast to the latter theory the former one is not renormalizable~\cite{Stelle:1976gc}. At this point we want to note that the parameter choices for $\omega$ made for QG and $f(R)$-gravity above depend on the inverse squared momentum. In position space, these parameters then correspond to non-local differential operators. Since the operator $\mathcal{Y}$ enters the ghost sector of the theory, the momentum-dependence of $\omega$ leads to additional complications. However, as we have already discussed in section \ref{Gauge-Fixing Procedure and Ghost Contributions}, we only consider the ghost sector for the gauge-fixing Eq.~(\ref{GRgaugefixing}) without the additional $\mathcal{Y}$-operator, meaning that the gauge-fixed propagators Eqs.~(\ref{QGreducedpropagator}) and (\ref{fRreducedpropagator}) can only be used at tree-level either way. If one wants to construct the ghost sector for the more complicated gauge-fixing involving $\mathcal{Y}$, the parameter $\omega$ should be chosen without any momentum dependence. 


\subsubsection{Tetrad Theories} \label{Kin Tetrad Theories}

The quadratic action of tetrad theories is very similar to that of a metric theory
\begin{equation} \label{quadratictetradaction}
    S^{(2)}[B_{a \mu}] = \int d^4x \frac{1}{2}B_{a \mu} \mathbb{K}^{a \mu b \nu} B_{b \nu}.
\end{equation}
However, while the kinetic operator is still symmetric under the pair exchange $\{a,\mu \} \leftrightarrow \{b,\nu \}$, it has no additional symmetries and the same will be true for the propagator. We write the sum of the two gauge-fixing terms as 
\begin{equation} \label{quadratictetradgaugefixingaction}
    -\frac{1}{\alpha} \int d^4x \mathcal{F}^{B}_{\mu}\mathcal{F}^{B,\ \mu} -\frac{1}{\lambda} \int d^4x \mathcal{F}^{B}_{\mu \nu}\mathcal{F}^{B,\ \mu \nu}  = \frac{1}{2}B_{a \mu} \mathbb{K}_{GF}^{a \mu b \nu} B_{b \nu}.
\end{equation}
For the gauge-fixing of the local Lorentz symmetry we will use Eq.~(\ref{tetradLorentzgaugefixing}). On the other hand, for the translational gauge fixing we will use Eq.~(\ref{tetraddiffeogaugefixing}) for tetrad-GR, general teleparallel gravity, TEGR and $f(\mathcal{T})$-gravity, while using Eq.~(\ref{tetradQGgaugefixing}) for tetrad-QG, tetrad-$f(R)$-gravity, TEQG and TE$f(R)$-gravity. The respective gauge-fixing part is then added to Eq.~(\ref{quadratictetradaction}), resulting in 
\begin{equation} \label{quadratictetradfullaction}
    \tilde{S}^{(2)}[B_{a \mu}] = \int d^4x \frac{1}{2}B_{a \mu} \tilde{\mathbb{K}}^{a \mu b \nu} B_{b \nu},
\end{equation}
again with $\tilde{\mathbb{K}}^{a \mu b \nu}=\mathbb{K}^{a \mu b \nu}+\mathbb{K}_{GF}^{a \mu b \nu}$. The kinetic terms of all tetrad theories given in section \ref{Gauge Theories of Gravity} can again be found in the form of spin projector coefficients in Appendix~\ref{Appendix C1}. For tetrad-GR we find that the coefficients corresponding to the symmetric spin projectors agree with the respective coefficients of the kinetic term of GR, while the coefficients corresponding to the anti-symmetric spin projectors are either pure gauge or vanishing\footnote{In fact, in any theory with local Lorentz invariance, the anti-symmetric part of the tetrad can always be set to zero via a suitable gauge choice, so it cannot contain any physical DOF.}. Thus, after the decomposition into spin projectors, the kinetic terms of metric-GR and tetrad-GR coincide up to gauge-dependent terms. This is in fact a reccurring pattern. For tetrad-QG we find that the symmetric spin projector coefficients agree with the coefficients of metric-QG, while the anti-symmetric spin projector coefficients are the same as for tetrad-GR. This is also true for tetrad-$f(R)$-gravity. We thus conclude that the only difference between the kinetic terms of theories in the metric formulation and those of the corresponding tetrad theories are additional pure gauge terms in the anti-symmetric part of the tetrad kinetic terms. Moving on to teleparallel models, the kinetic terms of TEGR, TEQG and TE$f(R)$-gravity agree with those of tetrad-GR, tetrad-QG and tetrad-$f(R)$-gravity, respectively. In fact, we will see later on that the entire perturbative action of a teleparallel model precisely agrees with the action of the corresponding curvature-based model in the tetrad formulation. Those two types of theories thus yield exact the same Feynman rules, which is why we will no longer treat them individually from here on. Regarding the remaining teleparallel models, $f(\mathcal{T})$-gravity also has the same kinetic term as TEGR and thus as tetrad-GR, since the $\mathcal{T}^2$-term does not contribute at the quadratic level. For the general teleparallel action Eq.~(\ref{teleparallelaction}) the kinetic term naturally differs from that of TEGR and the coefficients can be found in Appendix~\ref{Appendix C1}. 
 
In principle, the inversion of the kinetic operator works in the same way as for metric theories. One makes an ansatz from the spin projectors Eqs.~(\ref{hprojector2p})-(\ref{hprojector1mx}) and obtains the propagator as the unique solution to the relation
\begin{equation} \label{tetradpropagator}
    \mathcal{G}_{B, a \mu c \lambda}\tilde{\mathbb{K}}^{c \lambda b \nu} = i \mathbbm{1}_{B, a \mu}^{\ \ \ \ \ b \nu }.
\end{equation}
Due to the reduced symmetries of the kinetic operator, the appropriate identity element on the RHS of Eq.~(\ref{tetradpropagator}) is now given by Eq.~(\ref{IdB}). We will again give the propagators of the individual models with arbitrary gauge-fixing parameters in the form of spin projector coefficients in Appendix~\ref{Appendix C2}, while only presenting propagators for specific choices of the gauge-fixing parameters here. Note that due to the uniqueness of the propagator, if two theories have the same kinetic operator, the propagators of the theories naturally coincide as well, so the discussion about the agreement of kinetic terms between different formulations of the same theory applies to the propagators as well. For tetrad-GR we choose $\alpha=1, \beta=\frac{1}{2}$ and $\lambda=8$, which reduces the propagator to
\begin{equation} \label{tetradGRreducedpropagator}
    \mathcal{G}_{B, a \mu b \nu}^{GR} = -\frac{i}{2 p^{2}{}}\left(  (1 - p^{2}{}) \eta_{a \nu } \eta_{\mu b } +  (1 + p^{2}{}) \eta_{a b } \eta_{\mu \nu }-\eta_{a \mu }\eta_{b \nu } \right).
\end{equation}
One can see that this is very similar to the graviton propagator of GR Eq.~(\ref{GRreducedpropagator}), differing only by constant terms arising from the gauge-fixing action for the local Lorentz symmetry Eq.~(\ref{tetradLorentzgaugefixing}). In the case of tetrad-QG we set $\alpha=1, \ \beta=0, \ \gamma=-c_2, \ \omega=\frac{1+c_2 p^2}{p^2}, \ \lambda=8$ and again define $m_0^2 = \frac{1}{c_0}, m_2^2 = \frac{1}{c_2}$. The propagator then takes the form
\begin{equation} \label{tetradQGreducedpropagator}
\begin{split}
    \mathcal{G}_{B, a \mu b \nu}^{QG} = &- \frac{i}{2 p^{2}{} (m_{2}^2 + p^{2}{})} \left( \left(m_{2}^2 (1 - p^{2}{})-p^{4}\right) \eta_{a\nu } \eta_{\mu b} + \left(m_{2}^2 (1 + p^{2}{})+p^{4}\right) \eta_{ab} \eta_{\mu \nu } \right)    
 \\ &-  \frac{i m_{2}^2 }{3 p^{4} (m_{2}^2 + p^{2}{})} \left( \eta_{a\mu } P_{b} P_{\nu } + \eta_{b\nu } P_{a} P_{\mu } \right) +\frac{i \bigl(2 m_{2}^2 p^{2}{} + m_{0}^2 (3 m_{2}^2 + p^{2}{})\bigr) \eta_{a\mu } \eta_{b\nu }}{6 p^{2}{} (m_{0}^2 + p^{2}{}) (m_{2}^2 + p^{2}{})}.
\end{split}  
\end{equation}
This is again very similar to the propagator of metric-QG Eq.~(\ref{QGreducedpropagator}), differing only by terms induced by the Lorentz gauge-fixing action. The gauge-fixed propagator of $f(R)$-gravity can be obtained from Eq.~(\ref{tetradQGreducedpropagator}) by taking the limit $m_2\rightarrow \infty$, resulting in

\begin{equation} \label{tetradfRreducedpropagator}
\begin{split}
    \mathcal{G}_{B, a \mu b \nu}^{f(R)} = &-\frac{i}{2p^2} \left( (1-p^2)\eta_{a\nu } \eta_{\mu b} + (1 + p^{2}{}) \eta_{ab} \eta_{\mu \nu } \right)
    \\ &-  \frac{i }{3 p^{4}{}} \left( \eta_{b\nu } P_{a} P_{\mu } + \eta_{a\mu } P_{b} P_{\nu } \right)  + \frac{i (3 m_{0}{}^2 + 2 p^{2}{}) \eta_{a\mu } \eta_{b\nu }}{6 p^{2}{} (m_{0}{}^2 + p^{2}{})}.
\end{split}
\end{equation}
As was the case for the respective metric theories, the gauge-fixed propagators for tetrad-QG and tetrad-$f(R)$-gravity are only suited for tree-level calculations due to the additional operator $\mathcal{Y}$ in the gauge-fixing Eq.~(\ref{tetradQGgaugefixing}) and the momentum-dependence of $\omega$. When extracting the physical on-shell DOF from a tetrad propagator, we note that in addition to the spin projectors Eqs.~(\ref{hprojector2p}) and (\ref{hprojector0pa}) also the anti-symmetric operator Eq.~(\ref{hprojector1p}) contributes. However, since the coefficients corresponding to the anti-symmetric spin projectors are either pure gauge or vanishing for tetrad-GR, tetrad-QG and tetrad-$f(R)$-gravity, while the symmetric coefficients agree with those of the respective metric theories, we conclude that the tetrad theories encode the exact same physical on-shell DOF as the metric theories. This is of course expected, since a change of field variable should not lead to any new physical DOF. Further, the teleparallel versions of GR, QG and $f(R)$-gravity have the same propagators as the corresponding curvature-based tetrad-theories, so these again encode the same physical DOF as their metric counterparts. 
 
At this point we want to highlight an interesting observation. As we have already discussed, while the total derivative in Eq.~(\ref{TEGRrelation}) can be dropped if one works to linear order in $Q$, this is no longer possible at higher powers of $Q$. In fact, in the teleparallel setting it is the square of the total derivative in $\dot{Q}^2=\mathring{R}^2$ that encodes the additional massive scalar field of $f(R)$-gravity. This can be seen as follows. Taking the square of relation Eq.~(\ref{TEGRrelation}) shows that $\dot{Q}^2$ consists of three types of terms, the squared torsion scalar $\mathcal{T}^2$, the squared derivative term and a mixed term between the two. Since the squared torsion scalar is quartic in the torsion tensor, which itself is linear in the tetrad fluctuation, the squared torsion scalar only contains terms that are at least quartic in the tetrad fluctuation, which do not contribute to the propagator and thus cannot encode any new DOF. Similarly, the mixed term between the total derivative and the torsion scalar is at least cubic in tetrad fluctuations and does not contribute to the propagator as well. Consequently, the massive scalar DOF arising from $\mathring{R}^2=\dot{Q}^2$ must be encoded in the squared derivative term. By a similar argument one can also see that the massive spin-2 field present in QG must be encoded in the square of the terms linear in derivatives of the contorsion tensor in $\dot{Q}$ Eq.~(\ref{Qtensor}), since these are the only terms that can contribute to the propagator after forming the contractions of the form $\dot{Q}^{\mu \nu \alpha \beta}\dot{Q}_{\mu \nu \alpha \beta}$. The total derivative in Eq.~(\ref{TEGRrelation}) thus plays an important role in encoding the new DOF arising in higher-derivative theories like QG and $f(R)$-gravity.
 
Finally, for the general teleparallel action Eq.~(\ref{teleparallelaction}) the propagator coefficients can be found in Appendix~\ref{Appendix C2}. Even after gauge-fixing the propagator is too large to be displayed here. The physical DOF encoded in this propagator are given by
\begin{equation} \label{teleparallelDOF}
    \mathcal{\bar{G}}_B^{teleparallel} =\frac{i}{p^2}\left( \frac{1}{1+2c_1+c_2}\mathcal{P}^{(2,+)} + \frac{1}{-2+2c_1+c_2+3c_3}\mathcal{P}^{(0,+,a)} \right).
\end{equation}
For arbitrary parameter values, this not only encodes the DOF of the graviton, but also those of an additional Kalb-Ramond field~\cite{BeltranJimenez:2019esp}. The DOF of GR are recovered for $c_1=c_2=c_3=0$. However, from the above expression it is clear that also other parameter values lead to the same DOF as in GR. More precisely, any theory with $c_2=-1-2c_1+a$ and $c_3=1-a$ for $a,c_1$ arbitrary would have the same physical DOF as GR. According to~\cite{Casadio:2021zai} there exist parameter configurations for which the matter-coupled general teleparallel theory is one-loop renormalizable, without the need for higher-derivative terms. It would be interesting to check whether the parameter relations leading to the same DOF as in GR are compatible with the one-loop renormalization requirements of~\cite{Casadio:2021zai}.


\subsubsection{Poincare Theories} \label{Kin Poincare Theories}

In a theory in which the tetrad and the spin connection are independent fields, the structure of the quadratic part of the action is more complicated than in the previous cases due to the mixing of the two fields. The quadratic action can be written as
\begin{equation} \label{quadraticECaction}
    S^{(2)}[B_{a \mu}, \omega_{bc \nu}] = \int d^4x \begin{pmatrix} B_{a \mu} \ \  \omega_{bc \nu}  \end{pmatrix} \begin{pmatrix} A^{a \mu d \rho} \ \ \ B^{a \mu ef \sigma} \\ C^{bc \nu d \rho} \ \ \ D^{bc \nu ef \sigma} \end{pmatrix} \begin{pmatrix} B_{d \rho} \\ \omega_{ef \sigma} \end{pmatrix}.
\end{equation}
The kinetic operator is a matrix of matrices, where $A^{a \mu d \rho}$ and $D^{bc \nu ef \sigma}$ denote the pure kinetic terms for the tetrad and the spin connection, respectively, and the off-diagonal terms $B^{a \mu ef \sigma}$ and $C^{bc \nu d \rho}$ encode the mixing of the two fields. The mixed kinetic terms satisfy the relation~\cite{Brandt:2024kvs}
\begin{equation} \label{mixedkineticrelation}
    C^{bc \nu d \rho} = -B^{d \rho bc \nu}.
\end{equation}
Note that before splitting the kinetic operator into the four matrices $A,B,C,D$ we need to add the gauge-fixing action Eq.~(\ref{ECgaugefixing}), s.t. we have 
\begin{equation} \label{quadraticECaction}
   \left( S^{(2)} + S_{GF} \right)[B_{a \mu}, \omega_{bc \nu}] = \int d^4x \begin{pmatrix} B_{a \mu} \ \  \omega_{bc \nu}  \end{pmatrix} \begin{pmatrix} A^{a \mu d \rho} \ \ \ B^{a \mu ef \sigma} \\ C^{bc \nu d \rho} \ \ \ D^{bc \nu ef \sigma} \end{pmatrix} \begin{pmatrix} B_{d \rho} \\ \omega_{ef \sigma} \end{pmatrix},
\end{equation}
where we have denoted the kinetic terms by the same symbols as before for simplicity. The individual kinetic terms can be decomposed w.r.t. the three different operator bases given in Appendix~\ref{Appendix B}. The coefficients of the kinetic terms for EC-theory and the quadratic Poincare gravity models parametrized in Eq.~(\ref{QPGaction}) can be found in Appendix~\ref{Appendix C1}. Note that due to the relation Eq.~(\ref{mixedkineticrelation}) the coefficients of the $B$-terms can be obtained from the coefficients of the $C$-terms by switching the sign. In order to obtain the propagators from the quadratic action it is not sufficient to invert the individual kinetic terms. Instead one has to invert the full kinetic matrix in Eq.~(\ref{quadraticECaction}), which gives~\cite{Brandt:2024kvs}
\begin{equation} \label{mixedkineticinversion}
    \begin{pmatrix} A \ \ \ B \\ C \ \ \ D \end{pmatrix}^{-1} = \begin{pmatrix} X^{-1} \ \ \ \ \ \ \ \ \ \ \ \ \ -X^{-1}BD^{-1} \\ -D^{-1}CX^{-1} \ \ \ D^{-1}+D^{-1}CX^{-1}BD^{-1} \end{pmatrix}.
\end{equation}
Here the Schur complement $X$ is defined as
\begin{equation} \label{Schurcomplement}
    X = A - BD^{-1}C.
\end{equation}
One starts by inverting $D$, i.e. the kinetic term for the spin connection, by making an ansatz with the spin projectors Eqs.~(\ref{wprojector2p}) - (\ref{wprojector2m}) and solving
\begin{equation} \label{spinpropagator}
    D^{-1}_{ab \mu ef \lambda}D^{ef \lambda cd \nu} = \mathbbm{1}_{\omega, ab \mu}^{\ \ \ \ \ \  cd \nu},
\end{equation}
where $\mathbbm{1}_{\omega}$ is defined in Eq.~(\ref{Idomega}). Using the result for $D^{-1}$ one can then compute the Schur complement via Eq.~(\ref{Schurcomplement}). The Schur complement has the same symmetries and index structure as the tetrad kinetic term and can therefore be inverted in the same way, i.e. by making an ansatz with Eqs.~(\ref{hprojector2p}) - (\ref{hprojector1mx}) and solving the analogue of Eq.~(\ref{tetradpropagator}). Finally, using $D^{-1}$ and $X^{-1}$ the mixed propagators on the RHS of Eq.~(\ref{mixedkineticinversion}) can be calculated. The propagators of the theory are then given by
\begin{equation} \label{ECpropagators}
\begin{split}
    \mathcal{G}_{BB, a \mu b \nu} = i X^{-1}_{a \mu b \nu}, \ \ \ \ \ \mathcal{G}_{\omega \omega, a b \mu cd \nu} = i (D^{-1}+D^{-1}CX^{-1}BD^{-1})_{ab \mu cd \nu}, 
    \\ \mathcal{G}_{B\omega, a \mu bc \nu} = -i (X^{-1}BD^{-1}) _{a \mu bc \nu}, \ \ \ \ \ \mathcal{G}_{\omega B, ab \mu c \nu} = -i (D^{-1}CX^{-1})_{ab \mu c \nu}.
\end{split}
\end{equation}
Note that the mixed propagators inherit the property Eq.~(\ref{mixedkineticrelation}) from the mixed kinetic terms, i.e.
\begin{equation} \label{mixedpropagatorrelation}
    \mathcal{G}_{B\omega, a \mu bc \nu} = - \mathcal{G}_{\omega B, bc \nu a \mu}.
\end{equation}
One might ask the question whether it is possible to eliminate the mixed kinetic terms in the quadratic action via a suitable choice of the gauge conditions. In this case, the kinetic matrix would become block-diagonal and the propagators for the tetrad and the spin connection could be obtained by simply inverting $A$ and $D$, while eliminating the mixed propagators, leading to a huge simplification of the Feynman rules. However, up to now no gauge conditions have been found that achieve this. 
 
While it was possible to give the coefficients of the kinetic terms for the general QGP-action Eq.~(\ref{QPGaction}) (see Eqs.~(\ref{QPGtetradkinetic})-(\ref{QPGspinkinetic})), this is no longer possible for the propagator coefficients. The reason is that the calculation of the propagators for general QPG is computationally unfeasible. Instead, we obtain the propagators for all individual QPG-models discussed in \ref{Poincare Gravity Models} and list the corresponding coefficients in Appendix~\ref{Appendix C2}. For the generalized CV-model even the propagator coefficients are too large to be displayed here, so we will restrict ourselves to two special cases. The first one is the version of the CV-model that takes the form of a ghost-free type-II model. The propagator coefficients of the type-II model are given in Eqs.~(\ref{typeIItetradpropagator})-(\ref{typeIIspinpropagator}), from which the coefficients for the compatible CV-model can be obtained by plugging the relations $c_2=0$, $c_4=-\frac{1}{4}c_5$, $d_1=-\frac{1}{2}d_2$ and $d_3=0$ into Eq.~(\ref{QPGinverseparameterrelation}) and setting the parameters in the type-II model coefficients to the resulting values. The second special case corresponds to setting $d_1=-\frac{1}{4}$, $d_2=-\frac{1}{2}$ and $d_3=1$, for which the torsion terms yield the negative torsion scalar Eq.~(\ref{torsionscalar}). This model is interesting because its DOF are very similar to those of QG, which is why we refer to it as the quadratic Cembranos-Valcarcel model (QCV-model). Even after gauge-fixing most of the propagators of Poincare theories are too large to be displayed, so we focus on the extraction of the physical DOF. One exception is the tetrad propagator of EC-theory, which we give for $\alpha=-\frac{1}{4}, \ \beta=\frac{1}{2}, \ \lambda=1$:
\begin{equation} \label{ECtetradreducedpropagator}
\begin{split}
     \mathcal{G}_{BB, a \mu b \nu}^{EC} = -\frac{i}{4p^4}\left(\eta_{\mu \nu } P_{a} P_{b} + \eta_{a\nu } P_{b} P_{\mu } + \eta_{\mu b} P_{a} P_{\nu } + p^2\eta_{a\mu } \eta_{b\nu } +2\eta_{ab} \eta_{\mu \nu } - 2(1 + p^{2}{}) \eta_{a\nu } \eta_{\mu b}  \right).
\end{split}
\end{equation}
The spin connection propagator and the mixed propagator are however already very cumbersome and will not be displayed here. We have checked that our results for the propagators of EC-theory match those of~\cite{Brandt:2024kvs}\footnote{Note that in this work different tensor bases are used for the decomposition of the propagators.}. For the extraction of the physical on-shell DOF from the different propagators, the relevant spin projectors for the tetrad are again given by Eqs.~(\ref{hprojector2p}), (\ref{hprojector0pa}) and (\ref{hprojector1p}), while for the spin connection the relevant operators are Eqs.~(\ref{wprojector2m}), (\ref{wprojector0m}) and (\ref{wprojector1ma}). In the case of the mixed spin projectors there exist no operators with terms that do not depend on uncontracted momenta, meaning that no physical on-shell DOF are contained in the mixed propagators. The relevant part of the tetrad propagator is 
\begin{equation} \label{ECtetradDOF}
    \mathcal{\bar{G}}_{BB}^{EC} =\frac{i}{2p^2}\left( \mathcal{P}^{(2,+)} - \frac{1}{2}\mathcal{P}^{(0,+,a)} \right).
\end{equation}
This clearly matches the physical DOF of GR, thus showing that the graviton is encoded by the tetrad alone. The additional factor of $-\frac{1}{2}$ compared to Eq.~(\ref{GRDOF}) is due to the relative factor of $-2$ between the actions Eqs.~(\ref{GRaction}) and (\ref{ECaction}). For the spin connection, the only gauge-independent DOF are non-propagating, illustrating the fact that the spin connection is not a propagating field itself, but algebraically linked to the tetrad via its EOM. In the remainder of this section we will analyze the physical DOF of the various Poincare gravity models parametrized by the action Eq.~(\ref{QPGaction}). Starting with EC+-theory, the relevant part of the tetrad propagator is 
\begin{equation} \label{EC+tetradDOF}
    \mathcal{\bar{G}}_{BB}^{EC+} =\frac{i}{2p^2}\left( \mathcal{P}^{(2,+)} - \frac{1}{2}\mathcal{P}^{(0,+,a)} \right),
\end{equation}
which coincides with Eq.~(\ref{ECtetradDOF}). For the spin connection propagator we only find non-propagating physical modes. The physical DOF of EC+-theory are thus the same as in standard EC-theory and the spin connection is again non-propagating. Moving on to $f(R,\mathcal{T})$-gravity, the relevant part of the tetrad propagator is
\begin{equation} \label{fRTtetradDOF}
    \mathcal{\bar{G}}_{BB}^{f(R,\mathcal{T})} = \frac{i}{2p^2}\left( \mathcal{P}^{(2,+)} - \frac{1}{2}\mathcal{P}^{(0,+,a)} \right) -\frac{i(1-c_7)}{4c_7}\frac{1}{p^2+\tilde{m}_0^2}\mathcal{P}^{(0,+,a)},
\end{equation}
where $\tilde{m}_0^2=\frac{(1-c_7)}{6c_1 c_7}$. We thus find an additional scalar field of mass $\tilde{m}_0$. If we set $c_7=-1$, for which we again obtain the negative torsion scalar from the torsion terms, and rescale $c_1 \rightarrow \frac{1}{3}c_1$, s.t. the Ricci scalar and the squared Ricci scalar have the same relative factor as in our action for standard $f(R)$-gravity Eq.~(\ref{fRaction}), the massive contribution takes the form
\begin{equation} \label{fRfRTrelation}
    \frac{i}{2(p^2+\tilde{m}_0^2)}\mathcal{P}^{(0,+,a)}
\end{equation}
This is precisely the additional massive scalar field of standard $f(R)$-gravity found in Eq.~(\ref{fRDOF}). Note that the massive contribution becomes non-propagating for $c_7=0$, so the torsion terms are necessary to reproduce the DOF of standard $f(R)$-gravity. This can be seen as a consequence of the fact that $f(R)$-gravity is formulated in terms of the Levi-Civita Ricci scalar, which differs from the general Ricci-scalar used in $f(R,\mathcal{T})$-gravity by torsion terms. Thus, in order to reproduce the same DOF, additional torsion terms are needed. However, since $f(R,\mathcal{T})$-gravity is not part of the ghost-free classification of~\cite{Sezgin:1979zf}, the additional scalar field is expected to be pathological, in contrast to standard $f(R)$-gravity, which encodes a healthy scalar field. The spin connection propagator again only contains non-propagating physical modes. Next, for the VdH-model the relevant part of the tetrad propagator is
\begin{equation} \label{VdHtetradDOF}
    \mathcal{\bar{G}}_{BB}^{VdH} = -\frac{i}{2p^2}\left( \mathcal{P}^{(2,+)} - \frac{1}{2}\mathcal{P}^{(0,+,a)} \right) + \frac{i}{8c_4p^4}\left( \mathcal{P}^{(2,+)} + \mathcal{P}^{(0,+,a)} \right) + \frac{i}{4}\frac{1}{p^2+m_4^2}\mathcal{P}^{(1,+)},
\end{equation}
where $m_4^2=-\frac{1}{2c_4}$. In addition to the usual DOF we also find a massless spin-2 field, a massless scalar field, and a spin-1 field of mass $m_4$. Note that the new massless fields come with a non-standard propagator falling off as $\frac{1}{p^4}$. The appearance of additional massless fields is expected from the discussion of~\cite{Sezgin:1979zf}, where it was pointed out that the absence of the Einstein-Hilbert term in the action can lead to additional gauge symmetries and thus an extended massless sector. As already mentioned, the VdH action is very similar to the action of the "gravitons-rotons"-model discussed in~\cite{Hehl:2023khc}, in which two types of massless gauge bosons are identified, the well-known graviton, as well as the "roton". As one can see from Eq.~(\ref{VdHtetradDOF}), the terms going with $\frac{1}{p^2}$ encode the DOF of the graviton (apart from the additional massless spin-1 DOF). It is then natural to assume that the terms going with $\frac{1}{p^4}$ encode the DOF of the new rotons. The roton field thus has a propagator with stronger momentum suppression than that of a standard field, which could be beneficial for the renormalization properties of the theory. Also, since all quadratic Poincare gravity models only contain at most two derivatives due to the spin connection being an independent field, no issues related to Ostrogradsky instabilities~\cite{Ostrogradsky:1850fid,Woodard:2015zca} arise. For the spin connection propagator the relevant part is
\begin{equation} \label{VdHspinDOF}
    \mathcal{\bar{G}}_{\omega\omega}^{VdH} = \frac{i}{4c_4}\left(\frac{1}{p^2+\tilde{m}_4^2}\mathcal{P}^{(2,-)} + \frac{1}{p^2+\bar{m}_{4}^2} \mathcal{P}^{(0,-)} \right),
\end{equation}
where $\tilde{m}_4^2=-\frac{1}{4c_4}=\frac{1}{2}m_4^2$ and $\bar{m}_{4}^2=-\frac{1}{c_4}=2m_4^2$. The spin connection thus encodes an additional spin-2 field of mass $\tilde{m}_4$ and an additional scalar field of mass $\bar{m}_4$. The masses of all new massive DOF are related via $m_4^2=2 \tilde{m}_4^2=\frac{1}{2}\bar{m}_4^2$. Due to the absence of the Einstein-Hilbert term, the analysis of~\cite{Sezgin:1979zf} is not applicable to the VdH-model, so it is not clear whether these new DOF are pathological or not. Finally, for the version of the CV-model that we called the QCV-model above, the relevant part of the tetrad propagator is
\begin{equation} \label{CVQGtetradDOF}
    \mathcal{\bar{G}}_{BB}^{QCV} = \frac{i}{2p^2}\left( \mathcal{P}^{(2,+)} - \frac{1}{2}\mathcal{P}^{(0,+,a)} \right) -\frac{i}{p^2+m_1^2}\mathcal{P}^{(2,+)} + \frac{i}{2(p^2+m_3^2)}\mathcal{P}^{(0,+)},
\end{equation}
where $m_1^2=\frac{1}{c_2+c_3+4c_4+2c_5}$ and $m_3^2=-\frac{1}{2c_2+2c_3+2c_4+c_5}$. We find a massive scalar field and a massive spin-2 field. The DOF encoded in the tetrad propagator of this model are thus the same as the ones encoded in the propagator of QG. The relevant part of the spin connection propagator is
\begin{equation} \label{CVQGspinDOF}
    \mathcal{\bar{G}}_{\omega\omega}^{QCV} = \frac{i}{p^2+m_5^2}\mathcal{P}^{(2,-)} + \frac{i}{p^2+m_6^2}\mathcal{P}^{(0,-)},
\end{equation}
where $m_5^2=-\frac{2}{4c_4+c_5}$ and $m_6^2=\frac{2}{2c_4-c_5}$. Here we have an additional massive scalar field and an additional massive spin-2 field. So while the DOF encoded in the tetrad propagator agree with those of QG, the spin connection propagator contains two additional massive fields. If we want to match the DOF of QG, we need to choose the parameters in such a way that $m_{5}^2 \rightarrow \infty, \ m_{6}^2 \rightarrow \infty$, while $m_{1}$ and $m_3$ remain finite. This can only be achieved by setting $c_4=c_5=0$. The spin connection propagator then does not contain any physical DOF anymore, while the tetrad propagator still encodes a massive scalar field and a massive spin-2 field, thus precisely reproducing the DOF of QG. However, in contrast to QG the masses of the two additional fields are not independent, but given by $m_1^2=\frac{1}{c_2+c_3}$ and $m_3^2=-\frac{1}{2(c_2+c_3)}$, such that $m_3^2=-\frac{1}{2}m_1^2$. The masses of the new DOF thus only depend on the value of $c_2+c_3$. Since this version of the CV-model is still not compatible with the ghost-free classification, at least one of the new DOF must be a ghost or a tachyon. This is again very similar to the situation in QG, for which the additional spin-2 field is also a ghost. Here the sign difference between $m_1^2$ and $m_3^2=-\frac{1}{2}m_1^2$ indicates that depending on the sign of $c_2+c_3$ either the scalar or the spin-2 field is tachyonic. 
 
In the remainder of this section we reproduce the results for the new DOF of the tachyon- and ghost-free models found in~\cite{Sezgin:1979zf}. In this regard, it is important to note that in~\cite{Sezgin:1979zf} all DOF are given, while here we are only interested in the physical on-shell DOF. Apart from this, we find full agreement between the DOF obtained below and the results of~\cite{Sezgin:1979zf} for all ghost-free models parametrized by the action Eq.~(\ref{QPGaction2}). For the Neville-model, the relevant part of the tetrad propagator is the same as for EC-theory, i.e. Eq.~(\ref{ECtetradDOF}), so there are no massive DOF arising from the tetrad. The fact that the additional curvature terms in the Neville-action Eq.~(\ref{Nevilleaction}) do not encode any new DOF in the tetrad propagator is one of the peculiarities of this model~\cite{Neville:1978bk}. The relevant part of the spin connection propagator is
\begin{equation} \label{NevillespinDOF}
\begin{split}
        \mathcal{\bar{G}}_{\omega\omega}^{Neville} = \frac{i}{2\tilde{c}_5}\frac{1}{p^2+m_7^2}\mathcal{P}^{(0,-)}
\end{split}
\end{equation}
where $m_7^2=\frac{1}{\tilde{c}_5}$. We thus find that this model contains an additional scalar field of mass $m_7$. For the models of type I, the relevant part of the tetrad propagator is
\begin{equation} \label{typeItetradDOF}
    \mathcal{\bar{G}}_{BB}^{I} = \frac{i}{2p^2}\left( \mathcal{P}^{(2,+)} - \frac{1}{2}\mathcal{P}^{(0,+,a)} \right),
\end{equation}
which coincides with Eq.~(\ref{ECtetradDOF}) and therefore again contains no additional massive DOF. The relevant part of the spin connection propagator is
\begin{equation} \label{typeIspinDOF}
    \mathcal{\bar{G}}_{\omega\omega}^{I} = \frac{i}{2\tilde{c}_4}\frac{1}{p^2+m_9^2} \mathcal{P}^{(2,-)} + \frac{i}{2(\tilde{c}_3+\tilde{c}_4)}\frac{1}{p^2+m_8^2}\mathcal{P}^{(1,-,a)},
\end{equation}
where $m_8^2=\frac{3\tilde{d}_1 \tilde{d}_3}{2(\tilde{c}_3+\tilde{c}_4)(\tilde{d}_1+\tilde{d}_3)}$ and $m_9^2=\frac{\tilde{d}_1}{2\tilde{c}_4}$. There are now two new DOF, a spin-1 field of mass $m_8$ and a spin-2 field of mass $m_9$. For the models of type II, the relevant part of the tetrad propagator is
\begin{equation} \label{typeIItetradDOF}
    \mathcal{\bar{G}}_{BB}^{II} = \frac{i}{2p^2}\left( \mathcal{P}^{(2,+)} - \frac{1}{2}\mathcal{P}^{(0,+,a)} \right) + \frac{i(1+2\tilde{d}_2)^2}{6\tilde{d}_2(\tilde{d}_2-1)}\frac{1}{p^2+m_{10}^2}\mathcal{P}^{(1,+)},
\end{equation}
where $m_{10}^2=\frac{3\tilde{d}_2}{2(\tilde{d}_2-1)(\tilde{c}_2-2\tilde{c}_6)}$. We find an additional spin-1 field of mass $m_{10}$. For the special case of the generalized CV-model that is compatible with the ghost-free classification, the relevant part of the tetrad propagator takes the exact same form, so this model also contains an additional massive spin-1 field. The relevant part of the spin connection propagator is
\begin{equation} \label{typeIIspinDOF}
  \mathcal{\bar{G}}_{\omega\omega}^{CV} = \frac{i}{2\tilde{c}_5}\frac{1}{p^2+m_{11}^2}\mathcal{P}^{(0,-)},
\end{equation}
where $m_{11}^2=\frac{\tilde{d}_2}{\tilde{c}_5}$. We thus find an additional massive scalar field. For the generalized CV-model we again get the same result. Note that in the case $\tilde{d}_2=1$ this new scalar contribution coincides with the one found in Eq.~(\ref{NevillespinDOF}). Finally, for the models of type III, the relevant part of the tetrad propagator is
\begin{equation} \label{typeIIItetradDOF}
    \mathcal{\bar{G}}_{BB}^{III} = \frac{i}{2p^2}\left( \mathcal{P}^{(2,+)} - \frac{1}{2}\mathcal{P}^{(0,+,a)} \right) - \frac{i\tilde{d}_3}{4(1-\tilde{d}_3)}\frac{1}{p^2+m_{12}^2}\mathcal{P}^{(1,+)},
\end{equation}
where $m_{12}^2=\frac{\tilde{d}_3}{3\tilde{c}_2(1-\tilde{d}_3)}$. We therefore have an additional spin-1 field of mass $m_{12}$. The relevant part of the spin connection propagator is the same as in the type II model, i.e. Eq.~(\ref{typeIIspinDOF}). 


\section{Interaction Vertices and Tree-Level Graviton Scattering} \label{Interaction Vertices and Tree-Level Graviton Scattering}

In addition to the propagators obtained in the previous section, one also needs the gravitational interaction vertices for amplitude calculations. Gravitational vertices are notoriously complicated. The cubic graviton vertex of GR already consists of around 500 terms after symmetrization in the three index pairs, as well as the three graviton fields. For this reason we will not provide the gravitational vertices here, but rather in the supplementary Mathematica notebooks, where they can readily be used for computations. In the following we will discuss which types of vertices arise in different gravitational theories and how they are influenced by higher-curvature terms and higher-torsion terms. The vertices are then used to compute the tree-level four-graviton amplitude. For many of the theories investigated in this work it is known that they reproduce the scattering amplitudes of GR at tree-level, so the four-graviton amplitude is an important consistency check.


\subsection{Gravitational Vertices} \label{Gravitational Vertices}

The inverse metric and the metric determinant are an infinite series in the metric fluctuation, so any gravitational theory formulated in terms of the metric will contain infinitely many gravitational interaction vertices of increasing order. However, for the computation of scattering amplitudes at one loop-order it is sufficient to know the interaction vertices of a theory that are at most quartic in the fields~\cite{Bjerrum-Bohr:2004qcf}. The vertices that are relevant to us are therefore $\mathcal{V}_{hhh}$ and $\mathcal{V}_{hhhh}$. Since the lowest-order part of the Riemann tensor is linear in the metric fluctuation, terms of order $n$ in the curvature can only contribute to vertices containing $n$ or more gravitons. Consequently, the quadratic and cubic curvature terms in QG and $f(R)$-gravity contribute to both graviton vertices, while the $R^4$-term of $f(R)$-gravity only contributes to the four-graviton vertex. The situation is very similar in theories formulated in terms of the tetrad. The inverse tetrad and the tetrad determinant are again given by an infinite series in the tetrad fluctuation, leading to an infinite number of vertices. For one-loop computations we can restrict to $\mathcal{V}_{BBB}$ and $\mathcal{V}_{BBBB}$. Both the Riemann tensor and the torsion tensor are at least linear in the tetrad fluctuation, so a term of order $n$ in curvature or torsion can only contribute to vertices containing at least $n$ tetrad fluctuations. In the case of $f(\mathcal{T})$-gravity this means that there is no modification of the cubic tetrad vertex w.r.t. TEGR, while the quartic tetrad vertex does get modified by the $\mathcal{T}^2$-term.
 
The situation is different in theories with both curvature and torsion. As can be seen from Eq.~(\ref{mixedcurvature}), the Riemann tensor consists of terms quadratic in the spin connection and terms linear in derivatives of the spin connection. When contracting indices via the inverse tetrad and multiplying with the tetrad determinant, one effectively multiplies these terms with arbitrarily high powers of the tetrad fluctuation. As a result, the vertices induced by the Ricci scalar in EC-theory contain either one or two copies of the spin connection, while the remaining fields are tetrad fluctuations. The gravitational vertices found in EC-theory therefore are $\mathcal{V}_{BB\omega}$, $\mathcal{V}_{B\omega\omega}$, $\mathcal{V}_{BBB\omega}$ and $\mathcal{V}_{BB\omega\omega}$. On the other hand, the torsion Eq.~(\ref{mixedtorsion}) contains terms that are linear in the derivative of the tetrad fluctuation and mixed terms containing the spin connection and tetrad each to first order. Consequently, squared torsion terms give rise to terms that only contain the tetrad fluctuation, terms that contain two copies of the spin connection, as well as mixed terms containing either one or two copies of the spin connection. The inverse tetrad and the tetrad determinant then again fill up the remaining slots with tetrad fluctuations, s.t. the vertices of EC+-theory are $\mathcal{V}_{BBB}$, $\mathcal{V}_{BB\omega}$, $\mathcal{V}_{B\omega \omega}$, $\mathcal{V}_{BBBB}$, $\mathcal{V}_{BBB\omega}$ and $\mathcal{V}_{BB\omega \omega}$. One can see that torsion terms lead to the presence of pure tetrad vertices in the theory. However, neither the Ricci-scalar nor the squared torsion terms can produce vertices with more than two spin connections. Such vertices arise either from quadratic curvature terms or quartic torsion terms, which is why almost all the Poincare gravity models given in section \ref{Poincare Gravity Models} contain cubic and quartic vertices for all tetrad and spin connection combinations. The only exceptions are EC+-theory, which has the vertices listed above, and the Neville-model, which has no $\mathcal{V}_{BBB}$ vertex and no $\mathcal{V}_{BBBB}$ vertex due to the absence of torsion terms.


\subsection{Four-Graviton Amplitude at Tree-Level} \label{Four-Graviton Amplitude at Tree-Level}

\begin{figure}[ht]
  \centering
  \begin{tikzpicture}
  \begin{feynman}
    \vertex (a) at (0,0);       
    \vertex (b) at (1.5,0);       
    \vertex (i1) at (-1,1.2) {\(h_1\)};  
    \vertex (i2) at (-1,-1.2) {\(h_2\)}; 
    \vertex (f1) at (2.5,1.2) {\(h_3\)};   
    \vertex (f2) at (2.5,-1.2) {\(h_4\)};  
    \diagram*{
      (i1) -- [graviton] (a),
      (i2) -- [graviton] (a),
      (a)  -- [graviton] (b),
      (b)  -- [graviton] (f1),
      (b)  -- [graviton] (f2),
    };
  \end{feynman}
  \draw[->] (0.2, 0.3) -- (1.3, 0.3) node[midway, above] {\(-p_1-p_2\)};
  \end{tikzpicture}
  \begin{tikzpicture}
  \begin{feynman}
    \vertex (a) at (0,0);       
    \vertex (b) at (0,-1.5);       
    \vertex (i1) at (-1.2,1) {\(h_1\)};  
    \vertex (f1) at (1.2,1) {\(h_3\)}; 
    \vertex (i2) at (-1.2,-2.5) {\(h_2\)};   
    \vertex (f2) at (1.2,-2.5) {\(h_4\)};  
    \diagram*{
      (i1) -- [graviton] (a),
      (i2) -- [graviton] (b),
      (a)  -- [graviton] (b),
      (a)  -- [graviton] (f1),
      (b)  -- [graviton] (f2),
    };
  \end{feynman}
  \draw[->] (0.3, -0.2) -- (0.3, -1.3) node[midway, right] {\(-p_1-p_3\)};
\end{tikzpicture}
\begin{tikzpicture}
  \begin{feynman}
    \vertex (a) at (0,0);       
    \vertex (b) at (0,-1.5);       
    \vertex (i1) at (-1.2,1) {\(h_1\)};  
    \vertex (f1) at (1.2,-2.5) {\(h_4\)}; 
    \vertex (i2) at (-1.2,-2.5) {\(h_2\)};   
    \vertex (f2) at (1.2,1) {\(h_3\)};  
    \diagram*{
      (i1) -- [graviton] (a),
      (i2) -- [graviton] (b),
      (a)  -- [graviton] (b),
      (a)  -- [graviton] (f1),
      (b)  -- [graviton] (f2),
    };
  \end{feynman}
  \draw[->] (-0.3, -0.2) -- (-0.3, -1.3) node[midway, left] {\(-p_1-p_4\)};
\end{tikzpicture}
\begin{tikzpicture}
  \begin{feynman}
    \vertex (a) at (0,0);              
    \vertex (i1) at (-1.2,1.2) {\(h_1\)};  
    \vertex (i2) at (-1.2,-1.2) {\(h_2\)}; 
    \vertex (f1) at (1.2,1.2) {\(h_3\)};   
    \vertex (f2) at (1.2,-1.2) {\(h_4\)};  
    \diagram*{
      (i1) -- [graviton] (a),
      (i2) -- [graviton] (a),
      (a)  -- [graviton] (f1),
      (a)  -- [graviton] (f2),
    };
  \end{feynman}
\end{tikzpicture}
\caption{Feynman diagrams contributing to the four-graviton amplitude at tree-level.}
\label{treelevelfourgravitondiagrams}
\end{figure}
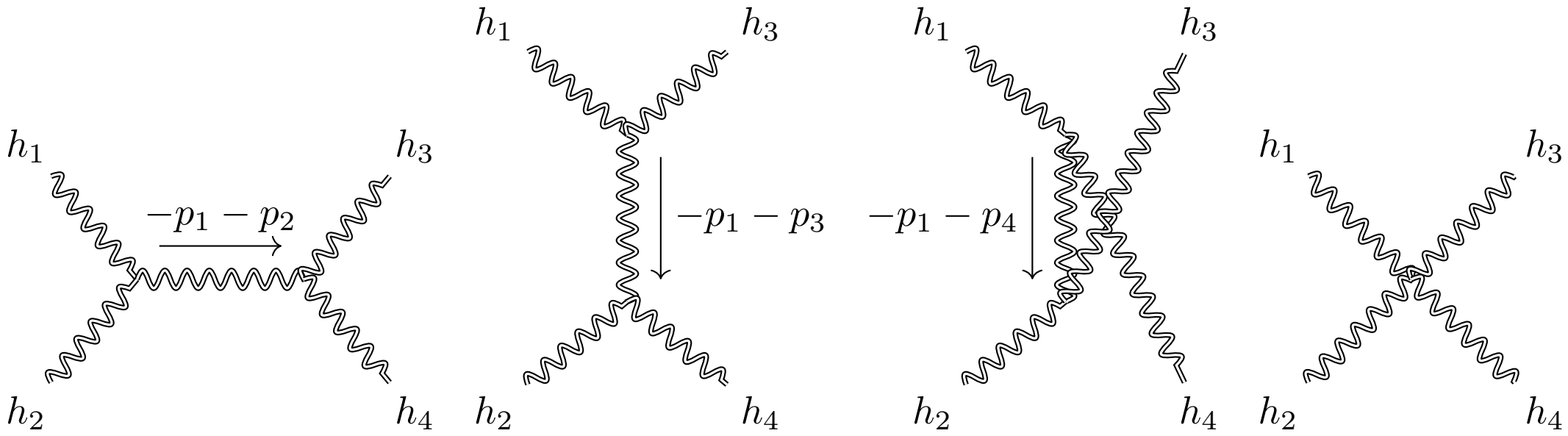

The computation of scattering amplitudes with external graviton states is typically very cumbersome due to the large number of terms in the gravitational vertices, see e.g.~\cite{Norridge:1996kks,Donoghue:1999qh} for one-loop computations. The tree-level four-graviton amplitude can however easily be calculated both in pure curvature or in pure torsion theories with the help of Mathematica~\cite{Mathematica}. For these theories there are four Feynman diagrams contributing to this amplitude, corresponding to $s$-,$t$- and $u$-channels, as well as a contact interaction. The corresponding diagrams are given in Fig.~\ref{treelevelfourgravitondiagrams}. We will denote the initial momenta by $p_1$ and $p_2$ , while the final momenta are $p_3$ and $p_4$. Our convention is that all momenta are out-going, s.t. momentum conservation takes the form $p_1+p_2+p_3+p_4=0$. 
\\
\\
While the explicit expressions for the individual amplitudes are quite complicated, the results simplify significantly when formulated in terms of the Mandelstam variables
\begin{equation} \label{Mandelstamvariables}
    s=-(p_1+p_2)^2, \ \ \ t=-(p_1+p_3)^2, \ \ \ u=-(p_1+p_4)^2.
\end{equation}
We work in the center-of-mass frame, parameterizing the momenta as
\begin{equation} \label{CMFmomenta}
p_1= \begin{pmatrix} p \\ 0 \\ 0 \\ p \end{pmatrix}, \ \ p_2= \begin{pmatrix} p \\ 0 \\ 0 \\ -p \end{pmatrix}, \ \ p_3= \begin{pmatrix} -p \\ -p \sin \theta \\ 0 \\ -p \cos \theta \end{pmatrix}, \ \ p_4= \begin{pmatrix} -p \\ p \sin \theta \\ 0 \\ p \cos \theta \end{pmatrix},
\end{equation}
where $p$ is the momentum in the center-of-mass frame and $\theta$ is the scattering angle between the initial and the final particles. For the massless external gravitons we have $p_i^2=0$. It is very convenient to compute the amplitude for individual helicity configurations of the gravitons. Starting from the polarization vectors~\cite{Basile:2024oms}
\begin{equation} \label{polarizationvectors12}
    \epsilon_1^+ = \begin{pmatrix} 0 \\ \frac{1}{\sqrt{2}} \\ \frac{i}{\sqrt{2}} \\ 0  \end{pmatrix}, \ \ \epsilon_1^- = \begin{pmatrix} 0 \\ \frac{1}{\sqrt{2}} \\ \frac{-i}{\sqrt{2}} \\ 0  \end{pmatrix}, \ \ \epsilon_2^+ = \begin{pmatrix} 0 \\ \frac{-1}{\sqrt{2}} \\ \frac{i}{\sqrt{2}} \\ 0  \end{pmatrix}, \ \ \epsilon_2^- = \begin{pmatrix} 0 \\ \frac{-1}{\sqrt{2}} \\ \frac{-i}{\sqrt{2}} \\ 0  \end{pmatrix},
\end{equation}
\begin{equation} \label{polarizationvectors34}
    \epsilon_3^+ = \begin{pmatrix} 0 \\ \frac{\cos \theta}{\sqrt{2}} \\ \frac{i}{\sqrt{2}} \\ \frac{-\sin \theta}{\sqrt{2}}  \end{pmatrix}, \ \ \epsilon_3^- = \begin{pmatrix} 0 \\ \frac{\cos \theta}{\sqrt{2}} \\ \frac{-i}{\sqrt{2}} \\ \frac{-\sin \theta}{\sqrt{2}}  \end{pmatrix}, \ \ \epsilon_4^+ = \begin{pmatrix} 0 \\ \frac{-\cos \theta}{\sqrt{2}} \\ \frac{i}{\sqrt{2}} \\ \frac{\sin \theta}{\sqrt{2}}  \end{pmatrix}, \ \ \epsilon_4^- = \begin{pmatrix} 0 \\ \frac{-\cos \theta}{\sqrt{2}} \\ \frac{-i}{\sqrt{2}} \\ \frac{\sin \theta}{\sqrt{2}}  \end{pmatrix},
\end{equation}
we can construct the following polarization tensors for the graviton:
\begin{equation} \label{polarizationtensors12}
    \epsilon_{1,\mu \nu}^+=\epsilon_{1, \mu}^+\otimes \epsilon_{1, \nu}^+, \ \ \epsilon_{1,\mu \nu}^-=\epsilon_{1, \mu}^-\otimes \epsilon_{1, \nu}^-, \ \ \epsilon_{2,\mu \nu}^+=\epsilon_{2, \mu}^+\otimes \epsilon_{2, \nu}^+, \ \ \epsilon_{2,\mu \nu}^-=\epsilon_{2, \mu}^-\otimes \epsilon_{2, \nu}^-,
\end{equation}
\begin{equation} \label{polarizationtensors34}
    \epsilon_{3,\mu \nu}^+=\epsilon_{3, \mu}^+\otimes \epsilon_{3, \nu}^+, \ \ \epsilon_{3,\mu \nu}^-=\epsilon_{3, \mu}^-\otimes \epsilon_{3, \nu}^-, \ \ \epsilon_{4,\mu \nu}^+=\epsilon_{4, \mu}^+\otimes \epsilon_{4, \nu}^+, \ \ \epsilon_{4,\mu \nu}^-=\epsilon_{4, \mu}^-\otimes \epsilon_{4, \nu}^-.
\end{equation}
These polarization tensors are traceless, divergence-free and symmetric by construction. It is important to note that while the metric fluctuation is itself symmetric, the same is not true for the tetrad fluctuation. Thus, contracting the amputated amplitudes with the polarization tensors from above eliminates the anti-symmetric part of the external tetrads. In a pure tetrad theory this is however exactly what we want, since the anti-symmetric components of the tetrad are exclusively off-shell. This can be seen in the following way. The metric fluctuation, being a symmetric rank-2 tensor, contains ten independent components. Four of these are eliminated off-shell via the gauge-fixing procedure, while another four are eliminated on-shell~\cite{Basile:2024oms}, leaving the two helicities of a massless spin-2 field. In the case of the tetrad, the non-symmetric rank-2 tensor has 16 independent components. In order to arrive at the correct DOF for the graviton, one thus has to eliminate the six additional components corresponding to the anti-symmetric part of the tetrad. While these are already eliminated off-shell via the gauge-fixing condition Eq.~(\ref{tetradLorentzcondition}), when calculating the amplitudes, the vanishing of the anti-symmetric part of the tetrad fluctuation needs to be enforced explicitly, similar to other conditions like the tracelessness and the transversality of the graviton. This is precisely achieved by the polarization tensors given above. Using the relations
\begin{equation} \label{Mandelstamrelations}
    \cos \theta = 1+\frac{2t}{s}, \ \ \ \ \ p=\frac{\sqrt{s}}{2},
\end{equation}
which can be obtained by plugging the center-of-mass momenta Eq.~(\ref{CMFmomenta}) into the definitions of the Mandelstam variables Eq.~(\ref{Mandelstamvariables}), one can then express all amplitudes purely in terms of $s$ and $t$. There are only three independent helicity amplitudes, which can be chosen to be e.g.
\begin{equation}
    \mathcal{A}(+,+,+,+), \ \ \mathcal{A}(+,+,+,-), \ \ \mathcal{A}(+,+,-,-),
\end{equation}
while all other amplitudes can be obtained either by exchanging momentum labels or via complex conjugation. Summing over the individual channels, for GR we find the following helicity amplitudes\footnote{Alternatively, we have $\mathcal{A}(+,+,-,-)=\frac{s^3}{tu}$}:
\begin{equation} \label{ppppandpppmamplitude}
    \mathcal{A}(+,+,+,+)=\mathcal{A}(+,+,+,-)=0,
\end{equation}
\begin{equation} \label{ppmmamplitude}
    \mathcal{A}(+,+,-,-)=-\frac{s^3}{t(s+t)},
\end{equation}
which precisely agree with the well-known result (see e.g.~\cite{Dunbar:1994bn}) up to a sign related to our choice of metric convention. The fact that the amplitudes for helicity configurations where either all external states or all but one have the same helicity is actually a consequence of supersymmetry~\cite{Dunbar:1994bn}. Since tree-level amplitudes with only external gravitons in GR agree with their supergravity counterparts, they inherit the constraints that supersymmetry imposes on those amplitudes. We have checked that the propagators and gravitational vertices provided in this work reproduce these tree-level amplitudes for GR, QG, $f(R)$-gravity, tetrad-GR, tetrad-QG, tetrad-$f(R)$-gravity, TEGR, TEQG and teleparallel-$f(R)$-gravity. While the contributions from the individual channels generally differ from those of GR, they all yield the same physical amplitudes after being summed. For TEGR even the intermediate amplitudes are the same as in tetrad-GR, again underlining the fact that the perturbative actions of the two theories precisely coincide. On the other hand, for general teleparallel gravity and $f(\mathcal{T})$-gravity the tree-level $2\to2$ graviton amplitudes differ from those of GR. We have also checked whether there are other parameter choices for the teleparallel action Eq.~(\ref{teleparallelaction}) that lead to the same tree-level graviton amplitudes as GR. It turns out that TEGR is in fact the unique teleparallel theory that leads to the same tree-level amplitudes as GR, even though there are multiple parameter choices for which the theory encodes precisely the same DOF as GR, see the comment under Eq.~(\ref{teleparallelDOF}).
 
Regarding theories with both curvature and torsion, in section \ref{Poincare Gravity Models} we have seen that EC-theory is on-shell equivalent to GR in vacuum, so the theory should give the same physical predictions and thus the same scattering amplitudes in this setting. If the spin connection is eliminated via its EOM Eq.~(\ref{LeviCivitaspinconnection}), the action of EC-theory reduces to the action of tetrad-GR, for which the four-graviton amplitudes are indeed given by Eqs.~(\ref{ppppandpppmamplitude}) and (\ref{ppmmamplitude}). On the other hand, it should also be possible to reproduce these amplitudes without eliminating the spin connection on the level of the action. In this case, even though the DOF of the graviton are encoded in the tetrad alone, due to the mixing of the tetrad and the spin connection the external graviton needs to be constructed out of both fields, making it necessary to consider Feynman diagrams with both external tetrads and external spin connections. In fact, we have checked that the diagrams involving only external tetrad legs are insufficient to reproduce the GR-result. The existence of the mixed $\omega-B$ propagator leads to an extremely large number of diagrams contributing already at tree-level. More precisely, if one considers diagrams with both external tetrad legs and external spin connection legs, there are 118 diagrams contributing to the tree-level four-graviton amplitude\footnote{To be precise, there are 36 $s$-channel diagrams, 36 $t$-channel diagrams, 36 $u$-channel diagrams and ten contact interaction diagrams. For obvious reasons, we will not display them here. The contributions of the individual diagrams to the tree-level amplitude can however be found in the supplementary Mathematica notebook.}. Calculating these diagrams is cumbersome, but straightforward. In order to arrive at the four-graviton amplitude, all spin connection legs need to be converted into tetrad legs. However, since the external propagators are amputated by the LSZ-reduction procedure, one cannot simply use the mixed propagator for the conversion. Instead, the linearized version of the EOM Eq.~(\ref{LeviCivitaspinconnection}) relating the spin connection to the tetrad can be used to replace any external spin connection by a tetrad fluctuation. The latter can then be substituted with an appropriate polarization tensor, allowing us to obtain the four-graviton helicity amplitudes. We find that the 118 diagrams indeed reproduce the helicity amplitudes Eqs.~(\ref{ppppandpppmamplitude}) and (\ref{ppmmamplitude}) of GR, up to an additional factor of $-2$ stemming from the same relative factor between the actions Eqs.~(\ref{GRaction}) and (\ref{ECaction}). This result provides a strong consistency check for our methods. 
  
In the case of more general Poincare gravity models, the additional vertices encoded in these theories lead to an even larger number of Feynman diagrams contributing to the tree-level four-graviton amplitude. At this point the computation of amplitudes with external gravitons becomes completely unfeasible. Also, apart from EC-theory, none of the Poincare gravity models discussed in section \ref{Poincare Gravity Models} are equivalent to GR, so the results for the four-graviton amplitudes would not be very insightful. The situation is much better when calculating amplitudes with external matter states, which is the main application for the Feynman rules derived here.


\section{Matter Coupling} \label{Matter Coupling}

Up to now we only considered gravitational theories in the absence of matter. However, the most interesting application of the EFT-formalism of gravity is the computation of amplitudes for processes like matter propagating in a gravitational field or graviton-mediated matter-matter interactions. Also, in Poincare gravity models the coupling of gravity to the spin density of matter is the main feature differentiating these theories from GR and other curvature theories. Therefore, in this section we treat the coupling of matter to the gravitational field. We start by discussing the coupling prescriptions used in the different theories described in section \ref{Gauge Theories of Gravity}. Then we present the gravitationally coupled matter actions for massive scalar fields, massless vector fields and massive fermions. A complete list of the Feynman rules needed for one-loop computations following from these actions can be found in Appendix~\ref{Appendix D2}. Finally, we also discuss the appearance of non-minimal coupling terms at the loop level.


\subsection{Gravitational Coupling Prescriptions and Matter Actions} \label{Gravitational Coupling Prescriptions and Matter Actions}

In most gravitational theories matter is coupled to gravity via the minimal coupling prescription. For a metric theory, this prescription consists of the replacements
\begin{equation} \label{minimalcouplingmetric}
   \eta_{\mu \nu} \rightarrow g_{\mu \nu}, \ \ \ 1 \equiv \sqrt{-\det(\eta)} \rightarrow \sqrt{-g}, \ \ \ \partial_{\mu} \rightarrow \mathring{\nabla}_{\mu}.
\end{equation}
Eq.~(\ref{minimalcouplingmetric}) is used for GR, QG, $f(R)$-gravity and other curvature-based theories. In a theory formulated in terms of the tetrad the minimal coupling prescription takes the form
\begin{equation} \label{minimalcouplingtetrad}
   \delta^{a}_{\phantom{a} \mu} \rightarrow e^{a}_{\phantom{a} \mu}, \ \ \ 1 \equiv \det(\delta) \rightarrow e, \ \ \ \partial_{\mu} \rightarrow \mathring{\nabla}_{\mu}.
\end{equation}
This is not only used in the tetrad-formulations of the curvature theories mentioned above, but also for all theories formulated in the teleparallel setting, since these still make use the Levi-Civita connection for matter coupling, even though the connection used in the gravitational sector is the Weitzenböck connection. In the case of Poincare gravity, the situation is a bit different. While the flat tetrad is still replaced by the gravitational one as in Eq.~(\ref{minimalcouplingtetrad}), one uses the tangent space covariant derivative Eq.~(\ref{tcovD}) corresponding to the unspecified spin connection $\omega^{ab}_{\ \ \mu}$ instead of the spacetime covariant derivative. This derivative only acts on tangent space indices, meaning that a spacetime vector like the photon field is actually treated as a scalar in Poincare gravity and only fermions couple to the spin connection. 
 
We will now apply the above coupling prescriptions to the most common matter fields. Starting with a real massive scalar field, the action in flat space is
\begin{equation} \label{flatscalaraction}
    S_0^{\phi} = -\frac{1}{2}\int d^4x \left[\eta^{\mu \nu} \partial_{\mu}\phi \partial_{\nu}\phi + m^2\phi^2 \right].
\end{equation}
Here we have omitted potential self-interactions of the scalar field, since we are only interested in the interactions with gravity. Applying the prescription Eq.~(\ref{minimalcouplingmetric}) to this action gives
\begin{equation} \label{scalaraction}
    S^{\phi} = -\frac{1}{2}\int d^4x \sqrt{-g} \left[g^{\mu \nu} \partial_{\mu}\phi \partial_{\nu}\phi + m^2\phi^2 \right].
\end{equation}
This expression is also valid in the tetrad formulation, taking into account Eqs.~(\ref{sinvmetric}) and (\ref{detrelation}). Next, the flat space action for a massless vector field, to which we refer to as the photon field from now on, is
\begin{equation} \label{flatphotonaction}
    S_0^{A} = -\frac{1}{4}\int d^4x \eta^{\mu \alpha} \eta^{\nu \beta} F_{\mu \nu}F_{\alpha \beta},
\end{equation}
with the field strength given by 
\begin{equation} \label{fieldstrength}
    F_{\mu \nu}=\partial_{\mu}A_{\nu}-\partial_{\nu}A_{\mu}.
\end{equation}
When replacing the partial derivatives in the field strength with covariant derivatives, we get
\begin{equation} \label{modifiedfieldstrenth}
\begin{split}
    \nabla_{\mu}A_{\nu} - \nabla_{\nu}A_{\mu} &= \partial_{\mu}A_{\nu}-\partial_{\nu}A_{\mu} -\Gamma^{\alpha}_{\phantom{\alpha} \nu \mu}A_{\alpha}+\Gamma^{\alpha}_{\phantom{\alpha} \mu \nu}A_{\alpha} 
    \\ &= F_{\mu \nu} - A_{\alpha}T^{\alpha}_{\phantom{\alpha} \mu \nu},
\end{split}
\end{equation}
so that
\begin{equation} 
    S^{A} = -\frac{1}{4}\int d^4x \sqrt{-g}g^{\mu \alpha}g^{\nu \beta} \left(F_{\mu \nu} - A_{\gamma}T^{\gamma}_{\phantom{\gamma} \mu \nu}\right)\left(F_{\alpha \beta} - A_{\gamma}T^{\gamma}_{\phantom{\gamma} \alpha\beta}\right).
\end{equation}
For the Levi-Civita connection torsion vanishes and only the field strength remains. In Poincare gravity, the photon field is treated as a scalar, meaning that the partial derivatives in Eq.~(\ref{fieldstrength}) are not replaced by covariant derivatives, again leaving the field strength invariant. In both cases, the action for a photon coupled to gravity reduces to
\begin{equation} \label{photonaction}
    S^{A} = -\frac{1}{4}\int d^4x \sqrt{-g}g^{\mu \alpha}g^{\nu \beta} F_{\mu \nu}F_{\alpha \beta}.
\end{equation}
If we use a complex scalar field instead of a real one, we can couple this field to the photon, resulting in scalar-QED. The corresponding action in flat space is
\begin{equation} \label{flatscalarQEDaction}
    S_0^{\phi QED} = -\int d^4x \left[ \eta^{\mu \nu} \left( \mathcal{D}_{\mu}\phi \right)^* \mathcal{D}_{\nu}\phi +m^2 \phi^* \phi + \frac{1}{4}\eta^{\mu \alpha} \eta^{\nu \beta} F_{\mu \nu}F_{\alpha \beta} \right],
\end{equation}
with the covariant derivative being given by
\begin{equation} \label{EMcovD}
    \mathcal{D}_{\mu}\phi = \left( \partial_{\mu} - iqA_{\mu} \right)\phi.
\end{equation}
Here $q$ is the electric charge. When both the scalar field and the photon field are coupled to gravity, this action takes the form\footnote{Note that we again do not consider a modification of the field strength due to non-vanishing torsion terms.}
\begin{equation} \label{scalarQEDaction}
    S^{\phi QED} = -\int d^4x \sqrt{-g} \left[ g^{\mu \nu} \left( \mathcal{D}_{\mu}\phi \right)^* \mathcal{D}_{\nu}\phi +m^2 \phi^* \phi + \frac{1}{4}g^{\mu \alpha} g^{\nu \beta} F_{\mu \nu}F_{\alpha \beta} \right].
\end{equation}
If one wants to couple a fermion to gravity, one needs to work in the tetrad formulation. This is because fermions are actually defined on the tangent space, where one can make use of the spinor representations of the Lorentz group. For a Dirac fermion, the action in flat space is
\begin{equation} \label{flatDiracaction}
    S_0^{\psi} = \int d^4x \left[ \frac{i}{2} \left( \bar{\psi} \gamma^{a} \delta_{a}^{\phantom{a} \mu} \partial_{\mu}\psi - \partial_{\mu}\bar{\psi} \gamma^{a} \delta_{a}^{\phantom{a} \mu} \psi \right) -m \bar{\psi}\psi \right].
\end{equation}
Another consequence of the fact that the fermion is defined on the tangent space is that the partial derivatives acting on the spinors need to be replaced with tangent space covariant derivatives instead of spacetime covariant derivatives. This is true not only in Poincare gravity, but also in all other theories discussed in section \ref{Gauge Theories of Gravity}. Consequently, the Dirac action coupled to gravity is
\begin{equation} \label{Diracaction}
    S^{\psi} = \int d^4x \ e \left[ \frac{i}{2} \left( \bar{\psi} \gamma^{a} E_{a}^{\phantom{a} \mu} D_{\mu}\psi - D_{\mu}\bar{\psi} \gamma^{a} E_{a}^{\phantom{a} \mu} \psi \right) -m \bar{\psi}\psi \right],
\end{equation}
where the action of the covariant derivative on the fermion fields is given by~\cite{Holstein:2008sx}
\begin{equation} \label{covDfermion}
    D_{\mu}\psi = \partial_{\mu}\psi + \frac{1}{8} \omega^{ab}_{\phantom{ab}\mu} \left[\gamma_{a},\gamma_{b} \right]\psi, \ \ \ \ \  D_{\mu}\bar{\psi} = \partial_{\mu}\bar{\psi} - \frac{1}{8} \omega^{ab}_{\phantom{ab}\mu} \bar{\psi}\left[\gamma_{a},\gamma_{b} \right].
\end{equation}
In Poincare gravity, the unspecified spin connection is used for the covariant derivative, while in curvature theories and teleparallel theories one uses the Levi-Civita spin connection Eq.~(\ref{LeviCivitaspinconnection}). Note that in the teleparallel formulation one has to use relation Eq.~(\ref{tconnectionrelation}) to express the Levi-Civita spin connection via the contorsion tensor. Finally, we can also couple the Dirac fermion to the photon field, which yields the QED-action
\begin{equation} \label{flatQEDaction}
    S_0^{QED} = \int d^4x \left[ \frac{i}{2} \left( \bar{\psi} \gamma^{a} \delta_{a}^{\phantom{a} \mu} \mathcal{D}_{\mu}\psi - \mathcal{D}_{\mu}\bar{\psi} \gamma^{a} \delta_{a}^{\phantom{a} \mu} \psi \right) -m \bar{\psi}\psi - \frac{1}{4}\eta^{\mu \alpha} \eta^{\nu \beta} F_{\mu \nu}F_{\alpha \beta} \right],
\end{equation}
where
\begin{equation} \label{EMfermioncovD}
    \mathcal{D}_{\mu}\psi = \partial_{\mu}\psi - iq A_{\mu} , \ \ \ \ \ \mathcal{D}_{\mu}\bar{\psi} = \partial_{\mu}\bar{\psi} + iq A_{\mu}.
\end{equation}
Coupling both the fermion and the photon field to gravity leads to the action
\begin{equation} \label{QEDaction}
    S^{QED} = \int d^4x \ e \left[ \frac{i}{2} \left( \bar{\psi} \gamma^{a} E_{a}^{\phantom{a} \mu} \mathbf{D}_{\mu}\psi - \mathbf{D}_{\mu}\bar{\psi} \gamma^{a} E_{a}^{\phantom{a} \mu} \psi \right) -m \bar{\psi}\psi - \frac{1}{4}g^{\mu \alpha} g^{\nu \beta} F_{\mu \nu}F_{\alpha \beta} \right],
\end{equation}
where
\begin{equation} \label{QEDcovD}
    \mathbf{D}_{\mu}\psi = \partial_{\mu}\psi + \frac{1}{8} \omega^{ab}_{\phantom{ab}\mu} \left[\gamma_{a},\gamma_{b} \right]\psi - iq A_{\mu}, \ \ \ \ \ \mathbf{D}_{\mu}\bar{\psi} = D_{\mu}\bar{\psi} = \partial_{\mu}\bar{\psi} - \frac{1}{8} \omega^{ab}_{\phantom{ab}\mu} \bar{\psi}\left[\gamma_{a},\gamma_{b} \right] + iq A_{\mu}.
\end{equation}
From the matter actions given above one can now obtain the propagators of the matter fields, as well as the interaction vertices involving the gravitational field(s). A full list of all relevant propagators and vertices is given in Appendix~\ref{Appendix D2}. In the vertices involving the fermion we will have to deal with products of three gamma matrices, which we simplify using\footnote{In our conventions, we have $\{\gamma^\mu,\gamma^\nu\} -2\eta^{\mu\nu}\mathbbm{1}$, $\varepsilon^{0123}=1$ and $\gamma_5=i\gamma^0\gamma^1\gamma^2\gamma^3$.}
\begin{equation} \label{gammamatrixproduct}
    \gamma^{\mu}\gamma^{\nu}\gamma^{\rho}=-\gamma^{\mu}\eta^{\nu \rho}+\gamma^{\nu}\eta^{\mu \rho}-\gamma^{\rho}\eta^{\mu \nu}-i \epsilon^{\mu \nu \rho \sigma}\gamma_{\sigma}\gamma_5.
\end{equation}


\subsection{Non-Minimal Coupling} \label{Non-Minimal Coupling}

In the remainder of this section we comment on non-minimal couplings between matter and gravity. It is well-known that some gravitational theories require non-minimal matter couplings, i.e. terms in which the matter fields couple directly to curvature or torsion, in order to be renormalizable. For example, even though QG by itself is strictly renormalizable to all loop orders, when coupled to the Standard Model, a non-minimal coupling between the Higgs field and the Ricci scalar needs to be added to preserve the renormalizability of the theory~\cite{Basile:2024oms,Salvio:2018crh}. Note that even if these terms are not included in the action, they will be generated by quantum corrections at the loop level. In the following we will give some examples of such non-minimal couplings. The vertex corrections arising from these additional terms are rather complicated and will not be given here. They can however be found in the supplementary material. Starting with higher-curvature theories like QG and $f(R)$-gravity, it might be necessary for the renormalizability of the theory to supplement the scalar action Eq.~(\ref{scalaraction}) with the non-minimal coupling term
\begin{equation} \label{QGscalarnonminimal}
    S^{\phi}_{\text{n.m.}}= c_\phi\int d^4x \sqrt{-g}  R\phi^2.
\end{equation}
For the photon action Eq.~(\ref{photonaction}) one can add the non-minimal couplings
\begin{equation} \label{QGphotonnonminimal}
    S^{A}_{\text{n.m.}}= \int d^4x \sqrt{-g} \left[ c_{A_1} R g^{\mu \alpha}g^{\nu \beta} F_{\mu \nu}F_{\alpha \beta} +c_{A_2} g^{\mu \rho}g^{\alpha \sigma}g^{\nu \beta}R_{\rho \sigma} F_{\mu \nu}F_{\alpha \beta}+c_{A_3}g^{\rho \alpha}g^{\sigma \beta} R^{\mu \nu}_{\ \ \rho \sigma}F_{\mu \nu}F_{\alpha \beta} \right].
\end{equation}
These non-minimal couplings can of course also be used in tetrad theories. For the fermion action we could have the non-minimal coupling
\begin{equation} \label{tetradfermionnonminimal}
    S^{\psi}_{\text{n.m.}}= c_\psi \int d^4x \sqrt{-g} \bar{\psi}R\psi.
\end{equation}
Since the renormalization properties of teleparallel gravity theories and Poincare gravity theories are mostly unknown, it is not clear what kind of non-minimal couplings are generated at the loop level. In TEGR it would be conceivable to have a non-minimal coupling of a scalar field to the torsion scalar
\begin{equation} \label{fTscalarnonminimal}
    S^{\phi}_{\text{n.m.}}= \tilde{c}_\phi\int d^4x \ e \  \mathcal{T} \phi^2,
\end{equation}
in analogy to Eq.~(\ref{QGscalarnonminimal}). The main point we want to emphasize is that for all the theories discussed in this work, any non-minimal coupling term can simply be added to the action and the induced vertex corrections can easily be computed using the supplementary Mathematica notebooks. 


\section{Remarks on Renormalization and Outlook} \label{Outlook}

The counterterms generated by loop corrections are also relevant for the renormalization of teleparallel gravity and Poincare gravity models. An interesting application of the Feynman rules provided here would be to reproduce the one-loop renormalizability of vacuum GR in the setting of TEGR. In fact, the quadratic curvature terms appearing at the one-loop level in GR correspond to quartic torsion terms, as well as lower-order terms involving covariant derivatives, upon using relation Eq.~(\ref{Riemannrelation}). On the GR side these terms can be eliminated by making use of the Gauss-Bonnet identity Eq.~(\ref{GBidentity}) and the Einstein-equations Eq.~(\ref{GREOM}). Plugging Eq.~(\ref{Riemannrelation}) and contractions thereof into Eq.~(\ref{GBidentity}) allows us to express the Gauss-Bonnet identity in terms of torsion. Additionally, the Bianchi-identity Eq.~(\ref{sBianchi1}) and the EOM of the theory Eq.~(\ref{TEGREOM}) need to be taken into account. It is then expected that the higher-order torsion terms generated at the one-loop order in TEGR can be eliminated in a similar way as the quadratic curvature corrections of GR. In~\cite{Casadio:2021zai} it was found that TEGR coupled to matter might be non-renormalizable at one loop due to the appearance of quartic torsion terms in the action. This is again familiar from GR, where the presence of matter spoils renormalizability at the one-loop level. However, the analysis of~\cite{Casadio:2021zai} also showed that only quadratic torsion terms are generated that can be absorbed by the terms already present in the action, provided that the Lorentz part of the gravitational coupling prescription Eq.~(\ref{teleparallelLorentzprescription}) is dropped and the general teleparallel action Eq.~(\ref{teleparallelaction}) is used. This calls for further investigation. For curvature theories it is known that quadratic curvature terms are needed in order to construct a renormalizable theory~\cite{Stelle:1976gc}, see e.g. the theory of QG~\cite{Salvio:2018crh}. These theories generally suffer from pathologies related to the higher number of derivatives in the quadratic terms. It is therefore particularly appealing that matter-coupled teleparallel gravity could be one-loop renormalizable without the need for higher-derivative terms, provided that the equivalence with GR is given up. Of course, renormalizability at one loop does not guarantee renormalizability at higher loop orders. Regarding the renormalizability of Poincare gravity, for EC-theory it was shown that all loop divergences can be absorbed into local terms compatible with the symmetries of the theory~\cite{Brandt:2024kvs}. However, this does not imply renormalizability, since the number of counterterms might be infinite. Even less is known about the renormalization properties of quadratic Poincare gravity models. In~\cite{Sezgin:1979zf} it is stated that the ghost-free QPG-models found in this work are power-counting renormalizable at one loop, which does however not ensure true renormalizability. Given the large number of possible QPG-models, renormalizability is an essential criterion for selecting physically viable and predictive models. We hope that the results provided in this work will be of help in this endeavor.
 
Probably the most interesting application of the EFT-methods for theories with torsion developed here is the computation of leading low-energy quantum corrections in teleparallel gravity and Poincare gravity, as was done in the EFT of GR in~\cite{Bjerrum-Bohr:2002gqz,Bjerrum-Bohr:2014zsa,Donoghue:2001qc,Bjerrum-Bohr:2002fji}. From one-loop amplitudes for external matter states one can extract the leading quantum corrections to quantities like the Newton potential, the bending angle for light-like matter or the metrics of black hole solutions. For TEGR, the Feynman rules are the same as in tetrad-GR, so we would expect the theory to match the one-loop corrections of GR. One can however also investigate modifications of the theory, such as arbitrary coefficients in the teleparallel action Eq.~(\ref{teleparallelaction}) or non-minimal couplings of matter to torsion, for which this equivalence no longer holds. In the case of higher-curvature theories like QG or $f(R)$-gravity, it is known that they reproduce the tree-level amplitudes of GR, while this is no longer true at the loop level. However, the leading quantum corrections are induced by the massless modes of the theories, which are precisely the same as in GR. Indeed, in~\cite{Bjerrum-Bohr:2002fji,Bjerrum-Bohr:2014zsa} it was found that at the one-loop level quadratic curvature terms do not contribute to the leading quantum corrections, so it is expected that QG and $f(R)$-gravity also effectively yield the same one-loop corrections as GR, at least to leading order. EC-theory on the other hand is only on-shell equivalent to GR in the absence of spinning matter. Therefore, the quantum corrections arising from amplitudes with external scalar fields and photons are expected to coincide with those of GR\footnote{We recall that photons are treated as scalars in the framework of Poincare gravity.}, while deviations from GR might arise in the case of external fermions. 
 
Phenomenologically, the most interesting theories with regard to their leading quantum corrections are general teleparallel gravity and quadratic Poincare gravity. As discussed above, the renormalization properties of teleparallel gravity seem to be better than those of GR. Also, the violation of the equivalence between teleparallel gravity and GR might be very small, provided that the renormalized coefficients $c_i$ in Eq.~(\ref{teleparallelaction}) are close to zero. One can then check how much the predictions of the theory deviate from those of GR, both at first post-Newtonian order and at the quantum level, for the case where the equivalence is only minimally violated. Regarding quadratic Poincare gravity, the explicit coupling of gravity to the spin density of matter via the torsion might lead to new insights into the spin-dependence and the resulting violation of the equivalence principle of the leading quantum correction to the bending angle of light-like matter in the gravitational field of a massive object found in the EFT of GR~\cite{Bjerrum-Bohr:2014zsa}. We plan to report on the computation of the leading quantum corrections in teleparallel gravity and Poincare gravity in the near future~\cite{EFT-Paper2,EFT-Paper3}. 
 
While the quantum corrections to the quantities mentioned above are far below the observational threshold, the field which seems to be most promising for experimentally accessing one-loop effects at some point in the future is cosmology. In~\cite{Woodard:2014jba} it is argued that with enough progress in 21cm cosmology it might be possible to resolve one-loop corrections to the scalar and tensor power spectra. In this case a direct comparison of the quantum predictions of modified gravitational theories like teleparallel gravity or Poincare gravity with experimental data would be possible, allowing us to test the predictions of these theories.


\section{Conclusions} \label{Conclusions}

In this work we gave a detailed account of the effective field theory description of many gravitational theories. While this approach is well-understood for GR and other curvature models, it has hardly been applied to more general gravitational theories. For this reason, our discussion focused on two types of gravitational gauge theories involving torsion: teleparallel theories based on the Weitzenböck connection and formulated entirely in terms of torsion, and Poincare gravity theories defined on an Einstein-Cartan geometry with both curvature and torsion. Teleparallel gravity turns out to have multiple properties that facilitate the quantization of the theory. A formulation in terms of torsion allows for a clear separation between gravitational and inertial effects and for the definition of a genuine gravitational field variable~\cite{Aldrovandi:2013wha}. The theory does also not rely on the equivalence principle and can therefore be extended to situations in which the geometrical description of GR breaks down~\cite{Viola:1996de,Luo:2024nyo}. On the other hand, Poincare gravity is based on the full isometry group of Minkowski space, thus treating both mass and spin on the same footing. As spin is usually averaged out in macroscopic matter, the coupling of gravity to spin only leads to deviations from GR at the microscopic level. An explicit dependence of gravitational potentials on the spins of the external particles is also observed in the EFT of GR~\cite{Bjerrum-Bohr:2014zsa}. 
 
Starting from the gauge theory description of the aforementioned theories, we extended the EFT-approach to the case of non-vanishing torsion and calculated the perturbative actions. We introduced suitable gauge conditions for the metric, the tetrad and the spin connection to fix the symmetries under GCT's and local Lorentz transformations. This allowed us to obtain the gravitational propagators, from which one can read off the physical DOF encoded in each of the models. Whenever a comparison with the literature is possible, we find perfect agreement with our results. By making use of the Faddeev-Popov gauge-fixing method we computed the ghost sectors arising from the gauge-fixing and obtained the Feynman rules for the ghost fields. Subsequently, we calculated the gravitational interaction vertices and utilized them to compute the tree-level four-graviton amplitude for all curvature-based and all torsion-based theories. For every model for which it is known that it reproduces the predictions of GR at tree-level we indeed find that the graviton amplitudes precisely match the GR-result. In EC-theory we demonstrated that it is possible to compute the four-graviton amplitude without eliminating the spin connection in the action. For more general Poincare gravity models it is not clear to us how the contributions of the graviton might be extracted from the tetrad and the spin connection. Finally, we also incorporated matter in the form of massive scalars, massive fermions and massless vector fields into the theories and obtained the interaction vertices that couple matter to gravity. 
 
The propagators and interaction vertices given in this work and in the supplementary material are all that is needed to compute one-loop amplitudes with at most one external graviton in all these gravitational models. These tools allow for a comprehensive study of the quantum properties of these theories, which in turn might lead to new insights about quantum gravity in general. In the introduction we mentioned that any quantum gravity theory that reproduces GR in the low-energy limit can be described by an EFT of GR containing all possible terms that can be constructed from the curvature tensor and its derivatives. However, as can be seen from the fact that the theory of TEGR gives the exact same predictions as GR at the classical level, gravity in the IR can equally well be described by a torsion theory. Also, it is still conceivable that there are modifications to GR already at the classical level, as e.g. described by the explicit coupling of gravity to spin in Poincare gravity. Here the tendency of the spin to average out in larger structures effectively provides a screening mechanism of these additional effects in the macroscopic limit. From these two examples one can see that it is not at all clear that quantum gravity can be described by an EFT constructed from curvature alone. Consequently, it might very well be the case that the true UV-completion of gravity can only be captured by an EFT involving torsion. 
 
For the teleparallel models that are equivalent to certain curvature theories we find that the perturbative actions precisely agree with the actions of the curvature theories in the tetrad formulation, thus leading to the same Feynman rules. Another theory that is classically equivalent to GR under certain conditions is Einstein-Cartan theory, the equivalence being realized on-shell in the absence of matter. Investigating if and how the quantized theories are related to each other is an interesting topic. 
 
Last, we want to emphasize that the methods described in this work can be used to construct the perturbative action and deduce the Feynman rules for any theory formulated in terms of the metric, the tetrad and/or the spin connection. The computations performed in the supplementary Mathematica notebooks can easily be applied to any gravitational model involving curvature and/or torsion. It is also straightforward to incorporate new terms like non-minimal matter couplings or higher-order terms generated by quantum corrections into the theory.

\section{Acknowledgments}\label{Acknowledgments} 

This research was funded in whole or in part by the Austrian Science Fund (FWF) 
[10.55776/PAT7599423]. For open access purposes, the authors have applied a CC BY public copyright license to any author accepted manuscript version arising from this submission. The authors acknowledge TU Wien Bibliothek for financial support through its Open Access Funding Programme. 

\appendix
\section{Perturbative Expressions for Geometric Quantities} \label{Appendix A}

Here we give perturbative expressions for various geometrical quantities, including connections, as well as curvature and torsion quantities. 

\subsection{Curvature Theories} \label{A Curvature Theories}

In a pure curvature theory formulated in terms of the metric, one needs expressions for the Christoffel symbols and the curvature quantities of the Levi-Civita connection. The Christoffel symbols are obtained by plugging Eqs.~(\ref{metricpert}) and (\ref{pertinvmetricm}) into (\ref{Christoffel}), which gives
\begin{equation} \label{pertChristoffelm}
\begin{split}
  \Gamma^{\alpha}_{\phantom{\alpha} \mu \nu} =   &\partial_{\mu }h^{\alpha }{}_{\nu } + \partial_{\nu }h^{\alpha }{}_{\mu } - \partial^{\alpha }h_{\mu \nu } \\ +& 2 h^{\alpha \beta } \partial_{\beta }h_{\mu \nu }    
  - 2 h^{\alpha \beta } \partial_{\mu }h_{\nu \beta } - 2 h^{\alpha \beta } \partial_{\nu }h_{\mu \beta }       \\
 +& 4 h^{\alpha \beta } h_{\beta }{}^{\rho } \partial_{\mu }h_{\nu \rho }     
  + 4 h^{\alpha \beta } h_{\beta }{}^{\rho } \partial_{\nu }h_{\mu \rho }   
 \\ -& 4 h^{\alpha \beta } h_{\beta }{}^{\rho } \partial_{\rho }h_{\mu \nu }  - 8 h^{\alpha \beta } h_{\beta }{}^{\rho } h_{\rho }{}^{\sigma } \partial_{\nu }h_{\mu \sigma } \\ -& 8 h^{\alpha \beta } h_{\beta }{}^{\rho } h_{\rho }{}^{\sigma } \partial_{\mu }h_{\nu \sigma } + 8 h^{\alpha \beta } h_{\beta }{}^{\rho } h_{\rho }{}^{\sigma } \partial_{\sigma }h_{\mu \nu }
\end{split}
\end{equation}
This expression can then be used in Eq.~(\ref{spacetimecurvature}) to obtain the Riemann tensor and subsequently the Ricci tensor and the Ricci scalar of a pure curvature theory in terms of the metric fluctuation. However, the resulting expressions are too large to be displayed here and can instead be found in the supplementary material. The metric determinant to fourth order is given by
\begin{equation} \label{pertmetricdet}
\begin{split}
    \sqrt{-g}= 1& + h^{\alpha }{}_{\alpha } -  h_{\alpha \beta } h^{\alpha \beta } + \tfrac{1}{2} h^{\alpha }{}_{\alpha } h^{\beta }{}_{\beta } + \tfrac{4}{3} h_{\alpha }{}^{\mu } h^{\alpha \beta } h_{\beta \mu }   \\ 
 &-  h^{\alpha }{}_{\alpha } h_{\beta \mu } h^{\beta \mu } +  \tfrac{1}{6} h^{\alpha }{}_{\alpha } h^{\beta }{}_{\beta } h^{\mu }{}_{\mu } - 2 h_{\alpha }{}^{\mu } h^{\alpha \beta } h_{\beta }{}^{\nu } h_{\mu \nu }    \\ 
 & + \tfrac{4}{3} h^{\alpha }{}_{\alpha } h_{\beta }{}^{\nu } h^{\beta \mu } h_{\mu \nu } + \tfrac{1}{2} h_{\alpha \beta } h^{\alpha \beta } h_{\mu \nu } h^{\mu \nu }   \\ 
 &-  \tfrac{1}{2} h^{\alpha }{}_{\alpha } h^{\beta }{}_{\beta } h_{\mu \nu } h^{\mu \nu } + \tfrac{1}{24} h^{\alpha }{}_{\alpha } h^{\beta }{}_{\beta } h^{\mu }{}_{\mu } h^{\nu }{}_{\nu }.
\end{split}
\end{equation}
Alternatively, one can also express the action of a curvature theory in terms of tetrad fluctuations. The inverse metric then reads
\begin{equation} \label{pertinvmetrict}
\begin{split}
    g^{\mu \nu} = \ &\eta^{\mu \nu } -  B^{\mu \nu } -  B^{\nu \mu } 
     + B_{\alpha }{}^{\nu } B^{\mu \alpha }   + B^{\mu \alpha } B^{\nu }{}_{\alpha }  
 + B_{\alpha }{}^{\mu } B^{\nu \alpha } 
 \\ -&  B_{\alpha \beta } B^{\beta \mu } B^{\nu \alpha }  -  B_{\alpha \beta } B^{\mu \alpha } B^{\nu \beta }  
  -  B_{\beta \alpha } B^{\mu \alpha } B^{\nu \beta } -  B_{\alpha \beta } B^{\beta \nu } B^{\mu \alpha } 
 \\ +& B_{\alpha }{}^{\rho } B_{\beta \rho } B^{\mu \alpha } B^{\nu \beta }   
 + B_{\alpha }{}^{\rho } B_{\rho \beta } B^{\mu \alpha } B^{\nu \beta }
  + B_{\beta }{}^{\rho } B_{\rho \alpha } B^{\mu \alpha } B^{\nu \beta }  
  \\ +& B_{\alpha }{}^{\rho } B^{\beta \nu } B_{\rho \beta } B^{\mu \alpha } + B_{\alpha }{}^{\rho } B^{\beta \mu } B_{\rho \beta } B^{\nu \alpha },
\end{split}
\end{equation}
and the tetrad determinant is given by
\begin{equation} \label{perttetraddet}
\begin{split}
    e = &1 + B^{\alpha }{}_{\alpha } -  \tfrac{1}{2} B^{\alpha \beta } B_{\beta \alpha } + \tfrac{1}{2} B^{\alpha }{}_{\alpha } B^{\beta }{}_{\beta }    \\ 
   +& \tfrac{1}{3} B^{\alpha \beta } B_{\beta }{}^{\rho } B_{\rho \alpha } - \tfrac{1}{2} B^{\alpha }{}_{\alpha } B^{\beta \rho } B_{\rho \beta } + \tfrac{1}{6} B^{\alpha }{}_{\alpha } B^{\beta }{}_{\beta } B^{\rho }{}_{\rho }   \\ 
 -&  \tfrac{1}{4} B^{\alpha \beta } B_{\beta }{}^{\rho } B_{\rho }{}^{\sigma } B_{\sigma \alpha } + \tfrac{1}{3} B^{\alpha }{}_{\alpha } B^{\beta \rho } B_{\rho }{}^{\sigma } B_{\sigma \beta }   \\ 
 +& \tfrac{1}{8} B^{\alpha \beta } B_{\beta \alpha } B^{\rho \sigma } B_{\sigma \rho } -  \tfrac{1}{4} B^{\alpha }{}_{\alpha } B^{\beta }{}_{\beta } B^{\rho \sigma } B_{\sigma \rho }   \\ 
 +& \tfrac{1}{24} B^{\alpha }{}_{\alpha } B^{\beta }{}_{\beta } B^{\rho }{}_{\rho } B^{\sigma }{}_{\sigma }.
\end{split}
\end{equation}
By using Eqs.~(\ref{tetradpert}) and (\ref{pertinvtetrad}) in (\ref{LeviCivitaspinconnection}) one can obtain the Levi-Civita spin connection in terms of the tetrad fluctuation, from which one can then obtain the Christoffel symbols via Eq.~(\ref{sctotc}). The curvature quantities are then computed in the same way as in the metric formulation. In all cases, the resulting expressions are too large to be displayed here, so we refer to the supplementary material.


\subsection{Torsion Theories} \label{A Torsion Theories}

For a pure torsion theory one has to compute the Weitzenböck connection and the corresponding torsion quantities in terms of the tetrad fluctuation. The results for the inverse tetrad and the tetrad determinant given above are still valid in this case. The Weitzenböck connection is obtained by plugging Eq.~(\ref{pertinvtetrad}) into Eq.~(\ref{Weitzenböckconnection}), which gives
\begin{equation} \label{pertWeitzenböckconnection}
\begin{split}
    \dot{\Gamma}^{\alpha}_{\phantom{\alpha} \mu \nu} = \partial_{\nu }B^{\alpha }{}_{\mu } -  B^{\alpha \rho } \partial_{\nu }B_{\rho \mu } + B^{\alpha \rho } B_{\rho }{}^{\sigma } \partial_{\nu }B_{\sigma \mu } -  B^{\alpha \rho } B_{\rho }{}^{\sigma } B_{\sigma }{}^{\lambda } \partial_{\nu }B_{\lambda \mu }.
\end{split}
\end{equation}
The Weitzenböck torsion is then computed via Eq.~(\ref{Weitzenböcktorsion}), resulting in
\begin{equation} \label{pertWeitzenböcktorsion}
\begin{split}
    \dot{T}^{\alpha}_{\phantom{\alpha} \mu \nu} = \ & \partial_{\mu }B^{\alpha }{}_{\nu } -  \partial_{\nu }B^{\alpha }{}_{\mu } -  B^{\alpha \rho } \partial_{\mu }B_{\rho \nu }     \\ 
 +& B^{\alpha \rho } \partial_{\nu }B_{\rho \mu } -  B^{\alpha \rho } B_{\rho }{}^{\sigma } \partial_{\nu }B_{\sigma \mu } + B^{\alpha \rho } B_{\rho }{}^{\sigma } \partial_{\mu }B_{\sigma \nu }      \\ 
  +& B^{\alpha \rho } B_{\rho }{}^{\sigma } B_{\sigma }{}^{\lambda } \partial_{\nu }B_{\lambda \mu } -  B^{\alpha \rho } B_{\rho }{}^{\sigma } B_{\sigma }{}^{\lambda } \partial_{\mu }B_{\lambda \nu }.
\end{split}
\end{equation}
The corresponding contorsion tensor is too large to be displayed here and can be found in the supplementary material. 


\subsection{Poincare Theories} \label{A Poincare Theories}

In an EC-theory the spin connection needs to be treated as an independent field. The corresponding spacetime connection can be obtained from Eq.~(\ref{sctotc}) as
\begin{equation} \label{pertECspacetimeconnection}
\begin{split}
    \Gamma^{\alpha}_{\phantom{\alpha} \mu \nu} = \ &\omega^{\alpha }{}_{\mu \nu } + \partial_{\nu }B^{\alpha }{}_{\mu } + B^{\rho }{}_{\mu } \omega^{\alpha }{}_{\rho \nu } + B^{\alpha \rho } \omega_{\mu \rho \nu }
    \\  -& B^{\alpha \rho } \partial_{\nu }B_{\rho \mu } + B^{\alpha \rho } B_{\rho }{}^{\sigma } \partial_{\nu }B_{\sigma \mu } -  B^{\alpha \rho } B^{\sigma }{}_{\mu } \omega_{\rho \sigma \nu }
    \\ -&  B^{\alpha \rho } B_{\rho }{}^{\sigma } \omega_{\mu \sigma \nu } -  B^{\alpha \rho } B_{\rho }{}^{\lambda } B^{\sigma }{}_{\mu } \omega_{\sigma \lambda \nu }
    \\ +& B^{\alpha \rho } B_{\rho }{}^{\sigma } B_{\sigma }{}^{\lambda } \omega_{\mu \lambda \nu } -  B^{\alpha \rho } B_{\rho }{}^{\sigma } B_{\sigma }{}^{\lambda } \partial_{\nu }B_{\lambda \mu }.
\end{split}
\end{equation}
For the torsion and the curvature we will work with the expressions Eqs.~(\ref{mixedtorsion}) and (\ref{mixedcurvature}) with mixed tangent space and spacetime indices, since these take a particularly simple form in the first-order formalism. The torsion is
\begin{equation} \label{pertECtorsion}
\begin{split}
    T^{a}_{\phantom{a} \mu \nu} = \omega^{a }{}_{\nu \mu } -  \omega^{a }{}_{\mu \nu } + \partial_{\mu }B^{a }{}_{\nu } -  \partial_{\nu }B^{a }{}_{\mu } + B^{\rho }{}_{\nu } \omega^{a }{}_{\rho \mu } -  B^{\rho }{}_{\mu } \omega^{a }{}_{\rho \nu }. 
\end{split}
\end{equation}
The Riemann tensor takes the same form as in Eq.~(\ref{mixedcurvature}), while the Ricci tensor and Ricci scalar are
\begin{equation} \label{pertECRicci}
\begin{split}
    R^{a}_{\phantom{a} \mu} = -&  \partial_{\rho }\omega^{a\rho }{}_{\mu } + \partial_{\mu }\omega^{a\rho }{}_{\rho } - \omega^{a\rho \sigma } \omega_{\rho \sigma \mu } + \omega^{a\rho }{}_{\mu } \omega_{\rho }{}^{\sigma }{}_{\sigma } 
    \\ +& B^{\rho \sigma } \partial_{\rho }\omega^{a}{}_{\sigma \mu } -  B^{\rho \sigma } \partial_{\mu }\omega^{a}{}_{\sigma \rho } + B^{\rho \sigma } \omega^{a\lambda }{}_{\mu } \omega_{\sigma \lambda \rho } 
    \\ +& B^{\rho \sigma } B_{\sigma }{}^{\lambda } \partial_{\mu }\omega^{a}{}_{\lambda \rho } -  B^{\rho \sigma } B_{\sigma }{}^{\lambda } \partial_{\rho }\omega^{a}{}_{\lambda \mu } -  B^{\rho \sigma } \omega^{a\lambda }{}_{\rho } \omega_{\sigma \lambda \mu }
    \\ -&  B^{\rho \sigma } B_{\sigma }{}^{\lambda } \omega^{ab}{}_{\mu } \omega_{\lambda b\rho } + B^{\rho \sigma } B_{\sigma }{}^{\lambda } \omega^{ab}{}_{\rho } \omega_{\lambda b\mu }
    \\ +& B^{\rho \sigma } B_{\sigma }{}^{\lambda } B_{\lambda }{}^{b} \partial_{\rho }\omega^{a}{}_{b\mu } -  B^{\rho \sigma } B_{\sigma }{}^{\lambda } B_{\lambda }{}^{b} \partial_{\mu }\omega^{a}{}_{b\rho },
\end{split}
\end{equation}
and
\begin{equation} \label{pertECRicciScalar}
\begin{split}
    R = -& 2 \partial_{\beta }\omega^{\alpha \beta }{}_{\alpha } + \omega_{\alpha \rho \beta } \omega^{\alpha \beta \rho } + \omega^{\alpha \beta }{}_{\alpha } \omega_{\beta }{}^{\rho }{}_{\rho }
    + 2 B^{\alpha \beta } \partial_{\rho }\omega_{\beta }{}^{\rho }{}_{\alpha }
    \\ -& 2 B^{\alpha \beta } \partial_{\alpha }\omega_{\beta }{}^{\rho }{}_{\rho } + 2 B^{\alpha \beta } \omega_{\beta }{}^{\rho \sigma } \omega_{\rho \sigma \alpha } - 2 B^{\alpha \beta } \omega_{\beta }{}^{\rho }{}_{\alpha } \omega_{\rho }{}^{\sigma }{}_{\sigma }
    \\ +& 2 B^{\alpha \beta } B_{\beta }{}^{\rho } \partial_{\alpha }\omega_{\rho }{}^{\sigma }{}_{\sigma } - 2 B^{\alpha \beta } B^{\rho \sigma } \partial_{\rho }\omega_{\beta \sigma \alpha } - 2 B^{\alpha \beta } B_{\beta }{}^{\rho } \partial_{\sigma }\omega_{\rho }{}^{\sigma }{}_{\alpha }
    \\ +& B^{\alpha \beta } B^{\rho \sigma } \omega_{\beta }{}^{a}{}_{\rho } \omega_{\sigma a\alpha } - 2 B^{\alpha \beta } B_{\beta }{}^{\rho } \omega_{\rho }{}^{\sigma a} \omega_{\sigma a\alpha } -  B^{\alpha \beta } B^{\rho \sigma } \omega_{\beta }{}^{a}{}_{\alpha } \omega_{\sigma a\rho }
    \\ +& 2 B^{\alpha \beta } B_{\beta }{}^{\rho } \omega_{\rho }{}^{\sigma }{}_{\alpha } \omega_{\sigma }{}^{a}{}_{a} + 2 B^{\alpha \beta } B_{\beta }{}^{\rho } B_{\rho }{}^{\sigma } \partial_{a}\omega_{\sigma }{}^{a}{}_{\alpha } - 2 B^{\alpha \beta } B_{\beta }{}^{\rho } B^{\sigma a} \partial_{\alpha }\omega_{\rho a\sigma } 
    \\ -& 2 B^{\alpha \beta } B_{\beta }{}^{\rho } B_{\rho }{}^{\sigma } \partial_{\alpha }\omega_{\sigma }{}^{a}{}_{a} + 2 B^{\alpha \beta } B_{\beta }{}^{\rho } B^{\sigma a} \partial_{\sigma }\omega_{\rho a\alpha }.
\end{split}
\end{equation}


\section{Spin Projectors} \label{Appendix B}

Below we give a complete list of spin projectors needed for the computation of propagators of rank-2 tensors like the metric or the tetrad and rank-3 tensors with the symmetries of the spin connection. These operators have been obtained in~\cite{Sezgin:1979zf} and are defined in terms of the spin-1 projectors 
\begin{equation} \label{s1projector1}
    \theta_{\mu \nu} = \eta_{\mu \nu} - \frac{p_\mu p_\nu}{p^2},
\end{equation}
\begin{equation} \label{s1projector2}
    \omega_{\mu \nu} = \frac{p_\mu p_\nu}{p^2}.
\end{equation}
For the inversion of kinetic terms we also need the following identity tensors:
\begin{equation} \label{Idh}
    \mathbbm{1}^{\mu \nu}_{h \ \alpha \beta} = \frac{1}{2}\left( \delta^{\mu}_{\alpha} \delta^{\nu}_{\beta} + \delta^{\mu}_{\beta} \delta^{\nu}_{\alpha} \right),
\end{equation}
\begin{equation} \label{IdB}
    \mathbbm{1}^{a \mu}_{B \ b \nu} = \delta^{a}_{b} \delta^{\mu}_{\nu},
\end{equation}
\begin{equation} \label{Idd}
    \mathbbm{1}^{\mu \nu}_{d \ \alpha \beta} = \frac{1}{2}\left( \delta^{\mu}_{\alpha} \delta^{\nu}_{\beta} - \delta^{\mu}_{\beta} \delta^{\nu}_{\alpha} \right),
\end{equation}
\begin{equation} \label{Idomega}
    \mathbbm{1}^{ab \mu}_{\omega \ \ cd \nu} = \frac{1}{2} \left( \delta^{a}_{c}\delta^{b}_{d}\delta^{\mu}_{\nu} - \delta^{b}_{c}\delta^{a}_{d}\delta^{\mu}_{\nu} \right).
\end{equation}


\subsection{Spin Projectors for the Metric and the Tetrad} \label{Spin Projectors for the Metric and the Tetrad}

The spin projectors needed for a rank-2 tensor are 
\begin{equation} \label{hprojector2p}
    \mathcal{P}^{(2,+)}_{\mu \nu \alpha \beta} = \frac{1}{2} \left( \theta_{\mu \alpha}\theta_{\nu \beta} + \theta_{\mu \beta}\theta_{\nu \alpha} \right) - \frac{1}{3}\theta_{\mu \nu}\theta_{\alpha \beta},
\end{equation}
\begin{equation} \label{hprojector1ma}
    \mathcal{P}^{(1,-,a)}_{\mu \nu \alpha \beta} = \frac{1}{2}\left( \theta_{\mu \alpha}\omega_{\nu \beta}+\theta_{\mu \beta}\omega_{\nu \alpha}+\theta_{\nu \alpha}\omega_{\mu \beta}+\theta_{\nu \beta}\omega_{\mu \alpha} \right),
\end{equation}
\begin{equation} \label{hprojector0pa}
    \mathcal{P}^{(0,+,a)}_{\mu \nu \alpha \beta} = \frac{1}{3}\theta_{\mu \nu}\theta_{\alpha \beta},
\end{equation}
\begin{equation} \label{hprojector0pb}
    \mathcal{P}^{(0,+,b)}_{\mu \nu \alpha \beta} = \omega_{\mu \nu}\omega_{\alpha \beta},
\end{equation}
\begin{equation} \label{hprojector0px}
    \mathcal{P}^{(0,+,\times)}_{\mu \nu \alpha \beta} = \frac{1}{\sqrt{3}}\left(\theta_{\mu \nu}\omega_{\alpha \beta} + \omega_{\mu \nu}\theta_{\alpha \beta}\right),
\end{equation}
\begin{equation} \label{hprojector1p}
    \mathcal{P}^{(1,+)}_{\mu \nu \alpha \beta} = \frac{1}{2} \left( \theta_{\mu \alpha}\theta_{\nu \beta} - \theta_{\mu \beta}\theta_{\nu \alpha} \right),
\end{equation}
\begin{equation} \label{hprojector1mb}
    \mathcal{P}^{(1,-,b)}_{\mu \nu \alpha \beta} = \frac{1}{2} \left( \theta_{\mu \alpha}\omega_{\nu \beta} - \theta_{\mu \beta}\omega_{\nu \alpha} - \theta_{\nu \alpha}\omega_{\mu \beta} + \theta_{\nu \beta}\omega_{\mu \alpha} \right),
\end{equation}
\begin{equation} \label{hprojector1mx}
    \mathcal{P}^{(1,-,\times)}_{\mu \nu \alpha \beta} = \theta_{\mu \alpha}\omega_{\nu \beta} - \theta_{\nu \beta}\omega_{\mu \alpha}.
\end{equation}
The operators Eqs.~(\ref{hprojector2p}) - (\ref{hprojector0px}) correspond to the symmetric part in Eq.~(\ref{rank2decomposition}), while Eqs.~(\ref{hprojector1p})-(\ref{hprojector1mx}) correspond to the anti-symmetric part.


\subsection{Spin Projectors for the Spin Connection} \label{Spin Projectors for the Spin Connection}

The spin projectors for a rank-3 tensor that is anti-symmetric in the first two indices are given below. Note that these operators still need to be anti-symmetrized in $\{a,b\}$ and in $\{c,d\}$ before they can be used. After the anti-symmetrization the operators become too large to be displayed here, so we refer to the supplementary material for the full expressions.
\begin{equation} \label{wprojector2p}
    \mathcal{P}^{(2,+)}_{ab \mu cd \nu} = \theta_{a c}\omega_{b d}\theta_{\mu \nu} + \theta_{a \nu}\omega_{b d}\theta_{c \mu} - \frac{2}{3}\omega_{a c}\theta_{b \mu}\theta_{d \nu},
\end{equation}
\begin{equation} \label{wprojector1pa}
    \mathcal{P}^{(1,+,a)}_{ab \mu cd \nu} = \theta_{a c}\omega_{b d}\theta_{\mu \nu} + \theta_{a \nu}\omega_{b c}\theta_{d \mu},
\end{equation}
\begin{equation} \label{wprojector1pb}
    \mathcal{P}^{(1,+,b)}_{ab \mu cd \nu} = \theta_{a c}\theta_{b d}\omega_{\mu \nu},
\end{equation}
\begin{equation} \label{wprojector1px}
    \mathcal{P}^{(1,+,\times)}_{ab \mu cd \nu} = -\sqrt{2}\left(\omega_{a \nu}\theta_{b c}\theta_{d \mu} + \theta_{a d}\theta_{b \nu}\omega_{c \mu}\right),
\end{equation}
\begin{equation} \label{wprojector0p}
    \mathcal{P}^{(0,+)}_{ab \mu cd \nu} = \frac{2}{3}\omega_{a c}\theta_{b \mu}\theta_{d \nu},
\end{equation}
\begin{equation} \label{wprojector0m}
    \mathcal{P}^{(0,-)}_{ab \mu cd \nu} = \frac{1}{3} \left(\theta_{a c}\theta_{b d}\theta_{\mu \nu} + 2 \theta_{a \nu}\theta_{b c}\theta_{d \mu}\right),
\end{equation}
\begin{equation} \label{wprojector1ma}
    \mathcal{P}^{(1,-,a)}_{ab \mu cd \nu} = \theta_{a c}\theta_{b \mu}\theta_{d \nu},
\end{equation}
\begin{equation} \label{wprojector1mb}
    \mathcal{P}^{(1,-,b)}_{ab \mu cd \nu} = 2 \theta_{a c}\omega_{b \mu}\omega_{d \nu},
\end{equation}
\begin{equation} \label{wprojector1mx}
    \mathcal{P}^{(1,-,\times)}_{ab \mu cd \nu} = \sqrt{2} \left( \theta_{a c}\theta_{b \mu}\omega_{d \nu} + \theta_{a c}\omega_{b \mu}\theta_{d \nu} \right),
\end{equation}
\begin{equation} \label{wprojector2m}
    \mathcal{P}^{(2,-)}_{ab \mu cd \nu} = \frac{2}{3}\left(\theta_{a c}\theta_{b d}\theta_{\mu \nu} + \theta_{a \nu}\theta_{b d}\theta_{c \mu}\right) - \theta_{a c}\theta_{b \mu}\theta_{d \nu}.
\end{equation}


\subsection{Mixed Spin Projectors} \label{Mixed Spin Projectors}

The following operators mix the symmetric part of the tetrad with the spin connection and need to be anti-symmetrized in $\{b,c\}$, but symmetrized in $\{a,\mu \}$:
\begin{equation} \label{Bwprojector2p}
    \mathcal{P}^{(2,+)}_{a \mu bc \nu} = \sqrt{\frac{2}{p^2}} P_c\left( \theta_{a \nu}\theta_{b \mu} -\frac{1}{3} \theta_{a\mu}\theta_{b \nu} \right),
\end{equation}
\begin{equation} \label{Bwprojector0pa}
    \mathcal{P}^{(0,+,a)}_{a \mu bc \nu} = \sqrt{\frac{2}{9p^2}}P_c\theta_{a \mu}\theta_{b \nu},
\end{equation}
\begin{equation} \label{Bwprojector0pb}
    \mathcal{P}^{(0,+,b)}_{a \mu bc \nu} = \sqrt{\frac{2}{3p^2}}P_\mu \omega_{ab}\theta_{c \nu},
\end{equation}
\begin{equation} \label{Bwprojector1ma}
    \mathcal{P}^{(1,-,a)}_{a \mu bc \nu} = \sqrt{\frac{2}{p^2}} P_\mu \theta_{ab}\theta_{c \nu},
\end{equation}
\begin{equation} \label{Bwprojector1mb}
    \mathcal{P}^{(1,-,b)}_{a \mu bc \nu} = \sqrt{\frac{2}{p^2}} P_c \theta_{ab}\omega_{\mu \nu}.
\end{equation}
On the other hand, the operators below mix the anti-symmetric part of the tetrad with the spin connection and thus need to be anti-symmetrized in both $\{b,c\}$ and $\{a,\mu \}$:
\begin{equation} \label{Bwprojector1pa}
    \mathcal{P}^{(1,+,a)}_{a \mu bc \nu} = \sqrt{\frac{2}{p^2}} P_b \theta_{ac}\theta_{\mu \nu},
\end{equation}
\begin{equation} \label{Bwprojector1pb}
    \mathcal{P}^{(1,+,b)}_{a \mu bc \nu} = \sqrt{\frac{1}{4p^2}} P_\nu \theta_{ab}\theta_{c \mu},
\end{equation}
\begin{equation} \label{Bwprojector1mc}
    \mathcal{P}^{(1,-,c)}_{a \mu bc \nu} = \sqrt{\frac{2}{p^2}} P_\mu \theta_{ab}\theta_{c \nu},
\end{equation}
\begin{equation} \label{Bwprojector1md}
    \mathcal{P}^{(1,-,d)}_{a \mu bc \nu} = \sqrt{\frac{2}{p^2}}P_c \theta_{ab}\omega_{\mu \nu}.
\end{equation}
From the above mixed tetrad-spin connection projectors one can also obtain the corresponding spin connection-tetrad projectors by defining
\begin{equation} \label{WBprojectors}
    \mathcal{P}^{(J,\pm,x)}_{ab \mu c \nu} \coloneqq \mathcal{P}^{(J,\pm,x)}_{c \nu ab \mu}.
\end{equation}


\section{Kinetic Terms} \label{Appendix C1}

In this section we present the kinetic terms of all models listed in section~\ref{Gauge Theories of Gravity} in the form of spin projector coefficients. Together with the spin projectors given in Appendix~\ref{Appendix B} these are sufficient to reconstruct the kinetic terms. 


\subsection{Metric Theories} \label{C1 Metric Theories}

The gauge-fixed kinetic terms of GR, QG and $f(R)$-gravity in the metric formulation can be decomposed in terms of the operators Eqs.~(\ref{hprojector2p})-(\ref{hprojector0px}). For GR, the corresponding coefficients are
\begin{equation} \label{GRkinetic}
    a_{(2,+)} = -p^2, \ \ \ a_{(1,-,a)} = -\frac{p^2}{\alpha}, \ \ \  a_{(0,+,a)} = \frac{(-3+4\alpha)p^2}{2\alpha}, \ \ \ a_{(0,+,b)} = -\frac{p^2}{2 \alpha}, \ \ \ a_{(0,+,\times)} = \frac{\sqrt{3}p^2}{2 \alpha}.
\end{equation}
In the case of QG, the coefficients read
\begin{equation} \label{QGkinetic}
\begin{split}
    a_{(2,+)} &= -p^2-c_2 p^4, \ \ \ a_{(1,-,a)} = \frac{p^2(-1+\gamma p^2)}{\alpha}, \ \ \ a_{(0,+,a)} = 2p^2(1+c_0 p^2)+\frac{3p^2(1+\beta)^2(-1+\gamma p^2 +\omega p^2)}{8 \alpha}, \\ a_{(0,+,b)} &= \frac{p^2(-3+\beta)^2(-1+\gamma p^2 + \omega p^2)}{8 \alpha}, \ \ \  a_{(0,+,\times)} = \frac{\sqrt{3}p^2 (-3-2 \beta +\beta^2)(-1+\gamma p^2 + \omega p^2)}{8 \alpha}.
\end{split}
\end{equation}
The coefficients of the kinetic term of $f(R)$-gravity can be obtained from Eq.~(\ref{QGkinetic}) by setting $c_2=0$.


\subsection{Tetrad Theories} \label{C1 Tetrad Theories}

For the decomposition of the kinetic terms of tetrad operators into spin projectors one needs the operators Eqs.~(\ref{hprojector2p})-(\ref{hprojector1mx}), which now also include the anti-symmetric basis elements. The coefficients of the kinetic term of tetrad-GR are
\begin{equation} \label{tetradGRkinetic}
\begin{split}
    a_{(2,+)} &= -p^2, \ \ \ a_{(1,-,a)} = -\frac{p^2}{\alpha}, \ \ \ a_{(0,+,a)} = \frac{2(-3 \beta^2+\alpha)p^2}{\alpha}, \ \ \ a_{(0,+,b)} = -\frac{2p^2(1-2 \beta +\beta^2)}{ \alpha}, 
    \\ a_{(0,+,\times)} &= \frac{2\sqrt{3}p^2(\beta - \beta^2)}{\alpha}, \ \ \
     a_{(1,+)} = -\frac{8}{\lambda}, \ \ \ a_{(1,-,b)} = -\frac{8}{\lambda}, \ \ \ a_{(1,-,\times)} = 0.
\end{split}
\end{equation}
For the general teleparallel action Eq.~(\ref{teleparallelaction}) one obtains the coefficients 
\begin{equation} \label{teleparallelkinetic}
\begin{split}
    a_{(2,+)} &= p^2(1+2c_1+c_2), \ \ \ a_{(1,-,a)} = \frac{p^2}{2}(-2 \alpha+2c_1 +c_2 + c_3), \ \ \ a_{(0,+,a)} = p^2(-2-6\alpha \beta^2 +2c_1 +c_2 +3c_3), \\ a_{(0,+,b)} &= -2 \alpha p^2(-1+\beta)^2, \ \ \ a_{(0,+,\times)} = -2\sqrt{3}\alpha \beta p^2 (-1+\beta), \ \ \
     a_{(1,+)} = -\frac{8}{\lambda}+p^2(2c_1-c_2), \\ a_{(1,-,b)} &= -\frac{8}{\lambda}+\frac{p^2}{2}(2c_1+c_2+c_3), \ \ \ a_{(1,-,\times)} = -\frac{p^2}{2}(2c_1+c_2+c_3).
\end{split}
\end{equation}
One can easily see that for $c_i=0$ the coefficients Eq.~(\ref{teleparallelkinetic}) reduce to Eq.~(\ref{tetradGRkinetic}), up to an additional sign in the gauge-independent parts of the coefficients arising from the relative sign between the actions Eqs.~(\ref{GRaction}) and (\ref{teleparallelaction}).


\subsection{Poincare Theories} \label{C1 Poincare Theories}

The tetrad kinetic term $A$ can again be decomposed into the spin projectors Eqs.~(\ref{hprojector2p})-(\ref{hprojector1mx}), the kinetic term $D$ of the spin connection can be decomposed into the spin projectors Eqs.~(\ref{wprojector2p})-(\ref{wprojector2m}) and the mixed kinetic terms $B$ and $C$ are both decomposed w.r.t. the mixed operators Eqs.~(\ref{Bwprojector2p})-(\ref{Bwprojector1md}). For the kinetic terms of EC-theory we get the coefficients
\begin{equation} \label{ECtetradkinetic}
\begin{split}
    a_{(2,+)} &= 0, \ \ \ a_{(1,-,a)} = -\frac{2p^2}{\alpha}, \ \ \ a_{(0,+,a)} = -\frac{12 \beta^2 p^2}{\alpha}, \\ a_{(0,+,b)} &= \frac{4p^2(-1+2\beta-\beta^2)}{\alpha}, \ \ \ a_{(0,+,\times)} = \frac{4 \sqrt{3}p^2(\beta - \beta^2)}{\alpha}, \\
     a_{(1,+)} &= 0, \ \ \ a_{(1,-,b)} = 0, \ \ \ a_{(1,-,\times)} = 0.
\end{split}
\end{equation}
\begin{equation} \label{ECmixedCkinetic}
\begin{split}
    c_{(2,+)} &= i \sqrt{2p^2}, \ \ \ c_{(0,+,a)} = -2 i \sqrt{2p^2}, \ \ \ c_{(1,+,a)} = i \sqrt{2p^2}, \\ c_{(1,+,b)} &= 0, \ \ \ c_{(1,-,a)} = -i \sqrt{2p^2}, \ \ \
     c_{(1,-,b)} = 0, \\ c_{(1,-,c)} &= i \sqrt{2p^2}, \ \ \ c_{(1,-,d)} = 0, \ \ \ c_{(0,+,b)} = 0.
\end{split}
\end{equation}
\begin{equation} \label{ECspinkinetic}
\begin{split}
    d_{(2,+)} &= -1, \ \ \ d_{(0,+)} = 2, \ \ \ d_{(2,-)} = -1, \\ d_{(0,-)} &= 2, \ \ \ d_{(1,+,a)} = 1, \ \ \
     d_{(1,+,b)} = -\frac{p^2}{\lambda}, \\ d_{(1,+,\times)} &= -\sqrt{2}, \ \ \ d_{(1,-,a)} = 1, \ \ \ d_{(1,-,b)} = -\frac{p^2}{\lambda}, \\ d_{(1,-,\times)} &= \sqrt{2},
\end{split}
\end{equation}
where $a,c,d$ denote the coefficients of the kinetic terms $A,C,D$ in Eq.~(\ref{quadraticECaction}), respectively. Due to relation Eq.~(\ref{mixedkineticrelation}), the $b$-coefficients of the term $B$ are the same as the $c$-coefficients up to an additional sign. For the Poincare gravity models parametrized in Eq.~(\ref{QPGaction}) the coefficients of the kinetic terms are
\begin{equation} \label{QPGtetradkinetic}
\begin{split}
    a_{(2,+)} &= 2p^2(2d_1+d_2), \ \ \ a_{(1,-,a)} = \frac{p^2\left(-2+\alpha(2d_1+d_2+d_3) \right)}{\alpha}, \ \ \ a_{(0,+,a)} = \frac{2p^2(-6\beta^2+\alpha(2d_1+d_2+3d_3))}{\alpha}, \\ a_{(0,+,b)} &= -\frac{4p^2(-1+\beta)^2}{\alpha}, \ \ \ a_{(0,+,\times)} = -\frac{4\sqrt{3}\beta p^2(-1+\beta)}{\alpha}, \ \ \
     a_{(1,+)} = 2p^2(2d_1-d_2), \\ a_{(1,-,b)} &= p^2(2d_1+d_2+d_3), \ \ \ a_{(1,-,\times)} = -p^2(2d_1+d_2+d_3).
\end{split}
\end{equation}
\begin{equation} \label{QPGmixedCkinetic}
\begin{split}
    c_{(2,+)} &= i \sqrt{2p^2} ( c_0 - 2 d_1 -  d_2), \ \ \ c_{(0,+,a)} =  -i \sqrt{2p^2} (2  c_0 + 2 d_1 + d_2 + 3 d_3) , \ \ \ c_{(1,+,a)} = i \sqrt{2p^2} ( c_0 + 2 d_1 - 3 d_2), \\ c_{(1,+,b)} &=  4i (2 d_1 -  d_2) \sqrt{p^2}, \ \ \ c_{(1,-,a)} =  -i \sqrt{2p^2} ( c_0 + d_3), \ \ \
     c_{(1,-,b)} =  -i \sqrt{2p^2} (2 d_1 + d_2 + d_3) , \\ c_{(1,-,c)} &=  i \sqrt{2p^2} ( c_0 + d_3), \ \ \ c_{(1,-,d)} =  i \sqrt{2p^2} (2 d_1 + d_2 + d_3), \ \ \ c_{(0,+,b)} = 0.
\end{split}
\end{equation}
\begin{equation} \label{QPGspinkinetic}
\begin{split}
    d_{(2,+)} &= -  c_0 + 2 d_1 + d_2 +  \left(c_2 +  c_3  + 4  c_4  + 2  c_5  + 4  c_6\right) p^{2}, \\ 
    d_{(0,+)} &= 2  c_0 + 2 d_1 + d_2 + 3 d_3 + \left(12c_1  + 4  c_2  + 4  c_3  + 4  c_4  + 2  c_5  + 4  c_6\right) p^{2}, \\ 
    d_{(2,-)} &= -  c_0 + 2 d_1 + d_2 + 4  \left(c_4  +  c_5\right) p^{2}, \ \ \ d_{(0,-)} = 2 \left( c_0 + 4 d_1 - 4 d_2 + \left(2  c_4  -   c_5\right) p^{2}\right), \\ d_{(1,+,a)} &=  c_0 + 6 d_1 - 5 d_2 +  \left(c_2  -   c_3  + 4  c_4  - 4  c_6\right) p^{2}, \ \ \
     d_{(1,+,b)} = 4 d_1 - 2 d_2 -  \frac{p^{2}{}}{\lambda}, \\ 
     d_{(1,+,\times)} &= - \sqrt{2} ( c_0 + 2 d_1 - 3 d_2), \ \ \ d_{(1,-,a)} =  c_0 + 2 d_1 + d_2 + 2 d_3 + 2  \left(c_2  + 4  c_4  +  c_5\right) p^{2}, \\ 
     d_{(1,-,b)} &= 2 d_1 + d_2 + d_3 -  \frac{p^{2}{}}{\lambda}, \ \ \ d_{(1,-,\times)} = \sqrt{2} ( c_0 + d_3).
\end{split}
\end{equation}
From these one can also obtain the coefficients of the kinetic terms of the models parametrized in Eq.~(\ref{QPGaction2}) by using the parameter relations Eq.~(\ref{QPGparameterrelation}) and setting $c_1=0$. 


\section{Propagator Coefficients} \label{Appendix C2}

Here we list the propagators of all models discussed in section~\ref{Gauge Theories of Gravity} in the form of spin projector coefficients for arbitrary gauge-fixing parameters. These can again be used together with the spin projectors from Appendix~\ref{Appendix B} to reconstruct the full propagators.


\subsection{Metric Theories} \label{C2 Metric Theories}

Similar to the kinetic terms, the propagators of GR, QG and $f(R)$-gravity can be decomposed in terms of the operators Eqs.~(\ref{hprojector2p})-(\ref{hprojector0px}). The propagator coefficients of GR are
\begin{equation} \label{GRpropagator}
    g_{(2,+)} = - \frac{i}{p^{2}{}}, \ \ \ g_{(1,-,a)} = - \frac{i \alpha}{p^{2}{}}, \ \ \ g_{(0,+,a)} = \frac{i}{2 p^{2}{}}, \ \ \ g_{(0,+,b)} = - \frac{i (-3 + 4 \alpha)}{2 p^{2}{}}, \ \ \ g_{(0,+,\times)} = \frac{i \sqrt{3}}{2 p^{2}{}}.
\end{equation}
For QG we have the propagator coefficients
\begin{equation} \label{QGpropagator}
\begin{split}
    g_{(2,+)} &= - \frac{i}{p^{2}{}(1 + c_{2}{} p^{2}{})}, \ \ \ g_{(1,-,a)} = \frac{i \alpha}{p^{2}{} (-1 + \gamma p^{2}{})}, \ \ \ g_{(0,+,a)} = \frac{i}{2 p^{2}{}(1 +  c_{0}{} p^{2}{})}, \\ g_{(0,+,b)} &= \frac{i }{2 (-3 + \beta)^2 p^{2}{}}\left(\frac{3 (1 + \beta)^2}{1 + c_{0}{} p^{2}{}} + \frac{16 \alpha}{-1 + \left(\gamma  + \omega \right)p^{2}}\right), \ \ \ g_{(0,+,\times)} = - \frac{i \sqrt{3} (1 + \beta)}{2 p^{2}{}(-3 + \beta)  (1 + c_{0}{} p^{2}{})}.
\end{split}
\end{equation}
From Eq.~(\ref{QGpropagator}) one can also obtain the coefficients of the $f(R)$-gravity propagator by setting $c_2=0$.


\subsection{Tetrad Theories} \label{C2 Tetrad Theories}

We decompose the propagators of all tetrad theories in terms of the operators Eqs.~(\ref{hprojector2p})-(\ref{hprojector1mx}). For tetrad-GR we obtain
\begin{equation} \label{tetradGRpropagator}
\begin{split}
    g_{(2,+)} &= - \frac{i}{p^{2}{}}, \ \ \ g_{(1,-,a)} = - \frac{i \alpha}{p^{2}{}}, \ \ \ g_{(0,+,a)} = \frac{i}{2 p^{2}{}}, \\ g_{(0,+,b)} &= - \frac{i (\alpha - 3 \beta^2)}{2 (-1 + \beta)^2 p^{2}{}}, \ \ \ g_{(0,+,\times)} = \frac{i \sqrt{3} \beta}{2\left( 1 -  \beta\right) p^{2}{}}, \\
     g_{(1,+)} &= - \frac{i\lambda}{8}  , \ \ \ g_{(1,-,b)} = - \frac{i\lambda}{8}, \ \ \ g_{(1,-,\times)} = 0.
\end{split}
\end{equation}
The first five coefficients, i.e. those corresponding to the symmetric spin projectors, agree with the propagator coefficients of GR Eq.~(\ref{GRpropagator}) after setting $\beta=\frac{1}{2}$, while the anti-symmetric coefficients are either pure gauge or vanishing. For tetrad-QG, the symmetric coefficients agree with those of metric-QG in Eq.~(\ref{QGpropagator}), while the anti-symmetric coefficients are the same as in tetrad-GR Eq.~(\ref{tetradGRpropagator}). A similar statement also holds for tetrad-$f(R)$-gravity. In the case of the teleparallel models, the propagator coefficients of teleparallel gravity are
\begin{equation} \label{teleparallelpropagator}
\begin{split}
    g_{(2,+)} &= \frac{i}{p^{2}{}(1 + 2 c_{1}{} + c_{2}{}) }, \ \ \ g_{(1,-,a)} = - \frac{i \alpha (-16 + \left(2 c_{1}{}   + c_{2}{}   + c_{3}{} \right)\lambda p^{2})}{p^{2}{} \bigl(-16 + 8 \alpha (2 c_{1}{} + c_{2}{} + c_{3}{}) + \left(2 c_{1}{}   + c_{2}{}  + c_{3}{} \right)\lambda p^{2}{}\bigr)}, \\ g_{(0,+,a)} &= \frac{i}{p^{2}{}(-2 + 2 c_{1}{} + c_{2}{} + 3 c_{3}{}) }, \ \ \ g_{(0,+,b)} = - \frac{i \bigl(-6 \beta^2 + \alpha (-2 + 2 c_{1}{} + c_{2}{} + 3 c_{3}{})\bigr)}{2 p^{2}{}(-1 + \beta)^2 (-2 + 2 c_{1}{} + c_{2}{} + 3 c_{3}{}) }, \\ g_{(0,+,\times)} &= - \frac{i \sqrt{3} \beta}{p^{2}{}(-1 + \beta) (-2 + 2 c_{1}{} + c_{2}{} + 3 c_{3}{}) }, \ \ \
     g_{(1,+)} = - \frac{i \lambda}{8 - \left(2 c_{1}{}   - c_{2}{} \right)\lambda p^{2}{}}, \\ g_{(1,-,b)} &= - \frac{i \bigl(-2 + \alpha (2 c_{1}{} + c_{2}{} + c_{3}{})\bigr) \lambda}{-16 + 8 \alpha (2 c_{1}{} + c_{2}{} + c_{3}{}) + \left(2 c_{1}{}   + c_{2}{}   + c_{3}{} \right)\lambda p^{2}{}}, \\ g_{(1,-,\times)} &= - \frac{i \alpha (2 c_{1}{} + c_{2}{} + c_{3}{}) \lambda}{-16 + 8 \alpha (2 c_{1}{} + c_{2}{} + c_{3}{}) + \left(2 c_{1}{}   + c_{2}{}   + c_{3}{}\right) \lambda p^{2}{}}.
\end{split}
\end{equation}
From this one can also obtain the propagator coefficients of TEGR by setting $c_i=0$. One finds that this precisely reproduces the propagator of tetrad-GR Eq.~(\ref{tetradGRpropagator}), apart from an additional sign in the gauge-independent parts of the coefficients arising from the sign difference between the actions Eqs.~(\ref{TEGRaction}) and (\ref{GRaction}). $f(\mathcal{T})$-gravity also has the propagator coefficients Eq.~(\ref{tetradGRpropagator}). For TEQG and TE$f(R)$-gravity we again find perfect agreement with the propagators of tetrad-QG and tetrad-$f(R)$-gravity. 


\subsection{Poincare Theories} \label{C2 Poincare Theories}

The propagators of EC-theory can be decomposed in the same way as the kinetic terms, namely via Eqs.~(\ref{hprojector2p})-(\ref{hprojector1mx}) for the tetrad propagator, Eqs.~(\ref{wprojector2p})-(\ref{wprojector2m}) for the spin connection propagator and Eqs.~(\ref{Bwprojector2p})-(\ref{Bwprojector1md}) for the mixed propagator. Due to the relation Eq.~(\ref{mixedpropagatorrelation}) the coefficients of the $B-\omega$-propagators can be obtained from those of the $\omega-B$-propagators by changing the sign. The propagator coefficients of EC-theory are 
\begin{equation} \label{ECtetradpropagator}
\begin{split}
    g^{BB}_{(2,+)} &= \frac{i}{2 p^{2}{}}, \ \ \ g^{BB}_{(1,-,a)} = - \frac{i \alpha}{2 p^{2}{}}, \ \ \ g^{BB}_{(0,+,a)} = - \frac{i}{4 p^{2}{}}, \\ g^{BB}_{(0,+,b)} &= - \frac{i (\alpha + 3 \beta^2)}{4 (-1 + \beta)^2 p^{2}{}}, \ \ \ g^{BB}_{(0,+,\times)} = \frac{i \sqrt{3} \beta}{4 (-1 + \beta) p^{2}{}}, \\
     g^{BB}_{(1,+)} &= - \frac{i (2 \lambda + p^{2}{})}{2 p^{4}{}}, \ \ \ g^{BB}_{(1,-,b)} = - \frac{i (2 \lambda + \left(1 + \alpha\right) p^{2})}{2 p^{4}{}}, \ \ \ g^{BB}_{(1,-,\times)} = - \frac{i \alpha}{2 p^{2}{}},
\end{split}
\end{equation}
\begin{equation} \label{ECmixedWBpropagator}
\begin{split}
    g^{\omega B}_{(2,+)} &= - \frac{1}{\sqrt{2p^2}}, \ \ \ g^{\omega B}_{(0,+,a)} = \frac{1}{2 \sqrt{2p^2}}, \ \ \ g^{\omega B}_{(1,+,a)} = - \frac{1}{\sqrt{2p^2}}, \\ g^{\omega B}_{(1,+,b)} &= - \frac{2 \lambda}{p^{3}{}}, \ \ \ g^{\omega B}_{(1,-,a)} = 0, \ \ \
     g^{\omega B}_{(1,-,b)} = 0, \ \ \ g^{\omega B}_{(1,-,c)} = - \frac{1}{\sqrt{2p^2}}, \\ g^{\omega B}_{(1,-,d)} &= - \frac{\sqrt{2} \lambda}{p^{3}{}}, \ \ \ g^{\omega B}_{(0,+,b)} = \frac{\sqrt{3} \beta}{2 \sqrt{2p^2} (-1 + \beta)},
\end{split}
\end{equation}
\begin{equation} \label{ECspinpropagator}
\begin{split}
    g^{\omega \omega}_{(2,+)} &= 0, \ \ \ g^{\omega \omega}_{(0,+)} = 0, \ \ \ g^{\omega \omega}_{(2,-)} = -i, \\ g^{\omega \omega}_{(0,-)} &= \frac{i}{2}, \ \ \ g^{\omega \omega}_{(1,+,a)} = 0, \ \ \
     g^{\omega \omega}_{(1,+,b)} = -\frac{i \lambda}{p^2}, \\ g^{\omega \omega}_{(1,+,\times)} &= 0, \ \ \ g^{\omega \omega}_{(1,-,a)} = 0, \ \ \ g^{\omega \omega}_{(1,-,b)} = -\frac{i \lambda}{p^2}, \\ g^{\omega \omega}_{(1,-,\times)} &= 0.
\end{split}
\end{equation}
For EC+-theory we obtain the coefficients
\begin{equation} \label{EC+tetradpropagator}
\begin{split}
    g^{BB}_{(2,+)} &= \frac{i}{2 p^{2}{}}, \ \ \ g^{BB}_{(1,-,a)} = - \frac{i \alpha}{2 p^{2}{}}, \ \ \ g^{BB}_{(0,+,a)} = - \frac{i}{4 p^{2}{}}, \\ g^{BB}_{(0,+,b)} &= - \frac{i (\alpha + 3 \beta^2)}{4 (-1 + \beta)^2 p^{2}{}}, \ \ \ g^{BB}_{(0,+,\times)} = \frac{i \sqrt{3} \beta}{4 (-1 + \beta) p^{2}{}}, \\
     g^{BB}_{(1,+)} &= - \frac{i \bigl(2 \lambda + \frac{(1 + 6 d_{1}{} - 5 d_{2}{}) p^{2}{}}{1 - 8 d_{1}{}^2 - 5 d_{2}{} + 4 d_{2}{}^2 + d_{1}{} (2 + 4 d_{2}{})}\bigr)}{2 p^{4}}, \\ g^{BB}_{(1,-,b)} &= - \frac{i \bigl(2 \lambda + \alpha p^{2}{} -  \frac{2 (1 + 2 d_{1}{} + d_{2}{} + 2 d_{3}{}) p^{2}{}}{(-1 + 2 d_{1}{} + d_{2}{}) (2 + 2 d_{1}{} + d_{2}{} + 3 d_{3}{})}\bigr)}{2 p^{4}}, \\ g^{BB}_{(1,-,\times)} &= - \frac{i \alpha}{2 p^{2}{}},
\end{split}
\end{equation}
\begin{equation} \label{EC+mixedWBpropagator}
\begin{split}
    g^{\omega B}_{(2,+)} &= - \frac{1}{\sqrt{2p^2}}, \ \ \ g^{\omega B}_{(0,+,a)} = \frac{1}{2 \sqrt{2p^2}}, \ \ \ g^{\omega B}_{(1,+,a)} = \frac{1 + 2 d_{1}{} - 3 d_{2}{}}{\sqrt{2p^2} \bigl(-1 + 8 d_{1}{}^2 + 5 d_{2}{} - 4 d_{2}{}^2 - 2 d_{1}{} (1 + 2 d_{2}{})\bigr)}, \\ g^{\omega B}_{(1,+,b)} &= - \frac{2 \lambda}{p^{3}{}}, \ \ \ g^{\omega B}_{(1,-,a)} = 0, \ \ \
     g^{\omega B}_{(1,-,b)} = 0, \ \ \ g^{\omega B}_{(1,-,c)} = \frac{\sqrt{2} (1 + d_{3}{})}{(-1 + 2 d_{1}{} + d_{2}{}) (2 + 2 d_{1}{} + d_{2}{} + 3 d_{3}{})\sqrt{p^2}}, \\ g^{\omega B}_{(1,-,d)} &= - \frac{\sqrt{2} \lambda}{p^{3}{}}, \ \ \ g^{\omega B}_{(0,+,b)} = \frac{\sqrt{3} \beta}{2 \sqrt{2p^2} (-1 + \beta)},
\end{split}
\end{equation}
\begin{equation} \label{EC+spinpropagator}
\begin{split}
    g^{\omega \omega}_{(2,+)} &= \frac{i}{-1 + 2 d_{1}{} + d_{2}{}}, \ \ \ g^{\omega \omega}_{(0,+)} = \frac{i}{2 + 8 d_{1}{} - 8 d_{2}{}}, \ \ \ g^{\omega \omega}_{(2,-)} = \frac{i (2 d_{1}{} -  d_{2}{})}{(1 + 4 d_{1}{} - 4 d_{2}{}) (-1 + 2 d_{1}{} + d_{2}{})}, \\ g^{\omega \omega}_{(0,-)} &= - \frac{i \lambda}{p^{2}{}}, \ \ \ g^{\omega \omega}_{(1,+,a)} = 0, \ \ \
     g^{\omega \omega}_{(1,+,b)} = \frac{i (2 d_{1}{} + d_{2}{} + d_{3}{})}{(-1 + 2 d_{1}{} + d_{2}{}) (2 + 2 d_{1}{} + d_{2}{} + 3 d_{3}{})}, \ \ \ g^{\omega \omega}_{(1,+,\times)} = - \frac{i \lambda}{p^{2}{}}, \\ g^{\omega \omega}_{(1,-,a)} &= 0, \ \ \ g^{\omega \omega}_{(1,-,b)} = \frac{i (2 d_{1}{} + d_{2}{})}{-1 + 2 d_{1}{} + d_{2}{}}, \ \ \ g^{\omega \omega}_{(1,-,\times)} = - \frac{i (2 d_{1}{} + d_{2}{} + 3 d_{3}{})}{2 (2 + 2 d_{1}{} + d_{2}{} + 3 d_{3}{})}.
\end{split}
\end{equation}
For $f(R,\mathcal{T})$-gravity we get
\begin{equation} \label{fRTtetradpropagator}
\begin{split}
    g^{BB}_{(2,+)} &= \frac{i}{2 p^{2}{}}, \ \ \ g^{BB}_{(1,-,a)} = - \frac{i \alpha}{2 p^{2}{}}, \ \ \ g^{BB}_{(0,+,a)} = \frac{i (-1 + c_{7}{} - 6 c_{1}{} p^{2}{})}{4 \bigl(p^{2}{} + c_{7}{} p^{2}{} (-1 + 6 c_{1}{} p^{2}{})\bigr)}, \\ g^{BB}_{(0,+,b)} &= - \frac{i \bigl(\alpha - 3 \beta^2 (-1 + c_{7}{} - 6 c_{1}{} p^{2}{}) + \alpha c_{7}{} (-1 + 6 c_{1}{} p^{2}{})\bigr)}{4 (-1 + \beta)^2 \bigl(p^{2}{} + c_{7}{} p^{2}{} (-1 + 6 c_{1}{} p^{2}{})\bigr)}, \\ g^{BB}_{(0,+,\times)} &= \frac{i \sqrt{3} \beta (1 -  c_{7}{} + 6 c_{1}{} p^{2}{})}{4 (-1 + \beta) p^{2}{} \bigl(1 + c_{7}{} (-1 + 6 c_{1}{} p^{2}{})\bigr)}, \ \ \
     g^{BB}_{(1,+)} = - \frac{i (2 \lambda -  \frac{p^{2}{}}{-1 + c_{7}{}})}{2 p^{4}}, \\ g^{BB}_{(1,-,b)} &= - \frac{i \Bigl(2 (-1 + c_{7}{}) \lambda + \bigl(-1 + \alpha (-1 + c_{7}{})\bigr) p^{2}{}\Bigr)}{2 (-1 + c_{7}{}) p^{4}}, \ \ \ g^{BB}_{(1,-,\times)} = - \frac{i \alpha}{2 p^{2}{}},
\end{split}
\end{equation}
\begin{equation} \label{fRTmixedWBpropagator}
\begin{split}
    g^{\omega B}_{(2,+)} &= - \frac{1}{\sqrt{2p^2}}, \ \ \ g^{\omega B}_{(0,+,a)} = \frac{1 -  c_{7}{}}{2 \sqrt{2p^2} \bigl(1 + c_{7}{} (-1 + 6 c_{1}{} p^{2}{})\bigr)}, \ \ \ g^{\omega B}_{(1,+,a)} = \frac{1}{\sqrt{2p^2} (-1 + c_{7}{})}, \\ g^{\omega B}_{(1,+,b)} &= - \frac{2 \lambda}{p^{3}{}}, \ \ \ g^{\omega B}_{(1,-,a)} = 0, \ \ \
     g^{\omega B}_{(1,-,b)} = 0, \ \ \ g^{\omega B}_{(1,-,c)} = \frac{1}{\sqrt{2p^2} (-1 + c_{7}{})}, \\ g^{\omega B}_{(1,-,d)} &= - \frac{\sqrt{2} \lambda}{p^{3}{}}, \ \ \ g^{\omega B}_{(0,+,b)} = - \frac{\sqrt{3} \beta (-1 + c_{7}{})}{2 \sqrt{2p^2} (-1 + \beta) \bigl(1 + c_{7}{} (-1 + 6 c_{1}{} p^{2}{})\bigr)},
\end{split}
\end{equation}
\begin{equation} \label{fRTspinpropagator}
\begin{split}
    g^{\omega \omega}_{(2,+)} &= \frac{i}{-1 + c_{7}{}}, \ \ \ g^{\omega \omega}_{(0,+)} = \frac{i}{2 - 2 c_{7}{}}, \ \ \ g^{\omega \omega}_{(2,-)} = 0, \\ g^{\omega \omega}_{(0,-)} &= - \frac{i \lambda}{p^{2}{}}, \ \ \ g^{\omega \omega}_{(1,+,a)} = 0, \ \ \
     g^{\omega \omega}_{(1,+,b)} = 0, \ \ \ g^{\omega \omega}_{(1,+,\times)} = - \frac{i \lambda}{p^{2}{}}, \\ g^{\omega \omega}_{(1,-,a)} &= 0, \ \ \ g^{\omega \omega}_{(1,-,b)} = \frac{i c_{7}{}}{-1 + c_{7}{}}, \ \ \ g^{\omega \omega}_{(1,-,\times)} = \frac{i c_{7}{}}{2 - 2 c_{7}{} + 12 c_{1}{} c_{7}{} p^{2}{}}.
\end{split}
\end{equation}
The VdH-model has the propagator coefficients
\begin{equation} \label{VdHtetradpropagator}
\begin{split}
    g^{BB}_{(2,+)} &= - \frac{i (-1 + 4 c_{4}{} p^{2}{})}{8 c_{4}{} p^{4}}, \ \ \ g^{BB}_{(1,-,a)} = - \frac{i \alpha}{2 p^{2}{}}, \ \ \ g^{BB}_{(0,+,a)} = \frac{i (1 + 2 c_{4}{} p^{2}{})}{8 c_{4}{} p^{4}}, \\ g^{BB}_{(0,+,b)} &= \frac{i \bigl(-2 \alpha c_{4}{} p^{2}{} + \beta^2 (3 + 6 c_{4}{} p^{2}{})\bigr)}{8 (-1 + \beta)^2 c_{4}{} p^{4}}, \ \ \ g^{BB}_{(0,+,\times)} = - \frac{i \sqrt{3} \beta (1 + 2 c_{4}{} p^{2}{})}{8 (-1 + \beta) c_{4}{} p^{4}}, \\
     g^{BB}_{(1,+)} &= - \frac{i \bigl(p^{2}{} (-3 + 4 c_{4}{} p^{2}{}) + \lambda (-4 + 8 c_{4}{} p^{2}{})\bigr)}{4 p^{4} (-1 + 2 c_{4}{} p^{2}{})}, \ \ \ g^{BB}_{(1,-,b)} = - \frac{i \bigl(2 \lambda + p^{2}{} (1 + \alpha + 4 c_{4}{} p^{2}{})\bigr)}{2 p^{4}}, \\ g^{BB}_{(1,-,\times)} &= - \frac{i \alpha}{2 p^{2}{}},
\end{split}
\end{equation}
\begin{equation} \label{VdHmixedWBpropagator}
\begin{split}
    g^{\omega B}_{(2,+)} &= - \frac{1}{4 \sqrt{2} c_{4}{} p^{3}{}}, \ \ \ g^{\omega B}_{(0,+,a)} = - \frac{1}{4 \sqrt{2} c_{4}{} p^{3}{}}, \ \ \ g^{\omega B}_{(1,+,a)} = - \frac{1}{\sqrt{2p^2} (2 - 4 c_{4}{} p^{2}{})}, \\ g^{\omega B}_{(1,+,b)} &= - \frac{2 \lambda}{p^{3}{}}, \ \ \ g^{\omega B}_{(1,-,a)} = 0, \ \ \
     g^{\omega B}_{(1,-,b)} = 0, \ \ \ g^{\omega B}_{(1,-,c)} = - \frac{1}{\sqrt{2p^2}}, \\ g^{\omega B}_{(1,-,d)} &= - \frac{\sqrt{2} \lambda}{p^{3}{}}, \ \ \ g^{\omega B}_{(0,+,b)} = \frac{\sqrt{3} \beta}{\sqrt{2p^2} (4 c_{4}{} p^{2}{} - 4 \beta c_{4}{} p^{2}{})},
\end{split}
\end{equation}
\begin{equation} \label{VdHspinpropagator}
\begin{split}
    g^{\omega \omega}_{(2,+)} &= \frac{i}{-1 + 4 c_{4}{} p^{2}{}}, \ g^{\omega \omega}_{(0,+)} = \frac{i}{4 (-1 + c_{4}{} p^{2}{})}, \ g^{\omega \omega}_{(2,-)} = \frac{i}{-2 + 4 c_{4}{} p^{2}{}}, \\ g^{\omega \omega}_{(0,-)} &= - \frac{i \lambda}{p^{2}{}}, \ g^{\omega \omega}_{(1,+,a)} = 0, \
     g^{\omega \omega}_{(1,+,b)} = 0, \ \ \ g^{\omega \omega}_{(1,+,\times)} = - \frac{i \lambda}{p^{2}{}}, \\ g^{\omega \omega}_{(1,-,a)} &= 0, \ \ \ g^{\omega \omega}_{(1,-,b)} = \frac{i}{4 c_{4}{} p^{2}{}}, \ \ \ g^{\omega \omega}_{(1,-,\times)} = \frac{i}{4 c_{4}{} p^{2}{}}.
\end{split}
\end{equation}
For the QCV-model the coefficients are
\begin{equation} \label{CVQGtetradpropagator}
\begin{split}
    g^{BB}_{(2,+)} &= - \frac{i (-1 + \left(c_{2}{}  + c_{3}{}  + 4 c_{4}{}  + 2 c_{5}{}\right) p^{2}{})}{2 p^{2}{} (1 + \left(c_{2}{}  + c_{3}{}  + 4 c_{4}{}  + 2 c_{5}{}\right) p^{2}{})}, \ \ \ g^{BB}_{(1,-,a)} = - \frac{i \alpha}{2 p^{2}{}}, \\ g^{BB}_{(0,+,a)} &= \frac{i (1 + \left(2 c_{2}{}  + 2 c_{3}{}  + 2 c_{4}{}  + c_{5}{} \right)p^{2}{})}{4 p^{2}{} (-1 + \left(2 c_{2}{}  + 2 c_{3}{}  + 2 c_{4}{}  + c_{5}{}\right) p^{2}{})}, \\ g^{BB}_{(0,+,b)} &= - \frac{i \bigl(\alpha -  \frac{3 \beta^2 (1 + \left(2 c_{2}{}  + 2 c_{3}{}  + 2 c_{4}{}  + c_{5}{}\right) p^{2}{})}{-1 + \left(2 c_{2}{}  + 2 c_{3}{}  + 2 c_{4}{}  + c_{5}{}\right) p^{2}{}}\bigr)}{4 (-1 + \beta)^2 p^{2}{}}, \\ g^{BB}_{(0,+,\times)} &= - \frac{i \sqrt{3} \beta (1 + \left(2 c_{2}{}  + 2 c_{3}{}  + 2 c_{4}{}  + c_{5}{}\right) p^{2}{})}{4 (-1 + \beta) p^{2}{} (-1 + \left(2 c_{2}{}  + 2 c_{3}{}  + 2 c_{4}{}  + c_{5}{}\right) p^{2}{})}, \\
     g^{BB}_{(1,+)} &= \frac{i \bigl(-4 \lambda + p^{2}{} (-1 + \left(c_{3}{}  + c_{5}{}\right) p^{2}{})\bigr)}{4 p^{4}{}}, \\ g^{BB}_{(1,-,b)} &= - \frac{i \bigl(8 \lambda + p^{2}{} (2 + 4 \alpha + \left(2 c_{2}{}  + 4 c_{4}{}  + c_{5}{}\right) p^{2}{})\bigr)}{8 p^{4}{}}, \ \ \ g^{BB}_{(1,-,\times)} = - \frac{i \alpha}{2 p^{2}{}},
\end{split}
\end{equation}
\begin{equation} \label{CVQGmixedWBpropagator}
\begin{split}
    g^{\omega B}_{(2,+)} &= - \frac{1}{\sqrt{2p^2} (1 + \left(c_{2}{}  + c_{3}{}  + 4 c_{4}{}  + 2 c_{5}{}\right) p^{2}{})}, \\ g^{\omega B}_{(0,+,a)} &= - \frac{1}{2 \sqrt{2p^2} (-1 + \left(2 c_{2}{}  + 2 c_{3}{}  + 2 c_{4}{}  + c_{5}{}\right) p^{2}{})}, \\ g^{\omega B}_{(1,+,a)} &= - \frac{1}{2 \sqrt{2p^2}}, \ \ \ g^{\omega B}_{(1,+,b)} = - \frac{2 \lambda}{p^{3}{}}, \ \ \ g^{\omega B}_{(1,-,a)} = 0, \\
     g^{\omega B}_{(1,-,b)} &= 0, \ \ \ g^{\omega B}_{(1,-,c)} = - \frac{1}{2 \sqrt{2p^2}}, \ \ \ g^{\omega B}_{(1,-,d)} = - \frac{\sqrt{2} \lambda}{p^{3}{}}, \\ g^{\omega B}_{(0,+,b)} &= - \frac{\sqrt{3} \beta}{2 \sqrt{2p^2} (-1 + \beta) (-1 + \left(2 c_{2}{}  + 2 c_{3}{}  + 2 c_{4}{}  + c_{5}{}\right) p^{2}{})},
\end{split}
\end{equation}
\begin{equation} \label{CVQGspinpropagator}
\begin{split}
    g^{\omega \omega}_{(2,+)} &= \frac{i}{-2 + \left(4 c_{4}{}  + c_{5}{}\right) p^{2}{}}, \ \ \ g^{\omega \omega}_{(0,+)} = \frac{i}{4 + \left(4 c_{4}{}  - 2 c_{5}{} \right)p^{2}{}}, \ \ \ g^{\omega \omega}_{(2,-)} = 0, \\ g^{\omega \omega}_{(0,-)} &= - \frac{i \lambda}{p^{2}{}}, \ g^{\omega \omega}_{(1,+,a)} = 0, \
     g^{\omega \omega}_{(1,+,b)} = 0, \ \ \ g^{\omega \omega}_{(1,+,\times)} = - \frac{i \lambda}{p^{2}{}}, \ \ \ g^{\omega \omega}_{(1,-,a)} = 0, \\ g^{\omega \omega}_{(1,-,b)} &= \frac{i}{2 (1 + \left(c_{2}{}  + c_{3}{}  + 4 c_{4}{}  + 2 c_{5}{} \right)p^{2}{})}, \ \ \ g^{\omega \omega}_{(1,-,\times)} = \frac{i}{4 (-1 + \left(2 c_{2}{}  + 2 c_{3}{}  + 2 c_{4}{}  + c_{5}{}\right) p^{2}{})}.
\end{split}
\end{equation}
The Neville-model has the same tetrad propagator Eq.~(\ref{ECtetradpropagator}) and mixed propagator Eq.~(\ref{ECmixedWBpropagator}) as EC-theory, while the spin connection propagator coefficients are
\begin{equation} \label{Nevillespinpropagator}
\begin{split}
    g^{\omega \omega}_{(2,+)} &= -i, \ \ \ g^{\omega \omega}_{(0,+)} = \frac{i}{2 + 2 \tilde{c}_{5}{} p^{2}{}}, \ \ \ g^{\omega \omega}_{(2,-)} = 0, \\ g^{\omega \omega}_{(0,-)} &= - \frac{i \lambda}{p^{2}{}}, \ \ \ g^{\omega \omega}_{(1,+,a)} = 0, \ \ \
     g^{\omega \omega}_{(1,+,b)} = 0, \\ g^{\omega \omega}_{(1,+,\times)} &= - \frac{i \lambda}{p^{2}{}}, \ \ \ g^{\omega \omega}_{(1,-,a)} = 0, \ \ \ g^{\omega \omega}_{(1,-,b)} = 0, \\ g^{\omega \omega}_{(1,-,\times)} &= 0.
\end{split}
\end{equation}
For the type-I ghost-free model of~\cite{Sezgin:1979zf} the propagator coefficients are
\begin{equation} \label{typeItetradpropagator}
\begin{split}
    g^{BB}_{(2,+)} &= \frac{i}{2 p^{2}{}}, \ \ \ g^{BB}_{(1,-,a)} = - \frac{i \alpha}{2 p^{2}{}}, \ \ \ g^{BB}_{(0,+,a)} = - \frac{i}{4 p^{2}{}}, 
    \\ g^{BB}_{(0,+,b)} &= - \frac{i (\alpha + 3 \beta^2)}{4 (-1 + \beta)^2 p^{2}{}}, \ \ \ g^{BB}_{(0,+,\times)} = \frac{i \sqrt{3} \beta}{4 (-1 + \beta) p^{2}{}}, 
    \\ g^{BB}_{(1,+)} &= - \frac{i \bigl(2 \tilde{d}_{1}{}^2 \lambda -  \tilde{d}_{1}{} p^{2}{} + 2 (\tilde{c}_{3}{} + 2 \tilde{c}_{4}{}) p^{4}\bigr)}{2 \tilde{d}_{1}{}^2 p^{4}}, 
    \\ g^{BB}_{(1,-,b)} &= -\frac{1}{2 p^{4} \bigl(3 \tilde{d}_{1}{} \tilde{d}_{3}{} + 2 (\tilde{c}_{3}{} + \tilde{c}_{4}{})(\tilde{d}_{1}{}  +  \tilde{d}_{3}{} ) p^{2}{}\bigr)} \bigg(i \bigl(-6 (\tilde{c}_{3}{} + \tilde{c}_{4}{}) p^{4} + 3 \tilde{d}_{1}{} \tilde{d}_{3}{} (2 \lambda + \alpha p^{2}{}) \\ +& 2 \tilde{d}_{3}{} p^{2}{} (-2 + 2 \tilde{c}_{3}{} \lambda + 2 \tilde{c}_{4}{} \lambda + \alpha \left(\tilde{c}_{3}{}  +  \tilde{c}_{4}{} \right)p^{2}{}) + \tilde{d}_{1}{} p^{2}{} (-1 + 4 \tilde{c}_{3}{} \lambda + 4 \tilde{c}_{4}{} \lambda + 2 \alpha \left(\tilde{c}_{3}{} +  \tilde{c}_{4}{} \right)p^{2}{})\bigr) \bigg) ,
    \\ g^{BB}_{(1,-,\times)} &= - \frac{i \alpha}{2 p^{2}{}},
\end{split}
\end{equation}
\begin{equation} \label{typeImixedWBpropagator}
\begin{split}
    g^{\omega B}_{(2,+)} &= - \frac{1}{\sqrt{2p^2}}, \ \ \ g^{\omega B}_{(0,+,a)} = \frac{1}{2 \sqrt{2p^2}}, \ \ \ g^{\omega B}_{(1,+,a)} = \frac{1}{\sqrt{2p^2} \tilde{d}_{1}{}}, \\ g^{\omega B}_{(1,+,b)} &= - \frac{2 \lambda}{p^{3}{}}, \ \ \ g^{\omega B}_{(1,-,a)} = 0, \ \ \
     g^{\omega B}_{(1,-,b)} = 0, \\ g^{\omega B}_{(1,-,c)} &= - \frac{\tilde{d}_{1}{} - 2 \tilde{d}_{3}{}}{\sqrt{2p^2} \bigl(3 \tilde{d}_{1}{} \tilde{d}_{3}{} + 2 (\tilde{c}_{3}{} + \tilde{c}_{4}{})( \tilde{d}_{1}{} + \tilde{d}_{3}{} )p^{2}{}\bigr)}, \\ g^{\omega B}_{(1,-,d)} &= - \frac{\sqrt{2} \lambda}{p^{3}{}}, \ \ \ g^{\omega B}_{(0,+,b)} = \frac{\sqrt{3} \beta}{2 \sqrt{2p^2} (-1 + \beta)},
\end{split}
\end{equation}
\begin{equation} \label{typeIspinpropagator}
\begin{split}
    g^{\omega \omega}_{(2,+)} &= \frac{i}{\tilde{d}_{1}{} + 2 \tilde{c}_{4}{} p^{2}{}}, \ \ \ g^{\omega \omega}_{(0,+)} = - \frac{i}{2 \tilde{d}_{1}{}}, \ \ \ g^{\omega \omega}_{(2,-)} = 0, \ \ \ g^{\omega \omega}_{(0,-)} = - \frac{i \lambda}{p^{2}{}}, \\ g^{\omega \omega}_{(1,+,a)} &= 0, \ \ \
     g^{\omega \omega}_{(1,+,b)} = \frac{i (\tilde{d}_{1}{} + \tilde{d}_{3}{})}{3 \tilde{d}_{1}{} \tilde{d}_{3}{} + 2 (\tilde{c}_{3}{} + \tilde{c}_{4}{}) (\tilde{d}_{1}{} + \tilde{d}_{3}{})p^{2}{}}, \\ g^{\omega \omega}_{(1,+,\times)} &= - \frac{i \lambda}{p^{2}{}}, \ \ \ g^{\omega \omega}_{(1,-,a)} = 0, \ \ \ g^{\omega \omega}_{(1,-,b)} = \frac{i (1 + \tilde{d}_{1}{})}{\tilde{d}_{1}{}}, \ \ \  g^{\omega \omega}_{(1,-,\times)} = - \frac{i (-1 + \tilde{d}_{3}{})}{2 \tilde{d}_{3}{}}.
\end{split}
\end{equation}
The type-II model has the propagator coefficients
\begin{equation} \label{typeIItetradpropagator}
\begin{split}
    g^{BB}_{(2,+)} &= -i \tilde{c}_{2}{} + \frac{1}{2}i \left(4 \tilde{c}_{6}{} + \frac{1}{p^{2}{}}\right), \ \ \ g^{BB}_{(1,-,a)} = - \frac{i \alpha}{2 p^{2}{}}, \ \ \ g^{BB}_{(0,+,a)} = - \frac{i (1 + 2\left(2 \tilde{c}_{2}{}  -  \tilde{c}_{6}{} \right)p^{2}{})}{4 p^{2}{}}, \\ g^{BB}_{(0,+,b)} &= - \frac{i \bigl(\alpha + 3 \beta^2 (1 + 2\left(2 \tilde{c}_{2}{}  -  \tilde{c}_{6}{}\right) p^{2}{})\bigr)}{4 (-1 + \beta)^2 p^{2}{}}, \ \ \ g^{BB}_{(0,+,\times)} = \frac{i \sqrt{3} \beta (1 + 2\left(2 \tilde{c}_{2}{}  -  \tilde{c}_{6}{}\right) p^{2}{})}{4 (-1 + \beta) p^{2}{}}, \\
     g^{BB}_{(1,+)} &= \frac{i \Bigl(p^{2}{} (1 + 4 \tilde{c}_{2}{} \lambda - 8 \tilde{c}_{6}{} \lambda + 6\left(\tilde{c}_{2}{}  - 2 \tilde{c}_{6}{}\right) p^{2}{}) - 2 \tilde{d}_{2}{} \bigl(2 p^{2}{} + \lambda (3 + 2\left(\tilde{c}_{2}{}  - 2 \tilde{c}_{6}{} \right)p^{2}{})\bigr)\Bigr)}{2 p^{4} \bigl(-2 (\tilde{c}_{2}{} - 2 \tilde{c}_{6}{}) p^{2}{} + \tilde{d}_{2}{} (3 + 2\left(\tilde{c}_{2}{}  - 2 \tilde{c}_{6}{} \right)p^{2}{})\bigr)}, \\ g^{BB}_{(1,-,b)} &= - \frac{i (2 \lambda + \left(1 + \alpha\right) p^{2}{})}{2 p^{4}}, \ \ \ g^{BB}_{(1,-,\times)} = - \frac{i \alpha}{2 p^{2}{}},
\end{split}
\end{equation}
\begin{equation} \label{typeIImixedWBpropagator}
\begin{split}
    g^{\omega B}_{(2,+)} &= - \frac{1}{\sqrt{2p^2}}, \ \ \ g^{\omega B}_{(0,+,a)} = \frac{1}{2 \sqrt{2p^2}}, \ \ \ g^{\omega B}_{(1,+,a)} = - \frac{1 + 2 \tilde{d}_{2}{}}{\sqrt{2p^2} \bigl(-2 (\tilde{c}_{2}{} - 2 \tilde{c}_{6}{}) p^{2}{} + \tilde{d}_{2}{} (3 + 2 \left(\tilde{c}_{2}{}  - 2 \tilde{c}_{6}{}\right) p^{2}{})\bigr)}, \\ g^{\omega B}_{(1,+,b)} &= - \frac{2 \lambda}{p^{3}{}}, \ \ \ g^{\omega B}_{(1,-,a)} = 0, \ \ \
     g^{\omega B}_{(1,-,b)} = 0, \ \ \ g^{\omega B}_{(1,-,c)} = - \frac{1}{\sqrt{2p^2}}, \ \ \ g^{\omega B}_{(1,-,d)} = - \frac{\sqrt{2} \lambda}{p^{3}{}}, \\ g^{\omega B}_{(0,+,b)} &= \frac{\sqrt{3} \beta}{2 \sqrt{2p^2} (-1 + \beta)},
\end{split}
\end{equation}
\begin{equation} \label{typeIIspinpropagator}
\begin{split}
    g^{\omega \omega}_{(2,+)} &= -i, \ \ \ g^{\omega \omega}_{(0,+)} = \frac{i}{2 (\tilde{d}_{2}{} + \tilde{c}_{5}{} p^{2}{})}, \ \ \ g^{\omega \omega}_{(2,-)} = - \frac{i (-1 + \tilde{d}_{2}{})}{-2 (\tilde{c}_{2}{} - 2 \tilde{c}_{6}{}) p^{2}{} + \tilde{d}_{2}{} (3 + 2 \left(\tilde{c}_{2}{}  - 2 \tilde{c}_{6}{}\right) p^{2}{})}, \\ g^{\omega \omega}_{(0,-)} &= - \frac{i \lambda}{p^{2}{}}, \ \ \ g^{\omega \omega}_{(1,+,a)} = 0, \ \ \
     g^{\omega \omega}_{(1,+,b)} = 0, \ \ \ g^{\omega \omega}_{(1,+,\times)} = - \frac{i \lambda}{p^{2}{}}, \ \ \ g^{\omega \omega}_{(1,-,a)} = 0, \ \ \ g^{\omega \omega}_{(1,-,b)} = 0, \ \ \ g^{\omega \omega}_{(1,-,\times)} = 0.
\end{split}
\end{equation}
Finally, the propagator coefficients of the type-III model are
\begin{equation} \label{typeIIItetradpropagator}
\begin{split}
    g^{BB}_{(2,+)} &= \frac{i}{2 p^{2}{}}, \ \ \ g^{BB}_{(1,-,a)} = - \frac{i \alpha}{2 p^{2}{}}, \ \ \ g^{BB}_{(0,+,a)} = \frac{i (\tilde{d}_{3}{} + 3 \tilde{c}_{2}{} p^{2}{})}{4 p^{2}{} \bigl(-3 \tilde{c}_{2}{} p^{2}{} + \tilde{d}_{3}{} (-1 + 3 \tilde{c}_{2}{} p^{2}{})\bigr)}, \\ g^{BB}_{(0,+,b)} &= \frac{i \bigl(3 \beta^2 (\tilde{d}_{3}{} + 3 \tilde{c}_{2}{} p^{2}{}) + \alpha (\tilde{d}_{3}{} + 3\tilde{c}_{2}{}( 1 -   \tilde{d}_{3}{}) p^{2}{})\bigr)}{4 (-1 + \beta)^2 p^{2}{} \bigl(-3 \tilde{c}_{2}{} p^{2}{} + \tilde{d}_{3}{} (-1 + 3 \tilde{c}_{2}{} p^{2}{})\bigr)}, \\ g^{BB}_{(0,+,\times)} &= - \frac{i \sqrt{3} \beta (\tilde{d}_{3}{} + 3 \tilde{c}_{2}{} p^{2}{})}{4 (-1 + \beta) p^{2}{} \bigl(-3 \tilde{c}_{2}{} p^{2}{} + \tilde{d}_{3}{} (-1 + 3 \tilde{c}_{2}{} p^{2}{})\bigr)}, \ \ \ g^{BB}_{(1,+)} = - \frac{i (6 \tilde{d}_{1}{} \tilde{d}_{2}{} \lambda -  \tilde{d}_{1}{} p^{2}{} - 4 \tilde{d}_{2}{} p^{2}{})}{6 \tilde{d}_{1}{} \tilde{d}_{2}{} p^{4}}, \\ g^{BB}_{(1,-,b)} &= - \frac{i \bigl(-4 \tilde{d}_{3}{} p^{2}{} + \tilde{d}_{1}{} (6 \tilde{d}_{3}{} \lambda -  p^{2}{} + 3 \alpha \tilde{d}_{3}{} p^{2}{})\bigr)}{6 \tilde{d}_{1}{} \tilde{d}_{3}{} p^{4}}, \ \ \ g^{BB}_{(1,-,\times)} = - \frac{i \alpha}{2 p^{2}{}},
\end{split}
\end{equation}
\begin{equation} \label{typeIIImixedWBpropagator}
\begin{split}
    g^{\omega B}_{(2,+)} &= - \frac{1}{\sqrt{2p^2}}, \ \ \ g^{\omega B}_{(0,+,a)} = \frac{\tilde{d}_{3}{}}{\sqrt{2p^2} \bigl(6 \tilde{c}_{2}{} p^{2}{} + \tilde{d}_{3}{} (2 - 6 \tilde{c}_{2}{} p^{2}{})\bigr)}, \ \ \ g^{\omega B}_{(1,+,a)} = - \frac{\tilde{d}_{1}{} - 2 \tilde{d}_{2}{}}{3 \sqrt{2p^2} \tilde{d}_{1}{} \tilde{d}_{2}{}}, \\ g^{\omega B}_{(1,+,b)} &= - \frac{2 \lambda}{p^{3}{}}, \ \ \ g^{\omega B}_{(1,-,a)} = 0, \ \ \
     g^{\omega B}_{(1,-,b)} = 0, \ \ \ g^{\omega B}_{(1,-,c)} = - \frac{\tilde{d}_{1}{} - 2 \tilde{d}_{3}{}}{3 \sqrt{2p^2} \tilde{d}_{1}{} \tilde{d}_{3}{}}, \ \ \ g^{\omega B}_{(1,-,d)} = - \frac{\sqrt{2} \lambda}{p^{3}{}}, \\ g^{\omega B}_{(0,+,b)} &= - \frac{\sqrt{3} \beta \tilde{d}_{3}{}}{2 \sqrt{2p^2} (-1 + \beta) \bigl(-3 \tilde{c}_{2}{} p^{2}{} + \tilde{d}_{3}{} (-1 + 3 \tilde{c}_{2}{} p^{2}{})\bigr)},
\end{split}
\end{equation}
\begin{equation} \label{typeIIIspinpropagator}
\begin{split}
    g^{\omega \omega}_{(2,+)} &= \frac{i}{\tilde{d}_{1}{}}, \ \ \ g^{\omega \omega}_{(0,+)} = \frac{i}{2 (\tilde{d}_{2}{} + \tilde{c}_{5}{} p^{2}{})}, \ \ \ g^{\omega \omega}_{(2,-)} = \frac{i (\tilde{d}_{1}{} + \tilde{d}_{2}{})}{3 \tilde{d}_{1}{} \tilde{d}_{2}{}}, \\ g^{\omega \omega}_{(0,-)} &= - \frac{i \lambda}{p^{2}{}}, \ \ \ g^{\omega \omega}_{(1,+,a)} = 0, \ \ \
     g^{\omega \omega}_{(1,+,b)} = \frac{i (\tilde{d}_{1}{} + \tilde{d}_{3}{})}{3 \tilde{d}_{1}{} \tilde{d}_{3}{}}, \\ g^{\omega \omega}_{(1,+,\times)} &= - \frac{i \lambda}{p^{2}{}}, \ \ \ g^{\omega \omega}_{(1,-,a)} = 0, \ \ \ g^{\omega \omega}_{(1,-,b)} = \frac{i (1 + \tilde{d}_{1}{})}{\tilde{d}_{1}{}}, \\ g^{\omega \omega}_{(1,-,\times)} &= \frac{i (-1 + \tilde{d}_{3}{})}{-6 \tilde{c}_{2}{} p^{2}{} + \tilde{d}_{3}{} (-2 + 6 \tilde{c}_{2}{} p^{2}{})}.
\end{split}
\end{equation}


\section{Ghost Propagators and Vertices} \label{Appendix D1}

Here we give the propagators and interaction vertices following from the ghost actions constructed in section \ref{Gauge-Fixing Procedure and Ghost Contributions}. 


\subsection{Metric Theories} \label{D1 Metric Theories}

Starting from Eq.~(\ref{GRghostLagrangian}), we expand the ghost action in fluctuations of the metric. The second-order part yields the kinetic term for the ghost fields
\begin{equation} \label{GRghostquadratic}
    S^{(0)}[\bar{c},c] = \int d^4x \bar{c}_{\mu} \mathbb{K}_{c}^{\mu \nu}c_{\nu}.
\end{equation}
Note that there is no factor of $\frac{1}{2}$ here because the ghost field and the anti-ghost field are different. In momentum space the kinetic operator for the ghost fields reads
\begin{equation} \label{GRghostkinetic}
    \mathbb{K}^{\mu \nu}_{c} = -p^2 \eta^{\mu \nu} -\frac{1}{2}(1-\beta)P^{\mu}P^{\nu}.
\end{equation}
The ghost propagator is found as the unique solution to the equation
\begin{equation} \label{GRghostkineticinversion}
    \mathcal{G}_{c, \nu \alpha}\mathbb{K}^{\alpha \mu}_{c} = i \delta^{\mu}_{\nu},
\end{equation}
which yields
\begin{equation} \label{GRghostpropagator}
    \mathcal{G}_{c, \mu \nu} = -\frac{i }{p^2}\eta_{\mu \nu} + \frac{i(1-\beta)}{p^4(3-\beta)}P_{\mu}P_{\nu}.
\end{equation}
The gauge condition Eq.~(\ref{deDonder}) used in GR corresponds to $\beta=1$, for which the propagator is given by
\begin{equation} \label{GRreducedghostpropagator}
    \mathcal{G}_{c, \mu \nu} = -\frac{i}{p^2}\eta_{\mu \nu}.
\end{equation}
This is the standard propagator of a massless vector field. The terms in Eq.~(\ref{GRghostLagrangian}) containing at least one metric fluctuation describe interactions between the ghost fields and gravity. Restricting again to at most quartic vertices, for $\beta=1$ the cubic vertex is
\begin{equation} \label{GRreducedcubicghostvertex}
\begin{split}
    \mathcal{V}_{\bar{c}hc}^{\mu \alpha \beta \nu} = &-  \eta^{\alpha \mu } \left( Q_{1}{}^{\beta } Q_{1}{}^{\nu } + Q_{1}{}^{\nu } Q_{3}{}^{\beta } - \eta^{\beta \nu}Q_{1}{}^{\rho } Q_{3}{}_{\rho } \right) 
    - \eta^{\beta \mu }  \left( Q_{1}{}^{\alpha } Q_{1}{}^{\nu } + Q_{1}{}^{\nu } Q_{3}{}^{\alpha } - \eta^{\alpha \nu} Q_{1}{}^{\rho } Q_{1}{}_{\rho } \right) 
    \\ & -  \eta^{\alpha \nu } \left( Q_{1}{}^{\beta } Q_{3}{}^{\mu } - Q_{1}{}^{\mu } Q_{3}{}^{\beta } - \eta^{\beta \mu}Q_{1}{}^{\rho } Q_{3}{}_{\rho } \right) -  \eta^{\beta \nu } \left( Q_{1}{}^{\alpha } Q_{3}{}^{\mu } - Q_{1}{}^{\mu } Q_{3}{}^{\alpha } - \eta^{\alpha \mu} Q_{1}{}^{\rho } Q_{1}{}_{\rho } \right) 
    \\ &+ \eta^{\alpha \beta } \left( Q_{1}{}^{\mu } Q_{1}{}^{\nu } + Q_{1}{}^{\nu } Q_{3}{}^{\mu } \right),
\end{split}
\end{equation}
Here $Q_1$ and $Q_2$ are the momenta of the graviton fields, $Q_3$ is the momentum of the ghost field $c$ and $Q_4$ is the momentum of the anti-ghost field $\bar{c}$. The quartic vertex is too large to be displayed here and will be given in the supplementary material. These vertices, together with the ghost propagator Eq.~(\ref{GRghostpropagator}), are all that is needed for one-loop computations, so this concludes the construction of the ghost sector for metric theories with the gauge-fixing Eq.~(\ref{GRgaugefixing}). 


\subsection{Tetrad Theories} \label{D1 Tetrad Theories}

For the gauge conditions Eqs.~(\ref{FDtetraddiffeogaugecondition}), (\ref{FDtetradLorentzgaugecondition}) and the transformation behavior of the tetrad fluctuation under GCT's Eq.~(\ref{FDtetraddiffeotrafo}) and local Lorentz transformations Eq.~(\ref{FDtetradLorentztrafo}), the ghost Lagrangian is
\begin{equation} \label{tetradghostLagrangian}
\begin{split}
    \mathcal{L}_{ghost} = \ &\bar{c}^{\nu}f_{\nu a}^{\ \ \alpha}r^{a}_{\phantom{a} \alpha \mu}c^{\mu} + \bar{c}^{\nu}f_{\nu c}^{\ \ \alpha}r^{c}_{\ \alpha a b}d^{ab} + \bar{d}^{ab}F_{abc}^{\ \ \ \alpha}r^{c}_{\ \alpha \mu}c^{\mu} + \bar{d}^{ab}F_{abe}^{\ \ \ \alpha}r^{e}_{\ \alpha cd}d^{cd}
    \\ = \ &\bar{c}^{\nu} \left( \frac{1}{2}\left( \delta^{\alpha}_{\nu} \partial_{a} + \eta_{a \nu}\partial^{\alpha} \right) - \beta \delta^{\alpha}_{a} \partial_{\nu} \right) \left( -\partial_{\mu}B^{a}_{\phantom{a} \alpha} - B^{a}_{\phantom{a} \mu}\partial_{\alpha} - \delta^{a}_{\phantom{a} \mu}\partial_{\alpha} \right)c^{\mu}
    \\ +& \bar{c}^{\nu} \left( \frac{1}{2}\left( \delta^{\alpha}_{\nu} \partial_{c} + \eta_{c \nu}\partial^{\alpha} \right) - \beta \delta^{\alpha}_{c} \partial_{\nu} \right) \left( \delta^{c}_{a}\eta_{b \alpha} + \delta^{c}_{a}B_{b \alpha} \right)d^{ab}
    \\ +& \bar{d}^{ab} \left( \eta_{ca}\delta_{b}^{\alpha} - \eta_{cb}\delta_{a}^{\alpha} \right) \left( -\partial_{\mu}B^{c}_{\ \alpha} - B^{c}_{\ \mu}\partial_{\alpha} - \delta^{c}_{\ \mu}\partial_{\alpha} \right)c^{\mu}
    \\ +& \bar{d}^{ab} \left( \eta_{ea}\delta_{b}^{\alpha} - \eta_{eb}\delta_{a}^{\alpha} \right) \left( \delta^{e}_{c}\eta_{d \alpha} + \delta^{e}_{c}B_{d \alpha} \right) d^{cd}.
\end{split}
\end{equation}
It is important to note that the above expression is actually the full result, i.e. the ghost action is at most linear in the tetrad fluctuation. The quadratic part of this action is
\begin{equation} \label{tetradquadraticghostLagrangian}
    2 \bar{d}_{ab}d^{ab} + (- \tfrac{1}{2} + \beta) \bar{c}^{a} \partial_{b}\partial_{a}c^{b} -  \tfrac{1}{2} \bar{c}^{a} \partial_{b}\partial^{b}c_{a} - 2 \bar{d}_{ab} \partial^{b}c^{a}.
\end{equation}
One can see that there is a mixing between the different ghost pairs in the last term of Eq.~(\ref{tetradquadraticghostLagrangian}). For this reason it is not possible to treat the two ghost sectors separately. Instead, one needs to apply the same procedure as in theories with both curvature and torsion, see section \ref{Kin Poincare Theories}. However, from Eq.~(\ref{tetradquadraticghostLagrangian}) it is clear that only one of the off-diagonal blocks in the kinetic matrix is non-vanishing, i.e. $B=0$, while $C\neq0$ in Eq.~(\ref{mixedkineticinversion}), which leads to a major simplification. The propagator for the $\{\bar{c}^{\mu},c^{\mu} \}$ pair is simply given by $iA^{-1}$, the propagator for the $\{\bar{d}^{ab},d^{ab} \}$ pair is given by $iD^{-1}$ and only the mixed $d-\bar{c}$ propagator receives a correction, resulting in $-i D^{-1}CA^{-1}$. In momentum space, the individual kinetic terms are
\begin{equation} \label{tetradckinetic}
    A^{\mu \nu} = \frac{p^2}{2}\eta^{\mu \nu} + \left( \frac{1}{2} - \beta \right) P^{\mu}P^{\nu},
\end{equation}
\begin{equation} \label{tetraddkinetic}
    D^{abcd} = \eta^{ac}\eta^{bd} - \eta^{ad}\eta^{bc},
\end{equation}
\begin{equation} \label{tetradmixeddckinetic}
    C^{ab \mu} = i \eta^{b \mu}P^{a} - i \eta^{a \mu}P^{b}.
\end{equation}
The propagator for the $\bar{c}^{\mu},c^{\mu}$ ghost pair is obtained by inverting $A$ via Eq.~(\ref{GRghostkineticinversion}), which gives
\begin{equation} \label{tetradcpropagator}
    \mathcal{G}_{c, \mu \nu} = \frac{2i}{p^2}\eta_{\mu \nu} - \frac{i(1-2\beta)}{p^4(1-\beta)}P_{\mu}P_{\nu}.
\end{equation}
In tetrad-GR one chooses $\beta=\frac{1}{2}$, which reduces the propagator to
\begin{equation} \label{tetradreducedcpropagator}
    \mathcal{G}_{c, \mu \nu} = \frac{i}{p^2}\eta_{\mu \nu}.
\end{equation}
The propagator for the $\bar{d}^{ab},d^{ab}$ ghost pair is obtained as the unique solution to 
\begin{equation} \label{Lorentzghostkineticinversion}
    \mathcal{G}_{d, abcd}D^{cdef} = i \mathbbm{1}_{d, ab}^{ \ \ \ \ ef},
\end{equation}
where $\mathbbm{1}_{d}$ is defined in Eq.~(\ref{Idd}). The result is
\begin{equation} \label{tetraddpropagator}
    \mathcal{G}_{d, abcd} = \frac{i}{4}\eta_{ac}\eta_{bd} - \frac{i}{4}\eta_{ad}\eta_{bc}.
\end{equation}
One can see that this propagator is constant, meaning that the $\bar{d}$-anti-ghost does not propagate at all, while the $d$-ghost only propagates via the mixed propagator below. With the expressions for $A^{-1}$ and $D^{-1}$ above we can compute the mixed $d-\bar{c}$ propagator, which reads
\begin{equation} \label{tetraddcpropagator}
    \mathcal{G}_{d\bar{c}, ab \mu} = \frac{1}{2p^2}\eta_{b \mu}P_{a} - \frac{1}{2p^2}\eta_{a \mu}P_{b}.
\end{equation}
Since the ghost action is at most linear in $B$, there are no quartic interaction vertices involving the ghost fields. On the other hand, the mixing between the two ghost pairs is not restricted to the kinetic part of the action, meaning that there are mixed ghost interaction vertices. Denoting the momentum of the tetrad fluctuation by $Q_1$, the momentum of the ghost fields by $Q_3$ and the momentum of the anti-ghost fields by $Q_4$ we get the following interaction vertices:
\begin{equation} \label{tetradcBcghostvertex}
\begin{split}
    \mathcal{V}_{\bar{c}Bc}^{\mu \alpha \beta \nu} &=  \tfrac{1}{2} \eta^{\mu \alpha } \left( Q_{1}{}^{\beta } Q_{1}{}^{\nu } + Q_{1}{}^{\nu } Q_{3}{}^{\beta } \right) 
    + \tfrac{1}{2} \eta^{\mu \beta } \left( Q_{1}{}^{\alpha } Q_{1}{}^{\nu } + Q_{1}{}^{\nu } Q_{3}{}^{\alpha } \right) -  \beta \eta^{\alpha \beta } \left( Q_{1}{}^{\mu } Q_{1}{}^{\nu } + Q_{1}{}^{\nu } Q_{3}{}^{\mu } \right)
    \\ &+\eta^{\beta \nu } \left(\tfrac{1}{2} Q_{1}{}^{\alpha } Q_{3}{}^{\mu } -  \beta Q_{1}{}^{\mu } Q_{3}{}^{\alpha } + (\tfrac{1}{2} -  \beta) Q_{3}{}^{\alpha } Q_{3}{}^{\mu } + \tfrac{1}{2} \eta^{\mu \alpha } \left( Q_{1}{}^{\rho } Q_{3}{}_{\rho } + Q_{3}{}_{\rho } Q_{3}{}^{\rho } \right) \right),
\end{split}
\end{equation}
\begin{equation} \label{tetraddBdghostvertex}
\begin{split}
    \mathcal{V}_{\bar{d}Bd}^{ab \alpha \beta cd} =  \tfrac{1}{2} \eta^{a\beta } \left(  \eta^{bd} \eta^{\alpha c} - \eta^{bc} \eta^{\alpha d} \right) + \tfrac{1}{2} \eta^{b\beta } \left( \eta^{ac} \eta^{\alpha d} - \eta^{ad} \eta^{\alpha c} \right),
\end{split}
\end{equation}
\begin{equation} \label{tetradcBdghostvertex}
\begin{split}
    \mathcal{V}_{\bar{c}Bd}^{\mu \alpha \beta ab} &= \tfrac{i}{4} \eta^{\alpha b} \left( \eta^{\mu \beta } \left( Q_{1}{}^{a} + Q_{3}{}^{a} \right) + \eta^{\mu a} \left( Q_{1}{}^{\beta } + Q_{3}{}^{\beta } \right) -2\beta \eta^{\beta a} \left(Q_{1}{}^{\mu } + Q_{3}{}^{\mu } \right) \right)
    \\ &- \tfrac{i}{4} \eta^{\alpha a} \left( \eta^{\mu \beta } \left( Q_{1}{}^{b} + Q_{3}{}^{b} \right) + \eta^{\mu b} \left( Q_{1}{}^{\beta } + Q_{3}{}^{\beta } \right) -2\beta \eta^{\beta b} \left(Q_{1}{}^{\mu } + Q_{3}{}^{\mu } \right) \right) ,
\end{split}
\end{equation}
\begin{equation} \label{tetraddBcghostvertex}
\begin{split}
    \mathcal{V}_{\bar{d}Bc}^{ab \alpha \beta \mu} = i \eta^{b\alpha } \left(\eta^{\beta a }  Q_{1}{}^{\mu } + \eta^{\beta \mu } Q_{3}{}^{a} \right) - i \eta^{a \alpha } \left(\eta^{\beta b }  Q_{1}{}^{\mu } + \eta^{\beta \mu } Q_{3}{}^{b} \right)   .
\end{split}
\end{equation}
This concludes the construction of ghost sectors for tetrad theories with the gauge-fixing actions Eqs.~(\ref{tetraddiffeogaugefixing}) and (\ref{tetradLorentzgaugefixing}).


\subsection{Poincare Theories} \label{D1 Poincare Theories}

Using the expressions given in section \ref{GF Poincare Theories}, the ghost Lagrangian for Poincare theories reads
\begin{equation} \label{ECghostLagrangian}
\begin{split}
    \mathcal{L}_{ghost} = \ &\bar{c}^{\nu}f_{\nu a}^{\ \ \alpha}r^{a}_{\phantom{a} \alpha \mu}c^{\mu} + \bar{c}^{\nu}f_{\nu c}^{\ \ \alpha}r^{c}_{\ \alpha a b}d^{ab} + \bar{d}^{ab}F_{abef}^{\ \ \ \ \ \alpha}R^{ef}_{\ \ \alpha \mu}c^{\mu} + \bar{d}^{ab}F_{abef}^{\ \ \ \ \ \alpha}R^{ef}_{\ \ \alpha cd}d^{cd}
    \\ = \  &\bar{c}^{\nu} \left( \delta^{\alpha}_{\nu}\partial_{a} + \eta_{a \nu}\partial^{\alpha} - 2\beta \delta^{\alpha}_{a}\partial_{\nu} \right) \left( -\partial_{\mu}B^{a}_{\phantom{a} \alpha} - B^{a}_{\phantom{a} \mu}\partial_{\alpha} - \delta^{a}_{\phantom{a} \mu}\partial_{\alpha} \right) c^{\mu}
    \\ +& \bar{d}^{ab} \left( \eta_{ae}\eta_{bf}\partial^{\alpha} \right) \left( -\delta^{e}_{c}\delta^{f}_{d}\partial_{\alpha} + \delta^{e}_{c}\omega_{d \ \alpha}^{\ f}+\delta^{f}_{c}\omega^{e}_{\ d \alpha} \right) d^{cd}
    \\ +& \bar{c}^{\nu} \left( \delta^{\alpha}_{\nu}\partial_{c} + \eta_{c \nu}\partial^{\alpha} - 2\beta \delta^{\alpha}_{c}\partial_{\nu} \right) \left( \delta^{c}_{a}\eta_{b \alpha} + \delta^{c}_{a}B_{b \alpha} \right) d^{ab}
    \\ +& \bar{d}^{ab} \left( \eta_{ae}\eta_{bf}\partial^{\alpha} \right) \left( -\partial_{\mu}\omega^{ef}_{\ \ \alpha} - \omega^{ef}_{\ \ \mu}\partial_{\alpha} \right) c^{\mu}.
\end{split}
\end{equation}
This is again the full expression, not just a perturbative one. The quadratic part of this Lagrangian is
\begin{equation} \label{ECquadraticghostLagrangian}
    (-1 + 2 \beta) \bar{c}^{\alpha } \partial_{\beta }\partial_{\alpha }c^{\beta } -  \bar{c}^{\alpha } \partial_{\beta }\partial^{\beta }c_{\alpha } - \bar{d}^{ab} \partial_{c}\partial^{c}d_{ab}
\end{equation}
In this case there are no mixed terms in the kinetic part of the action and the pure ghost propagators can be computed individually. In momentum space, the kinetic term for the $\bar{c}^{\mu},c^{\mu}$ ghost fields is
\begin{equation} \label{ECckinetic}
    \mathbb{K}_{c}^{\mu \nu} = p^2 \eta^{\mu \nu}+(1-2\beta)P^{\mu}P^{\nu},
\end{equation}
and the kinetic term for the $\bar{d}^{ab},d^{ab}$ ghost fields is
\begin{equation} \label{ECdkinetic}
    \mathbb{K}^{abcd}_{d} = \frac{p^2}{2}\eta^{ac}\eta^{bd} - \frac{p^2}{2}\eta^{ad}\eta^{bc}.
\end{equation}
The propagators are obtained by solving Eqs.~(\ref{GRghostkineticinversion}) and (\ref{Lorentzghostkineticinversion}), resulting in 
\begin{equation} \label{ECcpropagator}
    \mathcal{G}_{c, \mu \nu} = \frac{i}{p^2}\eta_{\mu \nu} - \frac{i(1-2\beta)}{2p^4(1-\beta)}P_{\mu}P_{\nu},
\end{equation}
\begin{equation} \label{ECdpropagator}
    \mathcal{G}_{d, abcd} = \frac{i}{2p^2}\eta_{ac}\eta_{bd} - \frac{i}{2p^2}\eta_{ad}\eta_{bc}.
\end{equation}
The standard choice in EC-theory is $\beta=\frac{1}{2}$, for which Eq.~(\ref{ECcpropagator}) reduces to
\begin{equation} \label{ECcreducedpropagator}
    \mathcal{G}_{c, \mu \nu} = \frac{i}{p^2}\eta_{\mu \nu}.
\end{equation}
This time both ghost pairs are propagating. Even though there is no mixing between the two ghost pairs in the quadratic action, the ghosts do mix at higher orders, again resulting in mixed interaction vertices. Denoting the momentum of the tetrad fluctuation by $Q_1$, the momentum of the spin connection by $\tilde{Q}_1$, the momentum of the ghost fields by $Q_3$ and the momentum of the anti-ghost fields by $Q_4$, the interaction vertices are
\begin{equation} \label{ECcBcghostvertex}
\begin{split}
    \mathcal{V}_{\bar{c}Bc}^{\mu \alpha \beta \nu} =  &\eta^{\mu \alpha } \left( Q_{1}{}^{\beta } Q_{1}{}^{\nu } + Q_{1}{}^{\nu } Q_{3}{}^{\beta } + \eta^{\beta \nu} \left(Q_{3}{}_{\rho }Q_{1}{}^{\rho } + Q_{3}{}_{\rho } Q_{3}{}^{\rho } \right) \right) 
     + \eta^{\mu \beta } \left( Q_{1}{}^{\alpha } Q_{1}{}^{\nu } + Q_{1}{}^{\nu } Q_{3}{}^{\alpha } \right) 
     \\ +& \eta^{\beta \nu } \left( Q_{1}{}^{\alpha } Q_{3}{}^{\mu } - Q_{1}{}^{\mu } Q_{3}{}^{\alpha } \right) -  \eta^{\alpha \beta } \left(  Q_{1}{}^{\mu } Q_{1}{}^{\nu } + Q_{1}{}^{\nu } Q_{3}{}^{\mu } \right),
\end{split}
\end{equation}
\begin{equation} \label{ECdWdghostvertex}
\begin{split}
    \mathcal{V}_{\bar{d}\omega d}^{ab cd \mu ef} =  \tfrac{i}{4}\left(\tilde{Q}_{1}{}^{\mu }+ Q_{3}{}^{\mu }\right) \bigg( &\eta^{df} \left(\eta^{ac} \eta^{be} -\eta^{ae} \eta^{bc} \right) + \eta^{de} \left(\eta^{af} \eta^{bc} - \eta^{ac} \eta^{bf} \right) \\ + &\eta^{cf} \left(\eta^{ae} \eta^{bd} - \eta^{ad} \eta^{be} \right) + \eta^{ce} \left(\eta^{ad} \eta^{bf} - \eta^{af} \eta^{bd} \right)  \bigg),
\end{split}
\end{equation}
\begin{equation} \label{ECcBdghostvertex}
\begin{split}
    \mathcal{V}_{\bar{c}B d }^{\mu \alpha \beta ab} &= \tfrac{i}{2} \eta^{\alpha b} \left(\eta^{\mu \beta } \left(Q_{1}{}^{a} + Q_{3}{}^{a} \right) + \eta^{\mu a } \left(Q_{1}{}^{\beta} + Q_{3}{}^{\beta} \right) - \eta^{\beta a}\left(Q_{1}{}^{\mu} + Q_{3}{}^{\mu} \right)  \right)
    \\ & - \tfrac{i}{2} \eta^{\alpha a} \left(\eta^{\mu \beta } \left(Q_{1}{}^{b} + Q_{3}{}^{b} \right) + \eta^{\mu b } \left(Q_{1}{}^{\beta} + Q_{3}{}^{\beta} \right) - \eta^{\beta b}\left(Q_{1}{}^{\mu} + Q_{3}{}^{\mu} \right)  \right),
\end{split}
\end{equation}
\begin{equation} \label{ECdWcghostvertex}
\begin{split}
    \mathcal{V}_{\bar{d}\omega c}^{ab cd \mu \nu} = &  \tfrac{1}{2} \left( \eta^{ac} \eta^{bd} - \eta^{ad} \eta^{bc} \right) \left(\tilde{Q}_{1}{}^{\nu } \tilde{Q}_{1}{}^{\mu } + \tilde{Q}_{1}{}^{\nu }Q_{3}{}^{\mu } + \eta^{\mu \nu} \left(\tilde{Q}_{1}{}_{\rho }Q_{3}{}^{\rho } + Q_{3}{}_{\rho } Q_{3}{}^{\rho } \right) \right).
\end{split}
\end{equation}
The gauge conditions Eqs.~(\ref{ECdiffeocondition}) and (\ref{ECLorentzcondition}) for which the ghost sector was obtained are not only used in EC-theory, but for all Poincare gravity models discussed in section \ref{Poincare Gravity Models} as well, so this concludes the construction of the ghost sector for all these theories.


\section{Propagators and Gravitational Vertices for Matter Fields} \label{Appendix D2}

Below we list the propagators and interaction vertices needed for one-loop computations that arise from the matter actions given in section \ref{Matter Coupling}. 


\subsection{Matter Propagators} \label{D2 Matter Propagators}

After expanding in terms of metric or tetrad-fluctuations, the second-order part of the action Eq.~(\ref{scalaraction}) gives the kinetic term for the scalar field, which in momentum space reads
\begin{equation} \label{GRscalarkinetic}
    \mathbb{K}_{\phi} = - (p^2+m^2).
\end{equation}
The scalar propagator then simply is
\begin{equation} \label{GRscalarpropagator}
    \mathcal{G}^{\phi}=-\frac{i}{p^2+m^2}.
\end{equation}
For the photon field, we get from Eq.~(\ref{photonaction}) the kinetic term
\begin{equation} \label{GRphotonkinetic}
    \mathbb{K}_{A}^{\mu \nu} = -p^2 \eta^{\mu \nu} + P^{\mu}P^{\nu}.
\end{equation}
Since the photon field is massless, we need a gauge-fixing term to make the kinetic term invertible. We choose the Lorentz gauge condition
\begin{equation} \label{Lorentzgauge}
    \mathcal{F}^A = \partial_{\alpha}A^{\alpha},
\end{equation}
and add the following gauge-fixing term to the quadratic action:
\begin{equation} \label{EMgaugefixing}
    S_{GF} = -\frac{1}{2 \zeta} \int d^4x \left( \mathcal{F}^A \right)^2.
\end{equation}
Note that analogously to the situation in gravitational theories, this gauge-fixing term needs to be supplemented with a corresponding ghost action in order for the gauge-fixing procedure to be consistent. The gauge transformation of the photon field is
\begin{equation} \label{EMgaugecondition}
    \delta_{\Lambda}A^{\mu} = \partial^{\mu}\Lambda.
\end{equation}
Together with Eq.~(\ref{Lorentzgauge}) we can deduce that the ghost Lagrangian is
\begin{equation} \label{EMghostLagrangian}
    \mathcal{L}_{ghost}=\bar{e}\frac{\delta F^{A}}{\delta A^{\mu}}\frac{\delta A^{\mu}}{\delta \Lambda}e=\bar{e}\partial_{\mu}\partial^{\mu}e.
\end{equation}
From this we can see that the ghost fields do not interact with any of the other fields in the theory and thus decouple. Adding the gauge-fixing term Eq.~(\ref{EMgaugefixing}) to the action, the kinetic term then is
\begin{equation} \label{GRphotonfullkinetic}
    \tilde{\mathbb{K}}_{A}^{\mu \nu} = -p^2 \eta^{\mu \nu} -\frac{1-\zeta}{\zeta} P^{\mu}P^{\nu},
\end{equation}
which can now be inverted by making an ansatz with the spin projectors Eqs.~(\ref{s1projector1}) and (\ref{s1projector2}) and solving the analogue of Eq.~(\ref{GRghostkineticinversion}) to obtain the photon propagator
\begin{equation} \label{GRphotonpropagator}
    \mathcal{G}^{A}_{\mu \nu} = -\frac{i}{p^2}\eta_{\mu \nu} + \frac{i(1-\zeta)}{p^4}P_{\mu}P_{\nu}.
\end{equation}
One standard choice is Feynman gauge given by $\zeta=1$, which reduces the propagator to
\begin{equation} \label{GRreducedphotonpropagator}
    \mathcal{G}^{A}_{\mu \nu} = -\frac{i}{p^2}\eta_{\mu \nu}.
\end{equation}
Finally, the kinetic term for the fermion following from the action Eq.~(\ref{Diracaction}) is
\begin{equation} \label{tetradfermionkinetic}
    \mathbb{K}_{\psi} = -(\slashed{p}+m),
\end{equation}
which gives the propagator
\begin{equation} \label{tetradfermionpropagator}
    \mathcal{G}^{\psi}=-\frac{i}{\slashed{p}+m},
\end{equation}
with $\slashed{p}=\gamma^{a}\delta_{a}^{\phantom{a} \mu}p_{\mu}$.


\subsection{Matter Vertices in Metric Theories} \label{D2 Metric Theories}

We will denote the graviton momenta by $Q_1$ and $Q_2$ and the momenta of the matter fields by $Q_3$ and $Q_4$. From the scalar action Eq.~(\ref{scalaraction}) we then obtain the following vertices
\begin{equation} \label{GRhphiphivertex}
\begin{split}
    \mathcal{V}_{h\phi \phi}^{\mu \nu} = \eta^{\mu \nu } \left(Q_{3}{}^{\rho } Q_{4}{}_{\rho } - m^{2}{} \right) -  Q_{3}{}^{\mu } Q_{4}{}^{\nu } -  Q_{3}{}^{\nu } Q_{4}{}^{\mu } ,
\end{split}
\end{equation}
\begin{equation} \label{GRhhphiphivertex}
\begin{split}
    \mathcal{V}_{hh\phi \phi}^{\mu \nu \alpha \beta} =  -&  \eta^{\mu \nu } \left( Q_{3}{}^{\alpha } Q_{4}{}^{\beta } + Q_{3}{}^{\beta } Q_{4}{}^{\alpha } - \eta^{\alpha \beta } Q_{3}{}^{\rho } Q_{4}{}_{\rho } \right)
     -  \eta^{\alpha \beta } \left( Q_{3}{}^{\mu } Q_{4}{}^{\nu } + Q_{3}{}^{\nu } Q_{4}{}^{\mu } + \eta^{\mu \nu}m^2 \right) 
     \\ +& \eta^{\nu \alpha } \left( Q_{3}{}^{\mu } Q_{4}{}^{\beta } + Q_{3}{}^{\beta } Q_{4}{}^{\mu } + \eta^{\mu \beta}m^2 \right) + \eta^{\nu \beta } \left( Q_{3}{}^{\mu } Q_{4}{}^{\alpha } + Q_{3}{}^{\alpha } Q_{4}{}^{\mu } + \eta^{\mu \alpha}m^2 \right)
    \\ +& \eta^{\mu \alpha } \left( Q_{3}{}^{\nu } Q_{4}{}^{\beta } + Q_{3}{}^{\beta } Q_{4}{}^{\nu } - \eta^{\nu \beta } Q_{3}{}^{\rho } Q_{4}{}_{\rho } \right) + \eta^{\mu \beta } \left( Q_{3}{}^{\nu } Q_{4}{}^{\alpha } + Q_{3}{}^{\alpha } Q_{4}{}^{\nu } - \eta^{\nu \alpha } Q_{3}{}^{\rho } Q_{4}{}_{\rho } \right).
\end{split}
\end{equation}
For the photon field we get
\begin{equation} \label{GRhAAvertex}
\begin{split}
        \mathcal{V}_{hAA}^{\mu \nu \alpha \beta} = \ &\eta^{\mu \nu } \left(\eta^{\alpha \beta }Q_{3}{}^{\rho } Q_{4}{}_{\rho } - Q_{3}{}^{\beta } Q_{4}{}^{\alpha } \right)  -  \eta^{\alpha \beta } \left( Q_{3}{}^{\mu } Q_{4}{}^{\nu } + Q_{3}{}^{\nu } Q_{4}{}^{\mu } \right) 
        \\  +&  \eta^{\mu \alpha } \left( Q_{3}{}^{\beta } Q_{4}{}^{\nu } - \eta^{\nu \beta } Q_{3}{}^{\rho } Q_{4}{}_{\rho } \right) + \eta^{\mu \beta } \left( Q_{3}{}^{\nu } Q_{4}{}^{\alpha } - \eta^{\nu \alpha } Q_{3}{}^{\rho } Q_{4}{}_{\rho } \right) 
        \\ +& \eta^{\nu \alpha } Q_{3}{}^{\beta } Q_{4}{}^{\mu } + \eta^{\nu \beta } Q_{3}{}^{\mu } Q_{4}{}^{\alpha } ,
\end{split}
\end{equation}
and a vertex $\mathcal{V}_{hhAA}$, which is however too large to be displayed here and will be provided in the supplementary material. The scalar-QED action Eq.~(\ref{scalarQEDaction}) additionally gives rise to mixed scalar-photon vertices, as well as a scalar-photon-graviton vertex, which read
\begin{equation} \label{GRAphiphivertex}
\begin{split}
    \mathcal{V}_{A\phi \phi}^{\alpha} = -e \left( Q_{3}{}^{\alpha } - Q_{4}{}^{\alpha } \right),
\end{split}
\end{equation}
\begin{equation} \label{GRAAphiphivertex}
\begin{split}
    \mathcal{V}_{AA\phi \phi}^{\alpha \beta} = -2 e^2 \eta^{\alpha \beta },
\end{split}
\end{equation}
\begin{equation} \label{GRhAphiphivertex}
\begin{split}
    \mathcal{V}_{hA\phi \phi}^{\mu \nu \alpha} = &e \big(\eta^{\mu \alpha } \left(Q_{3}{}^{\nu } - Q_{4}{}^{\nu } \right) + \eta^{\nu \alpha } \left(Q_{3}{}^{\mu } - Q_{4}{}^{\mu } \right) - \eta^{\mu \nu } \left(Q_{3}{}^{\alpha } - Q_{4}{}^{\alpha } \right) \big).
\end{split}
\end{equation}
We have checked explicitly that the vertices listed above agree with the ones given in~\cite{Bjerrum-Bohr:2004qcf}. Note however that in~\cite{Bjerrum-Bohr:2004qcf} different momentum conventions, as well as a different convention for the metric fluctuation are used, so a direct comparison is rather difficult. Since the coupling of fermions to gravity requires the tetrad, we will only give fermion vertices for tetrad theories. 


\subsection{Matter Vertices in Tetrad Theories} \label{D2 Tetrad Theories}

In the following the tetrad momenta are denoted by $Q_1$ and $Q_2$ and the momenta of the matter fields by $Q_3$ and $Q_4$. For the scalar field, the vertex $\mathcal{V}_{B\phi \phi}$ can be obtained by replacing $h_{\mu \nu} \rightarrow B_{\mu \nu}$ in Eq.~(\ref{GRhphiphivertex}), while the quartic vertex is given by 
\begin{equation} \label{tetradBBphiphivertex}
\begin{split}
    \mathcal{V}_{BB\phi \phi}^{\mu \nu \alpha \beta} =  -&  \eta^{\mu \nu } \left( Q_{3}{}^{\alpha } Q_{4}{}^{\beta } + Q_{3}{}^{\beta } Q_{4}{}^{\alpha } - \eta^{\alpha \beta }Q_{3}{}^{\rho } Q_{4}{}_{\rho } \right)
      -  \eta^{\alpha \beta } \left( Q_{3}{}^{\mu } Q_{4}{}^{\nu } + Q_{3}{}^{\nu } Q_{4}{}^{\mu } + \eta^{\mu \nu}m^2 \right) 
      \\ +& \eta^{\mu \beta } \left( Q_{3}{}^{\alpha } Q_{4}{}^{\nu } + Q_{3}{}^{\nu } Q_{4}{}^{\alpha } - \eta^{\nu \alpha } Q_{3}{}^{\rho } Q_{4}{}_{\rho } \right) 
     + \eta^{\nu \alpha } \left( Q_{3}{}^{\mu } Q_{4}{}^{\beta } + Q_{3}{}^{\beta } Q_{4}{}^{\mu } + \eta^{\mu \beta}m^2 \right)
     \\ +& \eta^{\nu \beta } \left( Q_{3}{}^{\mu } Q_{4}{}^{\alpha } + Q_{3}{}^{\alpha } Q_{4}{}^{\mu } \right).
\end{split}
\end{equation}
For the photon, the vertex $\mathcal{V}_{BAA}$ coincides with Eq.~(\ref{GRhAAvertex}) after replacing $h_{\mu \nu} \rightarrow B_{\mu \nu}$. On the other hand, the vertex $\mathcal{V}_{BBAA}$ differs again from the analogous GR-vertex $\mathcal{V}_{hhAA}$. This vertex will be provided in the supplementary material, as it is too large to be displayed here. The vertices induced by the scalar-QED action Eq.~(\ref{scalarQEDaction}) all agree with the vertices Eqs.~(\ref{GRAphiphivertex}), (\ref{GRAAphiphivertex}) and (\ref{GRhAphiphivertex}) after replacing $h_{\mu \nu} \rightarrow B_{\mu \nu}$. In the case of the fermion field, the vertices following from the action Eq.~(\ref{Diracaction}) are
\begin{equation} \label{tetradpsiBpsivertex}
\begin{split}
    \mathcal{V}_{\bar{\psi}B\psi}^{\mu \nu} = -  \tfrac{1}{2} \gamma^{\nu } \left( Q_{3}{}^{\mu } - Q_{4}{}^{\mu } \right) + \tfrac{1}{2}  \eta^{\mu \nu } \left( \slashed{Q}_{3}{} - \slashed{Q}_{4}{} -2m \right) -  \tfrac{1}{4}i   \epsilon^{\mu \nu }{}_{\rho \sigma }\gamma^{\rho }\gamma^{5}{} Q_{1}{}^{\sigma },
\end{split}
\end{equation}
\begin{equation} \label{tetradpsiBBpsivertex}
\begin{split}
    \mathcal{V}_{\bar{\psi}BB\psi}^{\mu \nu \alpha \beta} =  -& \tfrac{i}{4}\gamma^{\rho }\gamma^{5}{} \left( \epsilon^{\nu \alpha \beta }{}_{\rho }Q_{2}{}^{\mu } - \epsilon^{ \nu \mu \beta }{}_{\rho }Q_{1}{}^{\alpha } + \left( \epsilon^{\alpha \beta }{}_{\rho \sigma }\eta^{\mu \nu } + \epsilon^{\nu \alpha }{}_{\rho \sigma }\eta^{\mu \beta } \right) Q_{2}{}^{\sigma } +  \left( \epsilon^{\mu \nu }{}_{\rho \sigma }\eta^{\alpha \beta } - \epsilon^{\mu \beta }{}_{\rho \sigma }\eta^{\nu \alpha } \right) Q_{1}{}^{\sigma } \right)
    \\ +& \tfrac{1}{2}  \eta^{\nu \alpha } \left( \gamma^{\beta } \left( Q_{3}{}^{\mu } - Q_{4}{}^{\mu } \right) -   \eta^{\mu \beta } \left( \slashed{Q}_{3}{} - \slashed{Q}_{4}{} -2m \right)  \right)  
    \\  -& \tfrac{1}{2}\eta^{\mu \nu } \left(\gamma^{\beta } \left(Q_{3}{}^{\alpha } - Q_{4}{}^{\alpha } \right) - \eta^{\alpha \beta} \left(\slashed{Q}_{3}{} - \slashed{Q}_{4}{} -2m \right) \right) 
    \\ +& \tfrac{1}{2} \gamma^{\nu } \left( \eta^{\mu \beta }  \left( Q_{3}{}^{\alpha } - Q_{4}{}^{\alpha } \right) - \eta^{\alpha \beta } \left( Q_{3}{}^{\mu } - Q_{4}{}^{\mu } \right) \right).
\end{split}
\end{equation}
The fermion-QED action Eq.~(\ref{QEDaction}) induces an interaction between the fermion and the photon field, as well as a tetrad-photon-fermion interaction. The corresponding vertices are
\begin{equation} \label{tetradpsiApsivertex}
    \mathcal{V}_{\bar{\psi}A\psi}^{\alpha} = e \gamma^{a}\delta_{a}^{\alpha},
\end{equation}
\begin{equation} \label{tetradpsiBApsivertex}
    \mathcal{V}_{\bar{\psi}BA\psi}^{\mu \nu \alpha} = e \gamma^{a} \left( \delta_{a}^{\alpha} \eta^{\mu \nu} - \delta_{a}^{\mu} \eta^{\alpha \nu} \right).
\end{equation}


\subsection{Matter Vertices in Poincare Theories} \label{D2 Poincare Theories}

We will briefly discuss the matter vertices for theories with both curvature and torsion. Since only the fermion couples to the spin connection via Eq.~(\ref{Diracaction}), the vertices that involve the scalar field and the photon field will only involve the tetrad fluctuation and thus agree with the vertices given for the tetrad-theories. For the fermion vertices we will denote the spin connection momenta by $\tilde{Q}_1$ and $\tilde{Q}_2$, the tetrad momenta by $Q_1$ and $Q_2$ and the fermion momenta by $Q_3$ and $Q_4$. The vertices induced by Eq.~(\ref{Diracaction}) then read
\begin{equation} \label{ECpsiBpsivertex}
\begin{split}
    \mathcal{V}_{\bar{\psi}B\psi}^{\mu \nu} =   -  \tfrac{1}{2} \gamma^{\nu } \left( Q_{3}{}^{\mu } - Q_{4}{}^{\mu } \right) + \tfrac{1}{2}\eta^{\mu \nu } \left( \slashed{Q}_3 - \slashed{Q}_4 -2m \right),
\end{split}
\end{equation}
\begin{equation} \label{ECpsiBBpsivertex}
\begin{split}
    \mathcal{V}_{\bar{\psi}BB\psi}^{} = & -\tfrac{1}{2}\eta^{\mu \nu} \left(\gamma^{\beta } \left(Q_{3}{}^{\alpha } - Q_{4}{}^{\alpha } \right) - \eta^{\alpha \beta} \left(\slashed{Q}_3 - \slashed{Q}_4 -2m \right) \right)
    \\ & + \tfrac{1}{2}\eta^{\mu \beta} \left(\gamma^{\nu } \left(Q_{3}{}^{\alpha } - Q_{4}{}^{\alpha } \right) - \eta^{\nu \alpha}\left(\slashed{Q}_3 - \slashed{Q}_4 -2m \right) \right)
    \\ & + \tfrac{1}{2} \left(\gamma^{\beta } \eta^{\nu \alpha } - \gamma^{\nu } \eta^{\alpha \beta } \right) \left( Q_{3}{}^{\mu } - Q_{4}{}^{\mu } \right),
\end{split}
\end{equation}
\begin{equation} \label{ECpsiWpsivertex}
\begin{split}
    \mathcal{V}_{\bar{\psi}\omega\psi}^{abc} = -\frac{1}{4}\epsilon^{abcd}\gamma_{d}\gamma_5,
\end{split}
\end{equation}
\begin{equation} \label{ECpsiBWpsivertex}
\begin{split}
    \mathcal{V}_{\bar{\psi}B\omega\psi}^{\mu \nu abc} =  \frac{1}{4}\left(\epsilon^{\nu a b d}\eta^{\mu c}-\epsilon^{a b c d}\eta^{\mu \nu} \right)\gamma_{d}\gamma_5.
\end{split}
\end{equation}
The additional vertices induced when coupling the fermion to the photon field do not involve the spin connection and thus agree with Eqs.~(\ref{tetradpsiApsivertex}) and (\ref{tetradpsiBApsivertex}). 


\bibliography{bibliography}

\end{document}